\documentclass[11pt]{article}
\usepackage[margin=2.3cm]{geometry}
\usepackage[skip=3pt plus 2pt minus 1pt,indent]{parskip}
\usepackage[hidelinks]{hyperref}
\usepackage{graphicx} 
\usepackage{subcaption}
\usepackage{amsmath, amssymb, amsthm, mathtools}
\usepackage{braket}
\usepackage{tikz, tikz-cd}
\usetikzlibrary{shapes,arrows,decorations.markings}
\usepackage{quiver}
\usepackage{todonotes}
\usepackage{authblk}
\usepackage{cite}

\usepackage{xcolor}
\definecolor{pastel_green}{HTML}{BAF2BB}
\definecolor{cool_turq}{HTML}{75B9BE}
\definecolor{pastel_peach}{HTML}{F9B5AC}

\newtheorem{theorem}{Theorem}[section]
\newtheorem{lemma}{Lemma}[section]

\theoremstyle{definition}
\newtheorem{defn}{Definition}[section]

\counterwithin{equation}{section}

\newcommand{\bbZ}{\mathbb{Z}}
\newcommand{\bbR}{\mathbb{R}}
\newcommand{\bbC}{\mathbb{C}}

\newcommand{\bbH}{\mathbb{H}}
\newcommand{\bbK}{\mathbb{K}}
\newcommand{\cA}{\mathcal{A}}
\newcommand{\cB}{\mathcal{B}}
\newcommand{\cC}{\mathcal{C}}

\newcommand{\cH}{\mathcal{H}}

\newcommand{\cM}{\mathcal{M}}

\newcommand{\cZ}{\mathcal{Z}}
\newcommand{\id}{\mathrm{id}}

\newcommand{\grotimes}{\mathbin{\hat{\otimes}}}
\newcommand{\braid}{\rho}
\DeclareMathOperator{\Hom}{Hom}
\DeclareMathOperator{\Endo}{End}

\newcommand{\Cl}[1]{Cl_N^{(#1)}}
\newcommand{\Cspan}[1]{\mathbb{C}\left[#1\right]}
\newcommand{\diag}[1]{\mathrm{diag}{#1}}
\newcommand{\Br}{\mathrm{Br}}
\newcommand{\grBr}{\mathrm{Br}_{\mathbb{Z}_N}}
\newcommand{\stack}{\mathbin{\boxtimes_{\mathcal{P}}}}
\newcommand{\bosonstack}{\mathbin{\boxtimes_{\mathcal{B}}}}

\title{Invertible phases of 1D parafermions via equivariant\\ graded central simple algebras and their Brauer group}
\author{Thomas Quella\thanks{\href{mailto:Thomas.Quella@unimelb.edu.au}{Thomas.Quella@unimelb.edu.au}} }
\author{Brae Vaughan-Hankinson\thanks{\href{mailto:braev@student.unimelb.edu.au}{braev@student.unimelb.edu.au}}}
\affil{School of Mathematics and Statistics\\
The University of Melbourne\\
Parkville, VIC 3010, Australia}

\begin{document}

\maketitle
\begin{abstract}
  We classify invertible phases of $\mathbb{Z}_N$ parafermions in one dimension with on-site symmetry $G$ using the formalism of equivariant $\mathbb{Z}_N$-graded central simple algebras. This is achieved by re-interpreting the dual classification of $G$-symmetric bosonic SPT phases in terms of a novel paracohomology. The stacking law of parafermion phases in terms of paracohomology invariants is obtained from the Brauer group of Morita equivalence classes of equivariant $\mathbb{Z}_N$-graded central simple algebras under the graded tensor product, and shown to be non-abelian in general.
\end{abstract}

\tableofcontents

\section{Introduction}

Topological phases of matter have been the subject of immense interest in recent decades on both theoretical and experimental grounds, since they go beyond the Landau paradigm of phase transitions and their exotic properties have potential applications in areas such as quantum computing or spintronics \cite{Senthil:2015ARCMP...6..299S,Chiu:2016RvMP...88c5005C}. While one-dimensional gapped bosonic systems cannot exhibit intrinsic topological order \cite{Chen:2011PhRvB..83c5107C}, they nonetheless permit distinct phases that cannot be adiabatically connected to one another in the presence of discrete or continuous group symmetries \cite{Pollmann:2012PhRvB..85g5125P,Chen:2011PhRvB..83c5107C,Schuch:2011PhRvB..84p5139S,Duivenvoorden:2012arXiv1206.2462D}. In the absence of a ground state degeneracy these phases are called symmetry-protected topological (SPT) phases. Their hallmark is the presence of short-range as opposed to long-range entanglement that cannot be removed by local manipulations that preserve the symmetry in question \cite{Chen:2010PhRvB..82o5138C}.\footnote{A rigorous proof that all pure gapped states in 1D are short-range entangled can be found in Ref.~\cite{DeRoeck:2025arXiv251114699D}.} The notion of short-range entangled (SRE) phases has been developed by Kitaev, see \cite{Kitaev:2011_TowardTopologicalClassSRE,Kitaev:2013_OnClassificationSRE,Kitaev:2015_HomotopyApproachSPT}.\footnote{We note that ``short-range entangled'' was originally formulated to essentially mean ``trivial'' in the context of intrinsic topological order \cite{Chen:2010PhRvB..82o5138C}.} From a more recent mathematical perspective they are also referred to as {\em invertible} phases, see \cite{Freed:2014arXiv1406.7278F,Gaiotto:2019JHEP...05..007G,Freed:MR4268163} and references therein. The terminology of invertibility is motivated by the fact that such phases form an abelian group under the operation of \emph{stacking} phases together by combining two systems into one \cite{Freed:2014arXiv1406.7278F, Gaiotto:2019JHEP...05..007G}. For SPT phases associated with an on-site symmetry $G$, this abelian group is the group cohomology $H^2(G,U(1))$ \cite{Pollmann:2012PhRvB..85g5125P,Chen:2011PhRvB..83c5107C,Schuch:2011PhRvB..84p5139S,Duivenvoorden:2012arXiv1206.2462D,Chen:PhysRevB.87.155114}. Let us add that there exist generalisations of the original classification results that allow for ground state degeneracies due to either a combination of symmetry-breaking and SPT behaviour \cite{Schuch:2011PhRvB..84p5139S} or in connection with the realisation of categorical symmetries \cite{2021JHEP...05..204I,Garre-Rubio:2023Quant...7..927G}.

For fermions the situation is even more interesting: while the intrinsic topological order usually associated with long-range entanglement is still impossible, interacting systems of fermions in one spatial dimension can exhibit distinct topological phases even when only the \emph{intrinsic} \(\bbZ_2\) symmetry associated with fermion parity \(P=(-1)^F\) is present. A prominent example is Kitaev's Majorana chain \cite{Kitaev_2001}, which models a one-dimensional quantum wire of spinless fermions in proximity to a superconducting substrate that can realise two topologically distinct phases: a topologically trivial phase with a unique ground state; or a topologically non-trivial phase featuring robust massless Majorana edge modes that lead to a two-fold ground state degeneracy in an open chain, and a unique ground state in a closed chain. We note that these two phases of the Majorana chain can be interpreted as the disordered and the symmetry-broken phase of the $\bbZ_2$-symmetric transverse field Ising quantum spin model. The equivalence of these two perspectives can be inferred from an application of a Jordan-Wigner duality transformation \cite{Jordan:1928ZPhy...47..631J}. A systematic classification of gapped phases of interacting fermionic systems in one dimension was initiated in 
Refs.~\cite{Turner:2011PhRvB..83g5102T,Fidkowski:2011PhRvB..83g5103F,Fidkowski:PhysRevB.81.134509,Gu:2014PhRvB..90k5141G,Turzillo:2021PhRvL.127b6402T}, complementing earlier classifications of non-interacting systems of topological insulators and superconductors \cite{Kitaev:2009AIPC.1134...22K,Ryu:2010NJPh...12f5010R}. Just as for bosonic phases, cohomological considerations played a key role and resulted in a classification and the description of stacking rules in terms of supercohomology \cite{Gu:2014PhRvB..90k5141G,Turzillo:2024JHEP...10..034T, Gaiotto:2016IJMPA..3145044G, Kapustin:2018PhRvB..98l5101K}. Notably, the non-trivial Majorana phase is invertible while its bosonic symmetry-broken counterpart is not \cite{Freed:2014arXiv1406.7278F, Gaiotto:2019JHEP...05..007G, Turzillo:2024JHEP...10..034T}.

In a closely related development it was established that exotic edge modes akin to Majorana modes can also be realised in parafermionic chains, which arise as dual descriptions of certain one-dimensional \(\bbZ_N\) clock models \cite{Fendley_2012}. This duality is implemented via a generalisation of the Jordan-Wigner transformation known as the Fradkin-Kadanoff transformation \cite{Fradkin1980}. What brought additional relevance to this discovery was the emergence of theoretical proposals for experimental platforms at about the same time that were proposed to be capable of hosting precisely these types of parafermionic modes \cite{Lindner:2012PhRvX...2d1002L,Clarke:2013NatCo...4.1348C,Cheng:2012PhRvB..86s5126C,Vaezi:2013PhRvB..87c5132V}. It is natural to view parafermions as a $\bbZ_N$ generalisation or fractionalisation of Majorana modes which correspond to the special case $N=2$. This is also evident on the level of their mathematical description, as parafermionic edge modes satisfy algebraic relations which generalise the Clifford algebra structure of Majorana fermions to so-called generalised Clifford algebras \cite{Morris:MR214612,Morris:MR231845,Knus:MR252424,2010arXiv1005.4300J,Cheng:MR3943462} which incorporate the $\bbZ_N$-structure in terms of an underlying grading. For related material on associated generalised Clifford groups see \cite{Yamazaki:MR180608,Smith:MR1043247,Smith:MR1094346,Smith:MR1099789,Smith:MR1099790,Jagannathan:MR387393}. We refer to the review article \cite{Alicea:2016ARCMP...7..119A} to give a more complete account of developments in relation to parafermions.

The classification of gapped phases of parafermionic chains without symmetry -- beyond the \emph{intrinsic} $\bbZ_N$-symmetry -- was the subject of Refs.~\cite{2013PhRvB..88h5115M,Bondesan:2013JSMTE..10..024B} which established a precise connection between purely topological phases and unitary divisors of $N$. In \cite{Bondesan:2013JSMTE..10..024B} (see also \cite{Alexandradinata:2016PhRvB..94l5103A}) this analysis also included the consideration of gapped phases where the $\bbZ_N$-symmetry is broken to a non-trivial subgroup, a situation which is inherently absent from the \(N=2\) case. At the heart of this classification scheme is the Fradkin-Kadanoff duality, which suggests a correspondence between ordered bosonic phases and topological parafermionic phases. The classification of parafermionic phases was later re-examined in Refs.~\cite{Xu:2017PhRvB..95s5122X,Xu:2018PhRvB..97c5160X,Xu:2018PhRvB..97l5135X} from the perspective of Matrix Product States (MPS). There also exist some incomplete results on the inclusion of anti-unitary symmetries \cite{Xu:2018PhRvB..97l5135X,2017PhRvB..95t5104M} and the fate of phases upon stacking \cite{2013PhRvB..88h5115M}.

In this paper, we revisit the classification of gapped parafermionic chains from the perspective of $\bbZ_N$-graded central simple algebras, thereby generalising previous similarly motivated works on bosonic \cite{Kapustin:2017JHEP...03..006K} and fermionic \cite{Fidkowski:2011PhRvB..83g5103F,Bultinck:2017PhRvB..95g5108B,Kapustin:2018PhRvB..98l5101K} systems. We base our results on existing mathematical results about such algebras \cite{Knus:MR242895,Vela:MR1894056, koc_structure_2012, TurbowStructureTheoryGCSA} but also extend them to an explicit and constructive classification for general \(N\) and for the provision of equivariant structure under the action of a parafermionic symmetry group. We choose this approach because it emerges naturally from an MPS perspective, provides a mathematically rigorous framework to include additional on-site symmetries, manifestly reflects the invertibility of topological phases, and ultimately offers a conceptually clean avenue to the derivation of stacking rules. This class of algebras has the special property of forming a group under the (graded) tensor product, known as the \emph{Brauer group} and its many generalisations in the mathematical literature \cite{Wall1964,Grothendieck:MR244269,childs_et_al_graded_azumaya,Long:MR354753,VanOystaeyen:MR1913444,riehm_equivariant_2005, serrano_magnetic_2026}. At the heart of our explicit construction of the Brauer group for \(\bbZ_N\)-graded central simple algebras is a description of the invariants associated with a projective action of a parafermionic symmetry group in terms of what we call \emph{paracohomology}, extending the group cohomology \cite{Chen:PhysRevB.87.155114} and group supercohomology \cite{Gu:2014PhRvB..90k5141G, Kapustin:2018PhRvB..98l5101K, Turzillo:2019PhRvB..99c5103T,Turzillo:2024JHEP...10..034T} approach for the classification of bosonic and fermionic invertible phases. Notably, the stacking rules implied by this construction are described by a non-abelian group in general (see \cite{2013PhRvB..88h5115M} for an early example of this phenomenon).

The structure of this paper is as follows. In Section~\ref{sc:Basics} we set the stage by reviewing a basic $\bbZ_N$ clock model and the associated parafermionic chain that features parafermionic zero-modes. We furthermore fix some notation and review graded vector spaces before providing an overview of parafermionic MPS, with an eye on explaining their relation to $\bbZ_N$-graded central simple algebras. The latter take centre stage in Section~\ref{sc:GradedAlgebras}, where we introduce relevant definitions and structure theorems to classify the different types of $\bbZ_N$-graded central simple algebras, thus determining their Brauer group, and we discuss their correspondence with known classification results for parafermionic topological phases. In Section~\ref{sec:symmetries_of_parafermions} we provide a framework for the incorporation of additional symmetries and extend the preceding analysis to an enriched classification of equivariant $\bbZ_N$-graded central simple algebras, together with a definition of the associated paracohomology invariants. In Section~\ref{sec:stacking} we analyse the behaviour of these invariants under the operation of taking graded tensor products of representative algebras, which we argue corresponds to the physical picture of stacking phases together. This yields the in general non-abelian equivariant $\bbZ_N$-graded Brauer group in terms of group paracohomology, which generalises the group and supergroup cohomology classifications and stacking structures of bosonic and fermionic invertible topological phases, respectively. In Section~\ref{sc:Examples} we take our construction and apply it to some concrete examples, showing that even in relatively simple cases we obtain non-abelian stacking rules. In particular we show that a \(\bbZ_p\)-parafermionic system which features an additional \(\bbZ_p\) bosonic symmetry yields a stacking group \(D_{2p}\), extending a result of Ref.~\cite{2013PhRvB..88h5115M}.

\section{\label{sc:Basics}Parafermions and parafermionic matrix product states}

  In this section we first review the basic commutation relations satisfied by parafermionic modes and their relation to bosonic clock variables of qudit quantum systems. We present the \(\bbZ_N\) parafermion parity symmetry which motivates the consideration of \(\bbZ_N\)-graded vector spaces with a braiding structure that captures parafermionic statistics. Armed with these foundations, we then revisit the description of parafermionic systems from the perspective of parafermionic MPS and discuss the irreducibility of the latter in terms of $\bbZ_N$-graded central simple algebras.

\subsection{Parafermions and $\bbZ_N$ clock models}\label{sec:parafermions_and_clock_models}

We begin by illustrating the basic aspects of \(\bbZ_N\) clock models, also known as planar Potts models \cite{Fradkin1980}. We think of such a model as a system defined on a one-dimensional lattice of length \(L\) comprising (bosonic) quantum spins situated at sites \(1\leq j \leq L\). The spin degrees of freedom can assume \(N\) distinct orientations and possess a \(\bbZ_N\) symmetry generated by the operator which shifts the orientation of the spins by one unit, taken modulo \(N\). One can intuit this as shifting the hour hand on a clock of \(N\) hours. Accordingly, the local Hilbert spaces at each site \(j\) are given by \(\mathcal{H}_j=\bbC^N\). This setup intuitively generalises the transverse field Ising model, in which spin states correspond to up and down directions and which possesses a \(\bbZ_2\) spin flip symmetry. 

An archetypal Hamiltonian for such a model with open boundary conditions is \cite{Fendley_2012}
\begin{equation}
    \label{eq:ClockModelHamiltonian}
    H = -f\sum_{j=1}^L\sum_{m=0}^{N-1} \alpha_m\tau_j^m -J\sum_{j=1}^{L-1}\sum_{m=0}^{N-1}\widehat{\alpha}_m(\sigma_j^\dagger\sigma_{j+1})^m\;,
\end{equation}
where \(f,J\) are real parameters and the other couplings satisfy $\alpha_m^\ast=\alpha_{N-m}$ as well as $\widehat{\alpha}_m^\ast=\widehat{\alpha}_{N-m}$ to ensure hermiticity. Furthermore, the symbols \(\tau\) and \(\sigma\) refer to the \(N\times N\) shift and clock matrices
\begin{equation}\label{eq:clock_and_shift}
    \tau=\begin{pmatrix}
        0&0&\cdots&0&1\\
        1&0&\cdots&0&0\\
        0&1&\cdots &\vdots&\vdots\\
        \vdots&\vdots&\ddots&\vdots&\vdots\\
        0&0&\cdots &1&0
    \end{pmatrix},\quad \sigma=\begin{pmatrix}
        1\\
        &\zeta_N\\
        &&\zeta_N^2\\
        &&&\ddots\\
        &&&&\zeta_N^{N-1}
    \end{pmatrix},
\end{equation}
where \(\zeta_N=e^{\frac{2\pi i}{N}}\) is a primitive \(N\)-th root of unity. Accordingly the operators acting locally at the \(j\)-th site are
\begin{equation}
    \begin{split}
        \tau_j&=1\otimes\cdots\otimes\tau\otimes\cdots\otimes 1\;,\\
        \sigma_j&=1\otimes\cdots\otimes\sigma\otimes\cdots\otimes 1\;,
    \end{split}
\end{equation}
with \(\tau,\sigma\) in the \(j\)-th position for each \(j=1,\dots,L\). The matrices \(\tau,\sigma\) in Eq.~\eqref{eq:clock_and_shift} are essentially \(N\)-dimensional analogues of the Pauli matrices \(\sigma_x,\sigma_z\). They generate the algebra \(M_{N}(\bbC)\) of \(N\times N\) matrices \cite{weyl1950theory,Schwinger2003}, and they satisfy the algebraic relations
\begin{equation}
    \tau^N=I,\quad \sigma^N=I,\quad \sigma\tau=\zeta_N\tau\sigma\;.
\end{equation} 
The spin gradation symmetry which generalises the \(\bbZ_2\) spin flip symmetry of the Ising model is given by
\begin{equation}
    Q = \prod_{j=1}^L \tau_j^\dagger\;.
\end{equation}
In view of $Q^N=I$ this operator implements a global on-site $\bbZ_N$ symmetry via $\sigma_j\mapsto\zeta_N\sigma_j$ under which the Hamiltonian~\eqref{eq:ClockModelHamiltonian} is clearly invariant.

As with the transverse field Ising model, there exists a non-local duality realised by a generalisation of the Jordan-Wigner transformation known as the \emph{Fradkin-Kadanoff transformation}, which maps the local bosonic \(\bbZ_N\) spin degrees of freedom to pairs of \emph{parafermionic} degrees of freedom living at each site \cite{Fradkin1980,Fendley_2012}:
\begin{equation}\label{eq:FK_transformation}
    \xi_{2j-1}=\bigg(\prod_{k=1}^{j-1} \tau_k\bigg) \sigma_j\;,\quad \xi_{2j}=\zeta_N^{{(N-1)}/{2}}\bigg(\prod_{k=1}^{j-1} \tau_k\bigg) \sigma_j\tau_j\;.
\end{equation}
The fact that these operators are formed by strings of the operators \(\sigma_i,\tau_j\) means that even spatially separated operators do not commute, and instead possess the non-local algebraic relations
\begin{equation}
\begin{split}
    \label{eq:ParafermionAlgebra}
    \xi_i^N&=1\;,\quad i=1,\dots,2L\;,\\
    \xi_i\xi_j&=\zeta_N\xi_j\xi_i\;,\quad i<j\;.
\end{split}
\end{equation}
Throughout this paper we will think of parafermionic systems as being constructed from these fundamental degrees of freedom, and typically refer to them as \emph{parafermion modes}. It is important to note that the order of operators matters in Eq.~\eqref{eq:ParafermionAlgebra} whenever $N\geq3$. The only exception is the case $N=2$ where the commutation relations~\eqref{eq:ParafermionAlgebra} reduce to the Clifford algebra of Majorana modes. In what follows we will always assume $N\geq3$, except where explicitly noted.

The transformation Eq.~\eqref{eq:FK_transformation} can be inverted to yield
\begin{equation}
    \tau_j = \zeta_N^{-(N-1)/2} \xi_{2j-1}^\dagger \xi_{2j}\;,\quad \sigma_j^\dagger \sigma_{j+1} = \zeta_N^{-(N-1)/2} \xi_{2j}^\dagger \xi_{2j+1}\;.
\end{equation}
In particular, the former relation allows us to express the \(\bbZ_N\) \emph{parafermionic parity} symmetry generator in terms of the parafermion modes as
\begin{equation}\label{eq:parafermion_parity_operator}
    Q=\prod_{j=1}^L\Bigl[ \zeta_N^{(N+1)/2}  \xi_{2j-1}\xi_{2j}^\dagger\Bigr]\;,
\end{equation}
with corresponding local representations \(Q_j=\zeta_N^{(N+1)/2}\xi_{2j-1} \xi_{2j}^\dagger\) at each site which pairwise commute. This allows us to construct a basis of eigenstates for the chain
\begin{equation}\label{eq:local_charge_operator}
    Q_j\ket{I}=Q_j\ket{i_1\cdots i_j\cdots i_L} = \zeta_N^{i_j}\ket{i_1\cdots i_j\cdots i_L}\,,
\end{equation}
where we think of each \(\ket{i_j}\) for \(j=1,\dots, L\) as having \(\bbZ_N\) charge \(i_j\in\{0,1,\dots,N-1\}\). The space of parafermionic degrees of freedom therefore possesses a $\bbZ_N$ grading structure which generalises the notion of the \(\bbZ_2\) grading by fermion parity in the \(N=2\) case.\footnote{While the word ``parity'' is often reserved for a binary distinction, it is common physics parlance to refer to the \(\bbZ_N\) parafermion charge as parafermion parity.} As operators acting on the \(\ket{i_j}\) states, the parafermion modes \(\xi_{2j-1}\) and \(\xi_{2j}\) themselves carry a \(\bbZ_N\) charge under the action of parafermion parity \(Q\), namely \(Q\xi_l Q^\dagger=\zeta_N\xi_l\) for \(l=1,\dots, 2L\).

For illustrative purposes, consider a simple case of the Hamiltonian Eq.~\eqref{eq:ClockModelHamiltonian} with \(f=0\) and \(\widehat{\alpha}_m=1\) for all \(m=0,\dots, N-1\):
\begin{equation}\label{eq:OrderedPhaseClockHamiltonian}
    H'=-\sum_{j=1}^{L-1}\sum_{m=0}^{N-1} (\sigma_j^\dagger \sigma_{j+1})^m\;.
\end{equation}
This is the Hamiltonian for the \emph{ferromagnetic} clock model representing the ordered phase, since fixing the spin value at a particular site \(j\) completely determines the alignment of all other spins \cite{Alexandradinata:2016PhRvB..94l5103A}. There are thus \(N\) degenerate ground states, each permuted by the action of the symmetry generator \(Q\). In terms of the parafermion modes the Hamiltonian Eq.~\eqref{eq:OrderedPhaseClockHamiltonian} is
\begin{equation}\label{eq:TopologicalPhaseClockHamiltonian}
    H'=-\sum_{j=1}^{L-1}\sum_{m=0}^{N-1} \big(\zeta_N^{(1-N)/2} \xi_{2j}^\dagger \xi_{2j+1}\big)^m\;.
\end{equation}
One can see that the parafermion modes \(\xi_1\) and \(\xi_{2L}\) at the far left and right edges of the chain do not appear in the Hamiltonian Eq.~\eqref{eq:TopologicalPhaseClockHamiltonian}, and instead there is a pairing term between the even-indexed \(\xi_{2j}\) on the right of site \(j\) with its immediate odd-indexed neighbour \(\xi_{2j+1}\) on the left of site \(j+1\) for \(j=1,\dots, L-1\). One can furthermore show that \cite{Fendley_2012}
\begin{equation}
    [H',\xi_1]=0,\quad [H',\xi_{2L}]=0,
\end{equation}
together with \(Q\xi Q^\dagger = \zeta_N \xi\) for \(\xi\in\{\xi_1,\xi_{2L}\}\). Since these ``dangling'' edge modes which remain unpaired in this phase do not feature in the Hamiltonian and commute with all other terms, they constitute zero energy (massless) modes of definite parity under \(Q\).

\begin{figure}
    \centering
        \begin{subfigure}[t]{0.45\linewidth}
            \centering
            \begin{tikzpicture}[thick]
            \def\semimajA{0.4}
            \def\semiminB{0.3}
            \def\sitesepfactor{1.3}
            \def\lsep{0.75}
            \pgfmathsetmacro{\foci}{sqrt((\semimajA)^2-(\semiminB)^2)}
            \node (FigLabelA) at (\sitesepfactor-1,0) {a)};
            \foreach \j in {1,...,3} {
                \node[ellipse, draw=black!70, fill=cool_turq!50, minimum width=\semimajA*2 cm, minimum height=\semiminB*2 cm] (\j) at (\sitesepfactor*\j,0) {};
                \node (sitelabel\j) at (\sitesepfactor*\j,-\lsep) {\(\j\)};
                \node[circle, fill=black, minimum size=0.15cm, inner sep=0pt] (LMode\j) at (\sitesepfactor*\j-\foci,0) {};
                \node[circle, fill=black, minimum size=0.15cm, inner sep=0pt] (RMode\j) at (\sitesepfactor*\j+\foci,0) {};
                \node[font=\small] (labelL\j) at (\sitesepfactor*\j-\sitesepfactor*\foci,\lsep) {\(\xi_{\the\numexpr\j*2-1\relax}\)};
                \node[font=\small] (labelR\j) at (\sitesepfactor*\j+\sitesepfactor*\foci,\lsep) {\(\xi_{\the\numexpr\j*2\relax}\)};
                }
            \foreach \j in {1,...,2} {
                \pgfmathadd{\j}{1}\pgfmathsetmacro{\k}{\pgfmathresult};
                \draw[very thick] (\sitesepfactor*\j+\foci,0) to (\sitesepfactor*\k-\foci,0);
            }
            \node (4) at (\sitesepfactor*4,0) {\(\cdots\)};
            \draw[very thick] (\sitesepfactor*3+\foci,0) to (\sitesepfactor*4-\sitesepfactor*\foci,0);
            \node[ellipse, draw=black!70, fill=cool_turq!50, minimum width=\semimajA*2 cm, minimum height=\semiminB*2 cm] (5) at (\sitesepfactor*5,0) {};
            \node[circle, draw=black, fill=black, minimum size=0.15cm, inner sep=0pt] (LModeN) at (\sitesepfactor*5-\foci,0) {};
            \node[circle, draw=black, fill=black, minimum size=0.15cm, inner sep=0pt] (RModeN) at (\sitesepfactor*5+\foci,0) {};
            \node[font=\small] (labelL_L) at (\sitesepfactor*5-\sitesepfactor*\foci,\lsep) {\(\xi_{2L-1}\)};
            \node[font=\small] (labelR_L) at (\sitesepfactor*5+\sitesepfactor*\foci,\lsep) {\(\xi_{2L}\)};
            \node (sitelabelN) at (\sitesepfactor*5,-\lsep) {\(L\)};
            \draw[very thick] (\sitesepfactor*4+\sitesepfactor*\foci,0) to (\sitesepfactor*5-\foci,0);
        \end{tikzpicture}
        \end{subfigure}
        \hfill
        \begin{subfigure}[t]{0.45\linewidth}
            \centering
            \begin{tikzpicture}[thick]
            \def\semimajA{0.4}
            \def\semiminB{0.3}
            \def\sitesepfactor{1.3}
            \def\lsep{0.75}
            \pgfmathsetmacro{\foci}{sqrt((\semimajA)^2-(\semiminB)^2)}
            \node (FigLabelB) at (\sitesepfactor-1,0) {b)};
            \foreach \j in {1,...,3} {
                \node[ellipse, draw=black!70, fill=cool_turq!50, minimum width=\semimajA*2 cm, minimum height=\semiminB*2 cm] (\j) at (\sitesepfactor*\j,0) {};
                \node (sitelabel\j) at (\sitesepfactor*\j,-\lsep) {\(\j\)};
                \node[circle, draw=black, fill=black, minimum size=0.15cm, inner sep=0pt] (LMode\j) at (\sitesepfactor*\j-\foci,0) {};
                \node[circle, draw=black, fill=black, minimum size=0.15cm, inner sep=0pt] (RMode\j) at (\sitesepfactor*\j+\foci,0) {};
                \node[font=\small] (labelL\j) at (\sitesepfactor*\j-\sitesepfactor*\foci,\lsep) {\(\xi_{\the\numexpr\j*2-1\relax}\)};
                \node[font=\small] (labelR\j) at (\sitesepfactor*\j+\sitesepfactor*\foci,\lsep) {\(\xi_{\the\numexpr\j*2\relax}\)};
                \draw[very thick] (LMode\j) to (RMode\j);
                }
            \node (4) at (\sitesepfactor*4,0) {\(\cdots\)};
            \node[ellipse, draw=black!70, fill=cool_turq!50, minimum width=\semimajA*2 cm, minimum height=\semiminB*2 cm] (5) at (\sitesepfactor*5,0) {};
            \node[circle, fill=black, minimum size=0.15cm, inner sep=0pt] (LModeN) at (\sitesepfactor*5-\foci,0) {};
            \node[circle, fill=black, minimum size=0.15cm, inner sep=0pt] (RModeN) at (\sitesepfactor*5+\foci,0) {};
            \node[font=\small] (labelL_L) at (\sitesepfactor*5-\sitesepfactor*\foci,\lsep) {\(\xi_{2L-1}\)};
            \node[font=\small] (labelR_L) at (\sitesepfactor*5+\sitesepfactor*\foci,\lsep) {\(\xi_{2L}\)};
            \node (sitelabel_L) at (\sitesepfactor*5,-\lsep) {\(L\)};
            \draw[very thick] (\sitesepfactor*5-\sitesepfactor*\foci,0) to (\sitesepfactor*5+\foci,0);
            \end{tikzpicture}          
        \end{subfigure}
    \caption{Schematic depiction of a parafermion chain with open boundary conditions. Each physical site \(j\) is represented by an ellipse which is resolved into a pair of parafermion modes \((\xi_{2j-1},\xi_{2j})\). The topological phase shown in (a) features bonds between immediate neighbours on adjacent sites, with unpaired edge modes \(\xi_1\) and \(\xi_{2L}\). The trivial phase depicted in (b) shows a bond within each pair \((\xi_{2j-1},\xi_{2j})\) at the same site \(j\), and there are no unpaired massless edge modes.}
    \label{fig:topological_vs_trivial_parafermion_chain}
\end{figure}
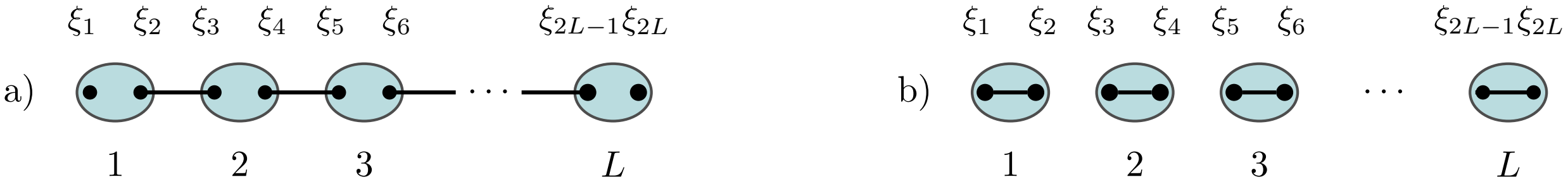

As we have now seen, the existence of the Fradkin-Kadanoff duality \cite{Fradkin1980} affords a dictionary between gapped bosonic phases and parafermionic phases. This correspondence was exploited in Ref.~\cite{Bondesan:2013JSMTE..10..024B} to classify topological phases of parafermions in terms of possible symmetry breaking patterns of the dual bosonic \(\bbZ_N\) symmetry down to a subgroup \(\bbZ_{N/n}\), for any divisor \(n\) of \(N\).\footnote{An entanglement-based approach to the classification problem was discussed in Ref.~\cite{2013PhRvB..88h5115M}.} There it was shown that -- unlike in the fermionic case -- there exist phases which may exhibit spontaneous symmetry breaking of the parafermion parity symmetry. To formulate the precise result, we recall an important concept from number theory: a divisor \(n\) of \(N\) is said to be a \emph{unitary divisor} if \(\gcd(n,N/n)=1\). The parafermion phases which correspond to the breaking of \(\bbZ_N\) down to \(\bbZ_{N/n}\) in the dual bosonic picture are purely topological when \(n\) is a unitary divisor of \(N\), whereas parafermion phases labelled by non-unitary divisors exhibit symmetry breaking, potentially in conjunction with topological protection \cite{2013PhRvB..88h5115M,Bondesan:2013JSMTE..10..024B} (see also \cite{Alexandradinata:2016PhRvB..94l5103A}).

To be explicit, for a unitary divisor \(n\) of \(N\) Ref.~\cite{2013PhRvB..88h5115M} considers powers of the parafermion modes
\begin{equation}\label{eq:xi_k_intro}
    \xi_l^k=\xi_l^{N/n}\,,\quad l=1,\dots, 2L,
\end{equation}
along with the corresponding powers of the global charge operator \(Q^k=Q^{N/n}\), and argues that there is a trivial and non-trivial phase associated to each \(n\) based on considerations of fractionalisation of the charge operator \(Q^k=Q^k_LQ^k_R\) on the left and right boundaries of an open system. Specifically if the boundary charge at, say, the right boundary takes the form of a product of a bosonic operator and \(\xi_{2L}^k\), then this indicates a non-trivial phase. This may be intuitively thought of as the presence of unpaired massless boundary modes of the form \(\xi^k\). The algebra generated by these modes is accordingly a subalgebra of Eq.~\eqref{eq:ParafermionAlgebra}. This basic observation generalises to parafermionic zero-modes that are not strictly localised at a single boundary site \cite{Fendley_2012}.
  
Since the Fradkin-Kadanoff transformation is analogous to the Jordan-Wigner transformation in its non-locality, it is unsurprising that it bears witness to a correspondence between symmetry breaking bosonic phases on the one hand and topologically non-trivial parafermionic phases on the other, just as for the Majorana case. It was furthermore shown in Ref.~\cite{2013PhRvB..88h5115M} that combining two non-trivial parafermion chains in the same phase together yields a chain in the trivial phase, demonstrating that parafermionic topological phases are indeed invertible with a  \(\bbZ_2\) stacking structure reminiscent of the Majorana chain. We thus see that while the Fradkin-Kadanoff duality provides a set correspondence between gapped phases of bosons and parafermions, it does not preserve invertibility. It was furthermore shown that, at least in the case of \(N\) prime, the presence of an additional bosonic \(\bbZ_N\) symmetry leads to a non-abelian stacking structure \cite{2013PhRvB..88h5115M}, which is not surprising in view of the intrinsic ordering dependence in the algebra of parafermion modes in Eq.~\eqref{eq:ParafermionAlgebra}.

In the remaining parts of this section we cover the mathematical and physical prerequisites to revisit the classification of parafermionic phases from the perspective of $\bbZ_N$-graded algebras.

\subsection{\label{sc:GradedVectorSpaces}Graded vector spaces and algebras}

In Section~\ref{sec:parafermions_and_clock_models} we showed that the construction of parafermionic phases naturally leads to a consideration of Hilbert spaces possessing a \(\bbZ_N\)-grading due to the intrinsic parafermion parity symmetry. For mathematical clarity we now introduce some important aspects of graded vector spaces and establish some notation. A \(\bbZ_N\)-graded vector space \(V\) has a natural direct sum decomposition\footnote{We assume all vector spaces are finite-dimensional unless otherwise stated.}
\begin{equation}
    \label{eq:GradingStructure}
    V=V_0\oplus V_1 \oplus\cdots\oplus V_{N-1}\;.
\end{equation}
Non-zero vectors in a given component \(V_k\) are \emph{homogeneous}, and we say they have \emph{parity} or \emph{degree} \(k\). This generalises the notion of even and odd vectors in super vector spaces that appears in the context of fermions (\(N=2\)). The parity of a homogeneous vector \(\ket{v}\) is denoted by \(|\ket{v}|\in\{0,1,\dots,N-1\}\) or simply \(|v|\) when not ambiguous. In what follows we shall frequently assume a basis of homogeneous vectors \(\{\ket{i}\}_{i=1,\dots,\dim V}\) is always ordered according to parity, so that \(|i|\leq|j|\) for \(i<j\). For brevity we often simply say ``graded'' to mean \(\bbZ_N\)-graded wherever it is clear from context; where confusion or ambiguity might arise, or where we treat vector spaces with different gradings, we shall be precise about which group the grading is with respect to. Where necessary we will write \(|\cdot|_N\) to denote the parity with respect to the \(\bbZ_N\) grading.

We equip vector spaces with a \emph{graded tensor product} operation \(-\grotimes-\). On the level of vector spaces it is the same as the ordinary tensor product \(-\otimes-\), but with respect to the grading structure \eqref{eq:GradingStructure} we have
\begin{equation}
    (V\grotimes W)_k = \bigoplus_{i,j\in \bbZ_N\,:\,i+j=k} V_i\grotimes W_j\;.
\end{equation}
Equivalently, the graded tensor product \(\ket{v}\grotimes\ket{w}\in V\grotimes W\) of two homogeneous vectors \(\ket{v}\in V\) and \(\ket{w}\in W\) is again a homogeneous vector, and its parity is given by \(|v|+|w|\), taken modulo \(N\). The difference between \(\grotimes\) and \(\otimes\) arises in relation to the canonical braiding isomorphism defined on a basis of homogeneous vectors by
\begin{equation}\label{eq:para_reordering}
\begin{split}
    \braid_{V,W}: V\grotimes W &\to  W\grotimes V\\
    \ket{i}\grotimes\ket{j} &\mapsto \zeta_N^{|i||j|}\ket{j}\grotimes\ket{i}\;,
\end{split}
\end{equation}
where \(\zeta_N=e^{\frac{2\pi i}{N}}\) as in Eq.~\eqref{eq:ParafermionAlgebra}.\footnote{Note that in principle one can define an isomorphism as in Eq.~\eqref{eq:para_reordering} with a different choice of primitive root of unity. We make the present choice in view of the parafermion algebra of Eq.~\eqref{eq:ParafermionAlgebra}.} This map \(\braid\) is precisely what allows us to physically interpret grade \(k\) vectors as having parafermionic parity \(k\), since the above relation captures parafermionic exchange statistics. 

One can see that the statistics encoded by \(\rho\) are a straightforward generalisation of the \(N=2\) case, but important differences appear for \(N>2\). For instance, we see that \(\braid_{V,W}^{-1}\neq\braid_{W,V}\) in general, whereas these maps are always equal for \(N=2\). This reflects the fact that \(\zeta_2^{-1}=\zeta_2\), whereas \(\zeta_N^{-1}\neq\zeta_{N}\) for \(N>2\). Another way of stating this is that Eq.~\eqref{eq:para_reordering} defines a \emph{braiding} natural isomorphism on the monoidal category of (finite-dimensional) graded vector spaces which in particular makes the category of super vector spaces into a \emph{symmetric} monoidal category, but in the \(N>2\) case the braiding is not symmetric. This has ramifications for the structure of algebras of operators on graded vector spaces and how graded tensor products of these graded algebras behave. This in turn has implications for the invariants associated to topological phases of parafermions, which we construct in Sections~\ref{subsec:paracohomology} and \ref{sec:equivariant_algebra_classification}, and the group structure that the invariants possess under the operation of stacking phases together, as we will show in Section~\ref{sec:stacking}. 

The isomorphism \(\braid\) in Eq.~\eqref{eq:para_reordering} will often be referred to as the parafermionic reordering. As in Ref.~\cite{Turzillo:2019PhRvB..99c5103T}, we will permit ourselves to freely commit abuses of notation and use the same symbol \(\braid\), unadorned with subscripts, to mean multiple applications of the isomorphism \(\braid\) where relevant.\footnote{This is permissible because the precise order of each subsequent application is irrelevant due to the hexagon identity for braided monoidal categories.}

As in the case of ordinary vector spaces, we can define the dual space \(V^*\) to \(V\), which is the vector space of linear functionals \(V\to\bbC\). This gives us a notion of contraction given by the canonical map
\begin{equation}\label{eq:graded_vector_contraction}
    \begin{split}
        \cC: V^* \grotimes V &\to \bbC\\
        \bra{\psi}\grotimes\ket{\phi} &\mapsto \braket{\psi|\phi}\;.
    \end{split}
\end{equation}
In particular, if we denote a basis of \(V\) by \(\{\ket{i}\}_{i=1,\dots,\dim{V}}\) with \(|i|\coloneqq|\ket{i}|\), then the dual space \(V^*\) has a canonical corresponding basis consisting of dual vectors \(\bra{i}\) with degree \(|\bra{i}|=-|i|\), defined by their linear action on \(V\) by the contraction mapping \(\braket{i|j}=\delta_{i,j}\). In a more general tensor product involving several factors, in order to contract \(V^*\) and \(V\) we need to first apply the parafermionic reordering operator \(\braid\) as many times as necessary until we can isolate \(V^*\grotimes V\). As with the symbol \(\braid\), we freely commit a similar abuse of notation and simply refer to this entire procedure using the symbol \(\cC\).

By way of the canonical isomorphism outlined in Eq.~\eqref{eq:para_reordering} and the canonical contraction in Eq.~\eqref{eq:graded_vector_contraction} we may naturally express linear operators on \(V\) as elements of \(V\grotimes V^*\). Concretely, this means we can expand a linear operator \(M\in\Endo{(V)}\) in a suitable homogeneous basis as
\begin{equation}
    M = \sum_{i,j} M_{ij} \ket{i}\grotimes\bra{j} \in V\grotimes V^*\;.
\end{equation}
The algebra $\Endo{(V)}$ of operators on \(V\) thus becomes a \emph{graded algebra}, with the parity of the elementary matrices $E_{ij}=\ket{i}\grotimes\bra{j}$ given by $|E_{ij}|=|i|-|j| \mod N$. The homogeneous elements of this graded algebra are thus represented by tensors \(M\) with a block structure enforced by the condition $M_{ij}=0$ whenever \(|i|-|j|\neq|M|\). In other words, homogeneous maps \(M\) of degree \(|M|\) satisfy \(M(V_j)\subseteq V_{j+|M|}\). If \(V\) has dimension \(D=D_0+\dots +D_{N-1}\), then this means \(\Endo{(V)}\) is realised as a matrix algebra \(\cM=M_D(\bbC)\) of \(D\times D\) matrices, with the grading illustrated by
\begin{equation}\label{eq:checkerboard}
    \begin{pmatrix}
        \ast & & &\\
        & \ast & &\\
        & & \ddots &\\
        & & & \ast
    \end{pmatrix} \in \cM_0\;,\quad\begin{pmatrix}
        &&&\ast\\
        \ast &\\
        &\ddots&\\
        &&\ast&
    \end{pmatrix} \in \cM_1\;,\quad \begin{pmatrix}
        &\ast&&\\
        &&\ddots&\\
        &&&\ast\\
        \ast&&&
    \end{pmatrix} \in \cM_{N-1}\;,
\end{equation}
where in \(\cM_j\) the asterisks represent \(D_{i+j}\times D_{i}\) block matrices. This is referred to as the \emph{checkerboard grading} \cite{koc_structure_2012}. Whenever we consider an endomorphism algebra of a graded vector space, we always have this kind of grading in mind. Note also that the degree is additive with respect to multiplying homogeneous matrices.

The algebra multiplication rule on a graded tensor product of graded algebras is obtained by applying the contraction map \(\cC\) defined in Eq.~\eqref{eq:graded_vector_contraction}, which implicitly includes the parafermionic reordering operator \(\braid\). For the algebra of operators on the tensor product space \(V\grotimes W\), the resulting multiplication rule for homogeneous elements is
\begin{equation}\label{eq:graded_tensor_algebra_prod}
    (M\grotimes T)\cdot(M'\grotimes T')= \zeta_N^{|T||M'|} (M\cdot M')\grotimes (T\cdot T')\;,
\end{equation}
which generalises the notion of a superalgebra. The fact that the graded tensor product of algebras has this structure naturally reflects the nature of parafermionic degrees of freedom and sets it apart from algebras of local operators in bosonic -- or indeed fermionic -- systems. It furthermore plays a decisive role when treating the algebra of local operators for a combined system, which we will see play out in our analysis of stacking laws in Section~\ref{sc:GCSATypes} and Section~\ref{sec:stacking} in the absence and presence of additional symmetries beyond $\bbZ_N$ parity.

\subsection{\label{sc:ParafermionicMPS}Parafermionic matrix product states}

The discussion of parafermionic matrix product states (MPS) has been pioneered in a series of works \cite{Xu:2017PhRvB..95s5122X, Xu:2018PhRvB..97c5160X} that build on earlier ideas for fermionic MPS \cite{Fidkowski:2011PhRvB..83g5103F,Bultinck:2017PhRvB..95g5108B}, which in turn extend the MPS formalism for classifying bosonic symmetry-protected topological phases \cite{Sanz:2009PhRvA..79d2308S,Schuch:2011PhRvB..84p5139S,cirac_matrix_2021}. We will briefly review this structure to motivate our later classification of parafermion phases in terms of equivariant $\bbZ_N$-graded (central simple) algebras.

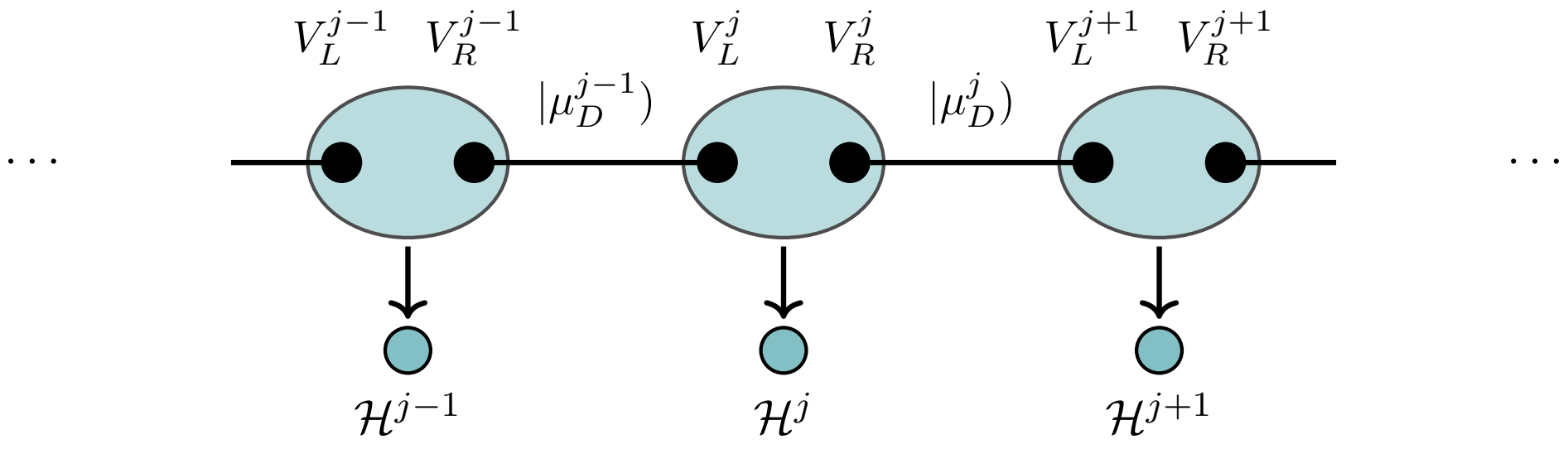
\begin{figure}
    \centering
    \begin{tikzpicture}[thick]
        \def\semimajA{0.8}
        \def\semiminB{0.6}
        \def\sitesepfactor{3}
        \def\labelsep{.5}
        \pgfmathsetmacro{\foci}{sqrt((\semimajA)^2-(\semiminB)^2)}
        \node (0) at (0,0) {\(\cdots\)};
        \foreach \j in {1,...,3} {
            \node[ellipse, draw=black!70, fill=cool_turq!50, minimum width=\semimajA*2 cm, minimum height=\semiminB*2 cm, outer sep=2pt] (\j) at (\sitesepfactor*\j,0) {};
            \node[circle, draw=black, fill=cool_turq!90, outer sep=2pt] (PhysicalSpace\j) at (\sitesepfactor*\j,-1.5) {};
            \node[circle, draw=black, fill=black, minimum size=0.3cm, inner sep=0pt, outer sep=0pt] (LMode\j) at (\sitesepfactor*\j-\foci,0) {};
            \node[circle, draw=black, fill=black, minimum size=0.3cm, inner sep=0pt, outer sep=0pt] (RMode\j) at (\sitesepfactor*\j+\foci,0) {};
            \draw[->, very thick] (\j) -- (PhysicalSpace\j);
            }
        \node (4) at (\sitesepfactor*4,0) {\(\cdots\)};
        \node[font=\small] (labelL1) at (\sitesepfactor-\foci,1) {\(V^{j-1}_L\)};
        \node[font=\small] (labelR1) at (\sitesepfactor+\foci,1) {\(V^{j-1}_R\)};
        \node[font=\small] (labelL2) at (\sitesepfactor*2-\foci,1) {\(V^{j}_L\)};
        \node[font=\small] (labelR2) at (\sitesepfactor*2+\foci,1) {\(V^{j}_R\)};
        \node[font=\small] (labelL3) at (\sitesepfactor*3-\foci,1) {\(V^{j+1}_L\)};
        \node[font=\small] (labelR3) at (\sitesepfactor*3+\foci,1) {\(V^{j+1}_R\)};
        \node (PhysicalSpaceLabel1) at (\sitesepfactor,-1.5-\labelsep) {\(\cH^{j-1}\)};
        \node (PhysicalSpaceLabel2) at (\sitesepfactor*2,-1.5-\labelsep) {\(\cH^{j}\)};
        \node (PhysicalSpaceLabel3) at (\sitesepfactor*3,-1.5-\labelsep) {\(\cH^{j+1}\)};
        \draw[very thick] (\sitesepfactor*\foci,0) to (LMode1);
        \draw[very thick] (RMode1) to (LMode2);
        \draw[very thick] (RMode2) to (LMode3);
        \draw[very thick] (RMode3) to (\sitesepfactor*4-\sitesepfactor*\foci,0);
        \node[font=\small] (Bond1) at (\sitesepfactor+0.5*\sitesepfactor,.5) {\(|\mu_D^{j-1})\)};
        \node[font=\small] (Bond2) at (2*\sitesepfactor+0.5*\sitesepfactor,.5) {\(|\mu_D^j)\)};
    \end{tikzpicture}
    \caption{A matrix product state is built by associating virtual spaces \(V^j_L=(V^j)^*, V^j_R=V^j\) on the left and right of each physical site \(j\), and then applying a linear map to project maximally entangled pair states \(|\mu^j_D)=\sum_{i=1}^{D}|\alpha_i)_j\grotimes|\alpha_i)_{j+1}\) situated between sites onto the physical Hilbert spaces \(\cH^j\).}
    \label{fig:MPS_entangled_pair_to_physical_projection}
\end{figure}

A parafermionic matrix product state (pMPS) is built from rank-3 local tensors
\begin{equation}\label{eq:pMPS_local_tensors}
    A = \sum_{i_j,\alpha \beta} A^{i_j}_{\alpha\beta} |\alpha)_{j} \ket{i_j}_{j} (\beta|_{j+1} \in V^j\grotimes \mathcal{H}^j\grotimes \left(V^{j+1}\right)^*\;,
\end{equation}
associated to each physical site \(j\). Here \(V^j\cong\bbC^{D_j}\) is the \emph{virtual} or \emph{auxiliary} space wherein a basis element is notationally distinguished by the rounded ket \(|\alpha)\) and a dual basis element by a rounded bra \((\beta|\). The physical Hilbert space at the site \(j\) is \(\mathcal{H}^j\), with orthonormal basis vectors \(\ket{i_j}\). The MPS tensors \(A\) can be constructed by applying a linear map to maximally entangled pair states living on the bonds between adjacent sites \(j\) and \(j+1\) \cite{Schuch:2011PhRvB..84p5139S}. A schematic depiction of this can be seen in Figure~\ref{fig:MPS_entangled_pair_to_physical_projection}. In the parafermionic setting, all of these spaces are \(\bbZ_N\)-graded vector spaces. The formalism is the same for bosonic MPS, however in that case the vector spaces in question do not have a grading and consequently the graded tensor products in Eq.~\eqref{eq:pMPS_local_tensors} would become ordinary tensor products. In principle, each local tensor may have some site dependence and be written \(A[j]\), though for our purposes we are considering the translationally invariant case where each site possesses the same local tensor \(A\). We note that this notion requires some careful consideration of what happens at the ends of a chain.

By taking products of the local tensors Eq.~\eqref{eq:pMPS_local_tensors} across all sites \(j=1,\dots,L\) and then contracting across the virtual indices we obtain a matrix product state
\begin{equation}
    \begin{split}
        \ket{\psi}=\cC_v(A\grotimes A\grotimes\cdots \grotimes A)\;,
    \end{split}
\end{equation}
where the \textit{ad hoc} symbol \(\cC_v\) denotes contraction of the virtual indices. It is understood that in the parafermionic setting this implicitly contains the parafermionic reordering isomorphism \(\braid\) of Eq.~\eqref{eq:para_reordering}.

In a bosonic MPS we may furthermore contract the \(|\alpha)_1\) term with the \((\beta|_{L+1}\) term under the identification \(L+1\sim1\), which yields a state with periodic boundary conditions
\begin{equation}\label{eq:bosonic_MPS}
    \ket{\psi} = \sum_{\{i_j\}} \mathrm{tr}\big(A^{i_1} A^{i_2}\cdots A^{i_L}\big)\ket{i_1 i_2 \cdots i_L}\;.
\end{equation}
Note that this requires moving \((\beta|_{L+1}\) past all of the other constituent terms in the product. In the bosonic case all of the different possible tensor product orderings are trivially isomorphic, so reordering does not produce any phase factors as it does in the graded setting. 

One may furthermore specify different kinds of boundary conditions by instead inserting a closure matrix \(C\) into the trace in Eq.~\eqref{eq:bosonic_MPS}, forming a generalised MPS \(\ket{\psi_C}\). A translationally invariant (bosonic) MPS is said to be \emph{injective} \cite{Schuch:2011PhRvB..84p5139S} if there exists an \(L_0\in\mathbb{N}\) such that the map
\begin{equation}
    \begin{split}
        \Gamma_L:\Endo{V} & \to \mathcal{H}^{\otimes L}\\
        C &\mapsto \ket{\psi_C}=\sum_{\{i_j\}} \mathrm{tr}\big(CA^{i_1} A^{i_2}\cdots A^{i_L}\big)\ket{i_1 i_2 \cdots i_L}
    \end{split}
\end{equation}
is injective for all \(L>L_0\). On algebraic grounds this means that products of the local tensors \(A^i\) span the full matrix algebra \(M_{D}(\bbC)\) of \(D\times D\) complex matrices \cite{Schuch:2011PhRvB..84p5139S}. If \(\ket{\psi}\) is a translationally invariant periodic MPS and there exists a matrix \(C\) which is not proportional to the identity, and which furthermore commutes with every \(A^i\), then an application of Schur's Lemma implies that the \(A^i\) cannot span the full matrix algebra. Hence the MPS can be decomposed, and we therefore see that injectivity of a matrix product state corresponds to \emph{irreducibility}. Note that this relies on the fact that \(M_{D}(\bbC)\) is a central simple algebra over \(\bbC\) \cite{Beachy1999-bj}. We will return to this point at the end of this section and later in Section~\ref{sc:GradedAlgebras} when we adapt this perspective to the graded setting.

For a parafermionic MPS, we perform a contraction of the right virtual space at a given site \(j\) with the left virtual space of its immediate neighbour at site \(j+1\), but we do not contract the \(|\alpha)_1\) and \((\beta|_{L+1}\) edge terms. Note that as it stands \((\beta|_{L+1}\) is an abuse of notation since we have not defined \(V^{L+1}\). Such a virtual space contraction allows us to extend the technology of bosonic tensor networks to parafermionic tensor networks. In this setting we also observe that if each of the individual local tensors \(A\) has a well defined parity \(|A|\) then so will the resulting graded tensor product, and hence the resulting state \(\ket{\psi}\) formed via the contraction.

For simplicity we will work in a ``gauge'' in which all the local tensors of the pMPS have degree zero. This generalises from the fermionic setting in which the rank-3 tensors constituting a fermionic MPS are taken to be even \cite{Bultinck:2017PhRvB..95g5108B}. This guarantees that the parafermion parity of the associated state does not depend on the chain length \(L\). The contracted state then takes the general form
\begin{equation}\label{eq:open_pMPS}
    \ket{\psi} = \sum_{\{i_j\},\,\alpha,\beta} \big(A^{i_1}A^{i_2}\cdots A^{i_L}\big)_{\alpha\beta}\,|\alpha)\ket{i_1 i_2 \cdots i_L} (\beta|\;.
\end{equation}
States with different boundary conditions can be constructed by specifying a \emph{closure tensor}, which we take as a definite parity tensor of the form\footnote{Note that the order of \(\kappa\) and \(\lambda\) in Eq.~\eqref{eq:closure_matrix} is a convention such that no phase factors appear when the closure matrix is used to close a parafermionic MPS.}
\begin{equation}\label{eq:closure_matrix}
    C_q = \sum_{\kappa,\lambda} C_{q,\kappa\lambda} (\lambda|_1\grotimes |\kappa)_{L+1}\;,
\end{equation}
such that \(C_{q,\kappa\lambda}=0\) whenever \(|\kappa|-|\lambda|\neq q\). Different choices of closure tensor \(C_q\) with corresponding grade label \(q\in \bbZ_N\) result in states with overall definite parity \(q\in\bbZ_N\). Since the local rank-3 tensors \(A^i_{\alpha\beta}\) are even by construction, permuting the \(|\kappa)_{L+1}\) term past each constituent vector in the graded tensor product \(A^{i_1}\grotimes\cdots\grotimes A^{i_L}\) does not produce any phase factor. After contracting we are left with
\begin{equation}\label{eq:closed_pMPS}
    \ket{\psi_{C_q}} = \sum_{\{i_j\}} \mathrm{tr}\big(C_q A^{i_1}A^{i_2}\cdots A^{i_L}\big)\ket{i_1 i_2 \cdots i_L}\;.
\end{equation}

\subsection{Standard form of parafermionic matrix product states}\label{sec:pMPS_standard_form}

With the general expression given in Eq.~\eqref{eq:open_pMPS} there now comes a question of what structure these states possess and what kind of form the local tensors take. It was shown in Ref.~\cite{Xu:2017PhRvB..95s5122X} that a \(\bbZ_N\)-parafermionic MPS local tensor, up to local gauge equivalences, can be written compactly in a standard form as
\begin{equation}
    A^i=\diag{(B_0^i, B_1^i,\dots,B_{N-1}^i)}\cdot (X_N^{|i|}\otimes I)\;,
\end{equation} 
where \(B_r^i\) is a sub-block matrix and \(X_N=\tau^\dagger\) is an \(N\times N\) shift matrix
\begin{equation}
    X_N=\sum_{i=0}^{N-1}\ket{i{-}1}\bra{i}=\begin{pmatrix}
        0&1&\cdots &0\\
        0&0&\ddots & \vdots\\
        \vdots& \vdots  & \ddots& 1\\
        1 & 0 &  \cdots & 0
    \end{pmatrix}\;.
\end{equation}
For the sake of illustration, we present the matrix form of \(A^i\) for different values of \(|i|=0,1,\dots, N-1\):
\begin{equation}\label{eq:pMPS_general_block_matrix}
    \begin{split}
        A^i &= \begin{pmatrix}
            B_{0}^i & 0 & \,\;\;\cdots\,\;\;  & 0\\
            0 & B_1^i & \ddots  & \vdots\\
            \quad\vdots\quad & \vdots &\ddots & 0 \\
            0 & 0 & \cdots &  B_{\!N-1}^i
        \end{pmatrix} \quad\text{for } |i|=0,\\
        A^i &= \begin{pmatrix}
            0 & B_0^i & \cdots & 0 \\
            0 & 0  & \ddots & \vdots\\
            \vdots  &\vdots & \ddots & B_{\!N-2}^i \\
            B_{\!N-1}^i & 0 &  \,\;\;\cdots\,\;\; & 0
        \end{pmatrix} \quad\text{for } |i|=1,\\
        &\quad\quad\quad\quad\quad\quad\quad\vdots\\
        A^i &= \begin{pmatrix}
            0 & \cdots & 0 & B_0^i\\
            B_1^i & \ddots & \vdots & 0\\
            \quad\vdots\quad & \ddots & 0 & \quad\vdots\quad \\
            0 & \cdots & B^i_{\!N-1}  & 0
        \end{pmatrix} \quad\text{for } |i|=N-1\;.
    \end{split}
\end{equation}
Note that the shift matrix \(X_N\) is raised to the power \(|i|\), which is the parity of the physical state \(\ket{i}=\ket{i_j}\) at the corresponding site of the one-dimensional chain. If we view the matrices \(A^i\) as elements of a \(\bbZ_N\)-graded matrix algebra each has degree \(|A^i|=-|i|\). This is by construction, so that the 3-index tensors \(A^i_{\mu\nu}|\mu)\ket{i}(\nu|\) situated at each site have degree zero. The effect of this construction is that the parity of the state \(\ket{i_j}\) at site \(j\) of the chain can be obtained by acting with the local parafermion parity symmetry, which pulls through to an action on the entanglement degrees of freedom via
\begin{equation}
    Q_N^{-1} A^i Q_N = \zeta_N^{|i|} A^i\;,
\end{equation}
where \(Q_N=Z_N\otimes I\) and \(Z_N=\mathrm{diag}(1,\zeta_N,\dots,\zeta_N^{N-1})\) is the clock matrix.

If the matrices possess an invariant subspace then the structure of the local tensors may further be refined. This is dependent on the commutation relations between the projector \(P\) onto the invariant subspace and powers of the virtual charge matrix \(Q_N\) representing the parafermion parity symmetry. In particular, if \([P,Q_N^{m}]\neq0\) for all divisors \(m\) of \(N\) smaller than a certain divisor \(n\) such that \([P,Q_N^n]=0\) (i.e.\ \(n\) is the minimal divisor such that \(P\) commutes with the corresponding charge matrix), a gauge equivalence of local tensors can be implemented such that sub-block matrices can be identified modulo \(k=N/n\) \cite{Xu:2018PhRvB..97c5160X}:
\begin{equation}
    B_r^i = B^i_{r+k}\;.
\end{equation}
When \(n\) is a unitary divisor then a local parafermion parity preserving gauge transformation brings the pMPS local tensors into the standard form \cite{Xu:2018PhRvB..97c5160X}
\begin{equation}\label{eq:general_MPS_A_n}
    A^i=X_n^{|i|}\otimes B^i\;,
\end{equation}
where \(B^i=\diag{(B_0^i,\dots,B_{k-1}^i)}\cdot (X_k\otimes I)\). In this form we see that all local tensors commute with any power of the shift matrices \(X_n\otimes I\), so it is made manifest that the local tensors define a \(\bbZ_n\)-injective MPS \cite{schuch_peps_2010, cirac_matrix_2021}. If one were to interpret \(A^i\) as tensors for a bosonic MPS, the fact that there exists a matrix \(X_n\otimes I\) which commutes with all the \(A^i\) in this particular class of states suggests reducibility, which in physical terms we take to be reflective of symmetry breaking and a corresponding degeneracy in the ground state space. However, such tensors are nonetheless \emph{irreducible as parafermionic MPS}. Notice that the symmetry of the local tensors \(A^i\) implies that \(P_r=Q_N^r P Q_N^{-r}\) for each \(r=0,\dots,n-1\) are also invariant subspace projectors. By hypothesis we have \([P,Q_N^r]\neq 0\), and it can be shown that \(\{P=P_0, P_1,\dots, P_{n-1}\}\) is a set of mutually orthogonal projectors onto their respective invariant subspaces, which affords a decomposition \(I=\sum_{i=0}^{n-1} P_i\) \cite{Xu:2018PhRvB..97c5160X}. However, if one were to use these projectors to decompose \(A^i\) into a sum of \(n\) smaller MPS tensors, one finds that each tensor breaks the \(\bbZ_N\) symmetry. Put another way, the new matrices obtained by reduction do not have a well-defined parafermion parity. Since the \(\bbZ_N\) parity symmetry cannot be broken -- at least in the case at hand where \(n\) is a unitary divisor -- we encounter a problem under this interpretation.

This motivates a refinement of the notion of irreducibility. Recall that a bosonic MPS can be characterised as irreducible if the algebra spanned by products of its local matrices \(A^i\) is the full matrix algebra \(M_D(\bbC)\) on the virtual space \(V\cong\bbC^D\) \cite{Schuch:2011PhRvB..84p5139S,cirac_matrix_2021}. A parafermionic MPS of the form \eqref{eq:general_MPS_A_n} is irreducible if the \textit{even subalgebra} spanned by \(B^{i_1}\cdots B^{i_m}\) for \(m\in\mathbb{N}\) satisfying \(\sum_{j=1}^m |i_j|=0\) is irreducible, i.e.\ a matrix algebra of \(D/n\times D/n\) matrices \cite{Xu:2018PhRvB..97c5160X}. With this notion in hand, Ref.~\cite{Xu:2018PhRvB..97c5160X} provides a classification of parafermionic topological phases building on the fermionic case established in Ref.~\cite{Bultinck:2017PhRvB..95g5108B}. A pMPS representation for the ground state of a topological parafermionic phase corresponding to a unitary divisor \(n\) of \(N\) takes the form of Eq.~\eqref{eq:closed_pMPS}, where the local tensors \(A^i\) are as in Eq.~\eqref{eq:general_MPS_A_n} up to gauge equivalences, and the even subalgebra of the \(B^i\) matrices is a full matrix algebra. A closure matrix \(C_q\) with degree \(q\in\bbZ_N\), for instance \(C_q=X_n^{-q}\otimes 1\), specifies the boundary conditions and yields a single ground state of definite parity \(q\in\bbZ_N\) \cite{Xu:2018PhRvB..97c5160X}.

The existence of a matrix \(X_n\otimes I\) that commutes with all of the pMPS tensors should therefore be taken not as a failure of irreducibility, but rather as a feature which signifies the topologically non-trivial nature of the parafermionic phase which the pMPS represents. Irreducibility for bosonic MPS can be characterised by the algebra of their MPS tensors \cite{schuch_peps_2010,Schuch:2011PhRvB..84p5139S}, and one similarly finds that fermionic MPS (which can be obtained by specialising to the \(N=2\) case here) yield a classification of 1D fermionic phases in terms of the \emph{centre} of the algebra generated by the local MPS tensors: a topologically trivial fermionic phase, in the absence of any additional symmetries, has MPS tensors which generate a full \(\bbZ_2\)-graded matrix algebra, which is simple in a graded sense and also simple when regarded as an ungraded algebra; and a topologically non-trivial fermionic phase gives rise to MPS tensors which generate a simple \(\bbZ_2\)-graded algebra of the form \(\mathcal{A}=\mathcal{A}_0\oplus\mathcal{A}_0X\), where \(\mathcal{A}_0\) is simple and \(X\) is an odd element satisfying \(X^2\propto I\) which generates the centre of the algebra \cite{Fidkowski:2011PhRvB..83g5103F,Bultinck:2017PhRvB..95g5108B}. Furthermore, taking the graded tensor product of two MPS yields a new MPS with tensors that span a graded tensor product algebra, which allows for a concrete realisation of stacking invertible phases in terms of their irreducible algebras \cite{Bultinck:2017PhRvB..95g5108B,Kapustin:2018PhRvB..98l5101K}.

In our parafermionic context we see that topologically non-trivial phases may be characterised by pMPS tensors as in Eq.~\eqref{eq:general_MPS_A_n} which generate a \(\bbZ_N\)-graded algebra of the form
\begin{equation}
    \mathcal{A}=\mathcal{A}_0\oplus\mathcal{A}_0X\oplus\cdots\oplus\mathcal{A}_0X^{n-1}\;,
\end{equation}
where \(X\) is an element satisfying \(X^n\propto I\) which generates the centre of the algebra. We therefore seek to similarly place the present classification of parafermionic phases and their pMPS ground states on a formal footing by characterising precisely what it means for a \(\bbZ_N\)-graded algebra to be ``irreducible'' in terms of its centre and thereby classify the different types of these graded algebras, ultimately with the goal of ascertaining their stacking structure under the graded tensor product.

\section{\label{sc:GradedAlgebras}Graded algebras and their structure}

In this section we build on the notion of \(\bbZ_N\)-graded algebras that was briefly introduced in Section~\ref{sc:GradedVectorSpaces} and elaborated upon in Section~\ref{sec:pMPS_standard_form}. In the latter we reviewed the classification of irreducible pMPS in terms of the \(\bbZ_N\)-graded algebra generated by products of its local tensors. In contrast to the bosonic case, these irreducible algebras can contain a non-trivial centre. This naturally leads to a desire to recontextualise what the ``centre'' should mean for a \(\bbZ_N\)-graded algebra, and also what is meant by ``simple''.

We proceed by providing some key definitions for graded algebras. We then review and slightly extend a structure theorem that allows for a characterisation of graded algebras in terms of their centre, echoing the intuitive discussion of the algebra generated by irreducible pMPS tensors and placing it on more formal ground in terms of \(\bbZ_N\)-graded central simple algebras (GCSAs). In Section~\ref{sc:GCSATypes} we then turn to constructing invariants for GCSAs and demonstrate the group structure of these invariants under the graded tensor product.

\subsection{Classification of \(\bbZ_N\)-graded central simple algebras}
In general, a \(\bbZ_N\)-graded algebra over \(\bbC\) is an algebra \(\cA\) where the underlying vector space is \(\bbZ_N\)-graded, meaning there is a distinguished decomposition
\begin{equation}
    \cA=\cA_0\oplus \cA_1\oplus\cdots\oplus \cA_{N-1}\;,
\end{equation}
such that the algebra product is compatible with the grading in the sense that
\begin{equation}
    \cA_i\cA_j\subseteq \cA_{i+j},\quad i,j\in\bbZ_N\;.
\end{equation}
A basic example is the space of endomorphisms of a $\bbZ_N$-graded vector space discussed in Section~\ref{sc:GradedVectorSpaces}. In a homogeneous basis we think of this example as a matrix algebra equipped with the checkerboard grading as in Eq.~\eqref{eq:checkerboard}.

When we equip \(\bbZ_N\)-graded vector spaces with the non-trivial braiding isomorphism \eqref{eq:para_reordering} then this structure is inherited by \(\bbZ_N\)-graded algebras in the form of the algebra product structure on a graded tensor product of algebras, as in Eq.~\eqref{eq:graded_tensor_algebra_prod}. Concretely, if \(\cA\) and \(\cA'\) are \(\bbZ_N\)-graded algebras then their graded tensor product \(\cA\grotimes \cA'\) has the algebra multiplication structure given by
\begin{equation}
    (a\grotimes a')(b\grotimes b') = \zeta_N^{|a'||b|}(ab\grotimes a'b'),
\end{equation}
for all \(a,b \in \cA\) and \(a',b'\in \cA'\). It is this special structure that sets apart these algebras from algebras of ordinary bosonic operators, and it is a crucial ingredient when constructing the algebra of operators for a combined system. In particular, we will find that the nature of the tensor product algebra for a combined system affords a concrete realisation of stacking two parafermionic SRE phases together. Since SRE phases are invertible phases and form a group under stacking, we can ascertain this group structure by classifying representative algebras for each phase in terms of invariants and examining their group structure under the graded tensor product. 

In the ungraded setting there is a special class of algebras \(\cA\) over a field \(\bbK\) which are both central and simple, meaning the centre \(\cZ(\cA)\cong\bbK\) is trivial and \(\cA\) has no non-trivial ideals, respectively. This can be equivalently formulated as the statement that a \emph{central simple algebra} (CSA) \(\cA\) has the special property\
\begin{equation}\label{eq:A_A_opp_CSA}
    \cA\otimes_\bbK \cA^{op}\cong \Endo_\bbK{(\cA)}\;,
\end{equation}
where \(\cA^{op}\) is the opposite algebra of \(\cA\), which is also central simple \cite{Lam2004}. One may furthermore consider the following equivalence relation on these central simple algebras: \(\cA,\cB\) are called \emph{Brauer equivalent} or \emph{Morita equivalent} \(\cA\sim \cB\) if there exist finite-dimensional \(\bbK\)-vector spaces \(V,W\) such that
\begin{equation}\label{eq:ungraded_brauer_equiv}
    \cA\otimes\Endo{(V)}\cong \cB\otimes\Endo{(W)}\;,
\end{equation}
where the isomorphism is as \(\bbK\)-algebras \cite{Anderson1992-qd,meyer_morita}. For a nice overview of Morita equivalence, see Refs.~\cite{Anderson1992-qd, meyer_morita}. Another equivalent formulation is that CSAs \(\cA\) and \(\cB\) are equivalent if the category of \(\cA\)-modules is equivalent in the category-theoretic sense to the category of \(\cB\)-modules, i.e.\ their representations are essentially the same \cite{Anderson1992-qd}. One can see that under this equivalence relation endomorphism algebras are effectively ``trivial'' and in the same equivalence class as the base field \(\bbK\). The special property Eq.~\eqref{eq:A_A_opp_CSA} of central simple algebras therefore means that \(\cA\) represents an equivalence class which is \emph{invertible} under the product structure induced by the tensor product, and \(\cA^{op}\) is a representative for the inverse equivalence class. In other words, (Morita equivalence classes of) central simple algebras form a group, known as the \emph{Brauer group} \cite{Grothendieck:MR244269,Gille:MR3727161}.

The Brauer group \(\Br(\bbK)\) depends on the base field \(\bbK\). The Wedderburn-Artin theorem states that a central simple algebra \(\cA\) over a given field is isomorphic to a matrix algebra \(M_d(D)\), where \(D\) is a finite-dimensional central division algebra over \(\bbK\), and in view of this the construction of the Brauer group can be recast into a question of classifying these division algebras \cite{Beachy1999-bj}. For example, the only such division algebra over \(\bbC\) is \(\bbC\) itself, and correspondingly we have that \(\Br(\bbC)=\{[\bbC]\}\cong\{1\}\) is trivial \cite{Serre1995-rz}. On the other hand, \(\Br(\bbR)=\bbZ_2\): the trivial class is represented by \(\bbR\) and the non-trivial class by the quaternions \(\bbH\). 

In the decades since its introduction, the Brauer group has seen many generalisations where the algebras under consideration are imbued with additional structure. One particularly important extension is the so-called Brauer-Wall group \(\mathrm{BrW}\), which classifies central simple superalgebras over a given field using a \(\bbZ_2\)-graded version of Morita equivalence. In this case one finds \(\mathrm{BrW}(\bbC)=\bbZ_2\), corresponding to the two classes of complex Clifford algebras with either an even or odd number of generators, and on the other hand \(\mathrm{BrW}(\bbR)=\bbZ_8\), corresponding to the different real Clifford algebras \cite{Wall1964}. This construction lies at the heart of the classification of topological phases of interacting fermions in 1D, where in the absence of any additional symmetries the two equivalence classes of complex Clifford algebras correspond to the two possible phases of the Majorana chain \cite{Fidkowski:2011PhRvB..83g5103F}. In this case the massless Majorana modes at a particular boundary generate a Clifford algebra, and the Clifford algebra with an even or odd number of generators gives rise to the topologically trivial or non-trivial phase, respectively. When these fermionic systems also exhibit time-reversal symmetry, the anti-unitary symmetry action renders the classification of phases effectively one of \emph{real} Clifford algebras, and there is accordingly a \(\bbZ_8\) classification \cite{Fidkowski:PhysRevB.81.134509,Fidkowski:2011PhRvB..83g5103F}.

One can further construct the equivariant Brauer-Wall group, wherein one considers superalgebras that also carry a group action respecting the graded algebra structure \cite{riehm_equivariant_2005}, and even further consider the so-called magnetic equivariant Brauer group where the group action allows for anti-unitary symmetries such as time-reversal \cite{serrano_magnetic_2026}. There also exist generalisations for algebras with a simultaneous grading and action by the same group, dimodule algebras, and Hopf algebras \cite{Long:MR354753,VanOystaeyen:MR1913444}.

By analogy with the fermionic case, we draw a correspondence between a \(\bbZ_N\) parafermionic topological phase and the algebra generated by its massless edge modes. Since these are SRE phases and hence should be invertible, this naturally leads us to the consideration of \(\bbZ_N\)-graded algebras under a suitable notion of equivalence, which form a group under the graded tensor product. When no other global symmetries are present these algebras are precisely the \emph{\(\bbZ_N\)-graded central simple} algebras \cite{Vela:MR1894056}, generalising the Brauer group of ordinary algebras. These graded algebras are equivalent under a graded version of Eq.~\eqref{eq:ungraded_brauer_equiv}, namely two graded central simple algebras \(\cA,\cB\) are equivalent if there exist graded vector spaces \(V,W\) such that
\begin{equation}\label{eq:graded_brauer_equiv}
    \cA\grotimes\Endo{(V)}\cong \cB\grotimes\Endo{(W)}\;,
\end{equation}
where the grading of \(\Endo{(V),\Endo{(W)}}\) is the checkerboard grading as in Eq.~\eqref{eq:checkerboard}. 

The construction of the graded Brauer group has partially been done for the special case of \(N=pq\) in Ref.~\cite{TurbowStructureTheoryGCSA}. This motivates a desire to extend the theorems and results therein to more general settings. In what follows, we present a novel generalisation to arbitrary \(N\) for the case of graded algebras over \(\bbC\) and relate the result to the existing classification of 1D parafermionic topological phases.  When additional global symmetries are imposed, we demonstrate that this becomes modified to \emph{\(G\)-equivariant} central simple \(\bbZ_N\)-graded algebras. At present we focus on the former case, and then give a separate treatment of the latter case in Section~\ref{sec:equivariant_algebra_classification}. 

We start out with a few key definitions, noting that in what follows we will always consider algebras over \(\bbC\), which is natural in our context, but everything can similarly be defined for an arbitrary field.\footnote{As long as it contains a primitive \(N\)-th root of unity so that the braiding isomorphism \eqref{eq:para_reordering} can be defined in the first place.}

\begin{defn}
    Let \(\cA\) be a \(\bbZ_N\)-graded algebra. An ideal \(I\) of \(\cA\) is a \emph{graded ideal} if \(I=\bigoplus_{i=0}^{N-1}I\cap \cA_i\). In other words, a graded ideal is generated by homogeneous elements. A two-sided graded ideal \(I\) is a two-sided ideal which is in addition graded.
\end{defn}
Just as for ordinary algebras where one can define the notion of a simple algebra as one with no proper two-sided ideals, we can use the above notion of a graded ideal to sensibly speak of a simple graded algebra.
\begin{defn}
    A graded algebra \(\cA\) is called a \emph{graded simple algebra} (GSA) if it has no proper two-sided graded ideals.
\end{defn}
It is important to stress that a graded algebra \(\cA\) may be a graded simple algebra but be non-simple when considered as an ordinary ungraded algebra. For instance, consider for \(N=2\) the complex Clifford algebra \(Cl(1)=\bbC\oplus\bbC\gamma\) with a single odd generator \(\gamma\) satisfying \(\gamma^2=1\). This algebra is simple in the graded sense, but clearly not in the ungraded sense. Thus one must keep in mind that when we say ``graded simple algebra'' we do not mean a simple algebra which is in addition graded, but rather what could more accurately and carefully be called a ``graded-simple graded algebra''. The latter terminology is cumbersome, so in keeping with typical parlance we say ``graded simple algebra'' where it is understood that ``algebra'' is modified by the adjective ``graded simple''.

\begin{defn}\label{defn:graded_commutativity}
    Let \(\cA\) be a \(\bbZ_N\)-graded algebra. A homogeneous element \(a\in \cA\) is said to (left) \emph{graded commute} with another homogeneous element \(b\) if \(ab=\zeta_N^{|a||b|}ba\). The set of homogeneous elements which (left) graded commute with all elements of \(\cA\) is the (left) \emph{graded centre} \(\hat{\cZ}(\cA)\) of \(\cA\).
\end{defn}
Note in the above definition that one could similarly define right graded commutativity and hence the right graded centre, but in general it is not the case that \(a\) left graded commuting with \(b\) means it also right graded commutes. There is thus a need to distinguish in general between the two notions of graded commutativity and graded centre, and here we fix as a convention that we always mean the left version. However, it can be shown that in the case of the algebras which concern us, the two notions of graded centre in fact coincide \cite{TurbowStructureTheoryGCSA}. 

With this definition of graded centre, we can similarly generalise the notion of a central algebra to the graded setting.
\begin{defn}
    A graded algebra \(\cA\) is said to be a \emph{graded central algebra} (GCA) if \(\hat{\cZ}(\cA)=\bbC\).
\end{defn}
To gain some intuition, consider again the Clifford algebra \(Cl(1)\) from before. The generator \(\gamma\) trivially commutes with everything, and in particular one sees that the ordinary centre is the entire algebra, \(\cZ(Cl(1))=Cl(1)\), which in particular is non-trivial. Thus when considered as an ungraded algebra, \(Cl(1)\) is not central. However, we clearly see that \(\gamma\) does not graded commute with itself, since this would require \(\gamma^2=-\gamma^2\). So the graded centre \(\hat{\cZ}(Cl(1))\) comprises only the zero-graded component \(Cl(1)_0=\bbC\), and the algebra is therefore central in the graded sense.

The two notions of graded simple and graded central can now be combined to give us the generalisation of central simple algebra adapted for the graded setting:
\begin{defn}\label{defn:GCSA}
    A graded algebra \(\cA\) is a \emph{graded central simple algebra} (GCSA) if it is both graded central and graded simple.
\end{defn}

In what follows, for a given integer \(N\) we impose a convention that \(N\) has the unique ordered prime decomposition
\begin{equation}\label{eq:prime_decomp_N}
    N= \prod_{i=1}^\ell p_i^{r_i}\;,
\end{equation}
where the powers \(r_i\) are maximal such that the primes \(p_i\) are distinct for distinct \(i\), and \(p_i<p_j\) for \(i<j\). We proceed by quoting an important theorem for the structure of GCSAs, which allows for a characterisation of an algebra in terms of its (ungraded!) centre \cite[Theorem 4.1]{Vela:MR1894056, koc_structure_2012}:

\begin{lemma}\label{prop:centre_degree_divisor}
    Let \(\cA\) be a \(\bbZ_N\)-graded central simple algebra. Then there exists a nonzero homogeneous element \(x\in \cZ(\cA)\) which is of minimal degree and generates \(\cZ(\cA)\). The degree of \(x\) divides \(N\).
\end{lemma}

We can actually refine this theorem somewhat. Recall that a divisor \(n\) of \(N\) is said to be a \emph{unitary divisor} if \(\gcd(n,N/n)=1\). In view of Eq.~\eqref{eq:prime_decomp_N}, this can be restated by saying that a unitary divisor \(n\) of \(N\) is one for which it has a prime decomposition that only contains maximal prime power factors of the form \(p_i^{s_i}\) with \(s_i=0\) or \(s_i=r_i\). We know that gapped phases of \(\bbZ_N\) parafermions in one spatial dimension can in general be characterised by both topology and spontaneous symmetry breaking, depending on the divisor \(n\) of \(N\) which labels the phase \cite{Bondesan:2013JSMTE..10..024B, 2013PhRvB..88h5115M}. Specifically, if \(n\) is a unitary divisor then the corresponding phase will be purely topological, but if \(n\) is not a unitary divisor then there is spontaneous symmetry breaking corresponding to a partial breaking of parafermionic parity \(\bbZ_N\to \bbZ_{N/g}\), where we write \(g\coloneqq\gcd{(n,N/n)}\). The algebra of parafermion modes for a phase labelled by a divisor \(n\) precisely consists of modes that have degrees which are multiples of \(k\coloneqq N/n\) (recall Eq.~\eqref{eq:xi_k_intro}). Since we wish to establish a correspondence between invertible parafermionic phases and \(\bbZ_N\)-graded (central simple) algebras, we must ask how, if at all, this particular situation fits into their classification and structure theorems. The algebra generated by a single mode -- for example a massless boundary mode appearing at the edge of an open chain as in Figure~\ref{fig:topological_vs_trivial_parafermion_chain}a -- is commutative and hence equal to its own ungraded centre. In view of Lemma~\ref{prop:centre_degree_divisor}, the naive temptation is to draw a correspondence between the parafermion phase and the \(\bbZ_N\)-GCSA generated by a mode of minimal degree \(k\), but the presence of symmetry breaking in a phase corresponding to a non-unitary divisor renders it no longer an invertible phase due to the ground state degeneracy.

It turns out that, as the physical symmetry breaking picture would suggest, we can draw a precise correspondence between unitary divisors and GCSAs. To develop some intuition for this, first we show that there are concrete examples of \(\bbZ_N\)-graded algebras that fail to be graded central when the minimal degree of the central generator of Lemma~\ref{prop:centre_degree_divisor} is a non-unitary divisor.
\begin{lemma}\label{lemma:GCSA_implies_unitary}
    Let \(n\) be a non-unitary divisor of \(N\). Then there exist \(\bbZ_N\)-graded algebras \(\cA\) where \(\cZ(\cA)\) is generated by an element \(x\) with minimal degree \(k=N/n\), and \(\cA\) is not graded central.
\end{lemma}
\begin{proof}
    Consider the case 
    \begin{equation}
        \cA=\cZ(\cA)=\bbC[x]/(x^n-1)\;.
    \end{equation}
    By hypothesis there exist \(r,s\) coprime such that \(n=rg\) and \(k=sg\). Note that \(N=rsg^2\). By construction, the element \(x\) generates the centre \(\cZ(\cA)\) and has minimal degree \(k=sg\), and \(\cZ(\cA)=\cA\) contains homogeneous elements which are scalar multiples of powers of \(x\). Concretely we can consider elements \(x^i\in \cA\) which have degree \(i k =i sg\) for any \(i=0,1,\dots,n-1\). Since \(g>1\), we know that \(0<r<n\), so we can take \(i=r\) in particular. Note that the resulting element does not have degree zero. We find that this homogeneous element satisfies the following:
    \begin{equation}
        x^{r}x=xx^{r}=\zeta_N^{rs^2g^2}xx^{r}\;,
    \end{equation}
    where we have used the fact that \(rs^2g^2=sN\) is congruent to zero modulo \(N\), and thus the corresponding power of the \(N\)-th root of unity \(\zeta_N\) is simply unity. Therefore, in this special case, we see that the homogeneous element \(x^r\in \cA\) (trivially) satisfies the condition of left-graded commutativity with \(x\) (recall Definition~\ref{defn:graded_commutativity}). Since \(x\) is a minimal degree generator of the centre this shows that \(x^r\) (trivially) left-graded commutes with every element of \(\cZ(\cA)=\cA\), but it is not an element of \(\bbC\subseteq \cA_0\). Thus \(\hat{\cZ}(\cA)\neq\bbC\), and therefore the algebra \(\cA\) is not a graded central algebra.

    Note that this is also the case for any algebra of the form
    \begin{equation}
        \cA=\cZ(\cA)\cA_0 \oplus \cZ(\cA) \cA_g\oplus\cdots\oplus \cZ(\cA)\cA_{(s-1)g}\;,
    \end{equation}
    i.e. where the degrees are concentrated in multiples of \(g\).
\end{proof}

We now have a concrete reference for a graded \emph{non-central} algebra corresponding to a non-unitary divisor of \(N\). It is furthermore possible using more abstract techniques of \(G\)-Galois extensions \cite{Chase1978GaloisTA} to see that this kind of failure for an algebra \(\cA\) to be a \(\bbZ_N\)-GCSA when the degree of the (minimal) generator \(x\in \cZ(\cA)\) is a non-unitary divisor persists in general.
\begin{lemma}[{\cite[Theorem 4.3]{childs_et_al_graded_azumaya}}]\label{lemma:GCSA_nondegenerate_pairing}
    Let \(\cA\) be a (fully graded)\footnote{Note that \(\cA\) is fully graded if \(\cA_i\cA_j=\cA_{i+j}\), and we can take a given algebra to be Brauer equivalent to a fully graded algebra \cite{childs_et_al_graded_azumaya}.} \(\bbZ_N\)-GCSA over \(\bbC\), and let \(H=\{d\in\bbZ_N:\cZ(\cA)_d\neq0\}\). Then the pairing 
    \begin{equation}\label{eq:GCSA_pairing}
        \phi(a,b)=\zeta_N^{ab},\quad a,b\in\bbZ_N\;,
    \end{equation}
    is non-degenerate on \(H\).
\end{lemma}
The claim as stated in Lemma~\ref{lemma:GCSA_nondegenerate_pairing} is a special case of one sub-claim of a larger theorem which concerns itself with general grading groups, general bicharacters \(\phi\), and general rings \(R\) as opposed to the field \(\bbC\) \cite[Theorem 4.3]{childs_et_al_graded_azumaya}. The special case is sufficient for our purposes. The desired refinement of \autoref{prop:centre_degree_divisor} can now be stated.
\begin{theorem}\label{thm:GCSA_implies_unitary_divisor}
    Let \(\cA\) be a \(\bbZ_N\)-graded central simple algebra, and let \(x\) be a minimal degree generator of \(\cZ(\cA)\) with \(|x|=k\). Then \(n=N/k\) is a unitary divisor of \(N\).
\end{theorem}
\begin{proof}
    First note that \(n=N/k\) is sensible because \(k\) is a divisor of \(N\) by Lemma~\ref{prop:centre_degree_divisor}. Note also that we formulate the statement of this proof in terms of \(n\), but one can equally phrase it in terms of the degree \(k=|x|\) since clearly \(n\) is a unitary divisor of \(N\) if and only if \(k\) is.

    Now, suppose \(\cA\) is a GCSA and that \(g=\gcd(n,k)>1\). Then there exist \(r,s\) such that \(n=rg\) and \(k=sg\) as in Lemma~\ref{lemma:GCSA_implies_unitary}. Note that \(rk^2=rs^2g^2=sN\equiv 0\mod{N}\). Then the pairing \(\phi\) of Eq.~\eqref{eq:GCSA_pairing} is degenerate for \(a=rsg\in H\), where \(H\) is the subgroup of \(\bbZ_N\) consisting of multiples of \(k=sg\). This contradicts the statement of Lemma~\ref{lemma:GCSA_nondegenerate_pairing}. Therefore \(n\) (and \(k\)) must be a unitary divisor of \(N\).
\end{proof}
This means we may indeed draw a three-way correspondence between \(\bbZ_N\)-GCSAs, unitary divisors, and \emph{purely} topological phases, which accords with the existing classification scheme \cite{Bondesan:2013JSMTE..10..024B,2013PhRvB..88h5115M,Alexandradinata:2016PhRvB..94l5103A}. We will return to a discussion of graded non-central algebras and their physical interpretation in Section~\ref{sec:graded_algebras_nonunitary_divisor}, but presently we proceed with the study of GCSAs.

With the desired refinement established in Theorem~\ref{thm:GCSA_implies_unitary_divisor} we can investigate a \(\bbZ_N\)-GCSA \(\cA\) via its (ungraded) centre and the unitary divisor associated with it. In particular, we say that a GCSA \(\cA\) over \(\bbC\) is of \emph{even} type if \(\cZ(\cA)=\bbC\), and is of \emph{(fully) odd} type if \(\cZ(\cA)= \bbC[\xi]\) where \(\xi\) is a homogeneous element of degree \(1\) and \(\xi^N=1\).\footnote{Note for reference that in general we may have \(\xi^N=d\in\bbK^*\), but in \(\bbK=\bbC\) we are always free to rescale the generator such that we can without loss of generality take \(d=1\).} The archetypal example of an odd \(\bbZ_N\)-GCSA is the \emph{generalised Clifford algebra} \cite{Knus:MR252424, Morris:MR214612} over \(\bbC\) with a single generator \(\xi\) of degree \(1\):
\begin{equation}
    Cl_N = \bbC\oplus \bbC\xi \oplus\dots\oplus\bbC\xi^{N-1} = \bbC[\xi]/(\xi^N-1)\;.
\end{equation}
We can similarly define the generalised Clifford algebra \(Cl_N(m)\) with multiple generators \(\{\xi_1,\dots,\xi_m\}\), which satisfy
\begin{equation}
\begin{split}
    \xi_i^N&=1\;,\quad i=1,\dots,m\;,\\
    \xi_i\xi_j&=\zeta_N\xi_j\xi_i\;,\quad i<j\;.
\end{split}
\end{equation}
This is the algebra of parafermionic modes introduced in Eq.~\eqref{eq:ParafermionAlgebra}, where we have \(m=2L\) generators on a chain of length \(L\) and each physical site \(j=1,\dots,L\) carries a pair of parafermion modes \(\xi_{2j-1},\xi_{2j}\). Of course it is also possible to consider more than one pair of generators per site. Topologically non-trivial phases of such parafermion chains are accordingly characterised by the number of massless boundary modes at the edges of the open chain. We are now equipped to appreciate that the ordering requirement echoes the non-symmetric nature of the braiding isomorphism for \(\bbZ_N\)-graded vector spaces. This is no accident, since \(Cl_N(m)\cong Cl_N^{\grotimes m}\) as graded algebras \cite{Knus:MR252424}.

When \(N\) is not a single prime power there exist GCSAs which are neither even nor odd in this sense. Consider the simple example when \(N=pq\) is the product of distinct primes. This context motivates a notion of ``\(p\)-odd'' \(\bbZ_{pq}\)-graded algebras, for which the generator of its centre has degree \(p\). This case has been considered in great detail in Ref.~\cite{TurbowStructureTheoryGCSA}, wherein it was shown that a \(\bbZ_{pq}\)-GCSA can be one of four types: even, \(p\)-odd, \(q\)-odd, and (fully) odd. These types permit a labelling as \((0,0)\), \((1,0)\), \((0,1)\), and \((1,1)\), respectively. It was furthermore shown that under the operation of the graded tensor product the types combine according to the group \(T=\bbZ_2\times\bbZ_2\) \cite{TurbowStructureTheoryGCSA}. Physically, these different types of algebras capture the braiding relations of parafermion modes that appear in the different purely topological phases of \(\bbZ_{pq}\) parafermions, since all four types represent all four unitary divisors of \(N=pq\). Our goal is to extend this special case to any \(N\).

In view of the fact that we will be dealing with general integers \(N\) that are not simply of the form \(pq\) for two primes \(p\) and \(q\), it turns out to be more convenient to recast the terminology of \(p\)-odd into ``\(q\)-periodic'' (where \(q=N/p\)). It is then sensible to speak of \(n\)-periodic algebras for any unitary divisor \(n\) of \(N\). 

\begin{defn}\label{defn:n_periodic_algebra}
    Let \(\cA\) be a \(\bbZ_N\)-graded central simple algebra with a distinguished element \(x\in \cA\) of minimal degree \(k=N/n\) which generates the centre \(\cZ(\cA)\), where \(n\) is a unitary divisor of \(N\), such that \(x^{n}=1\). We call such an algebra \(n\)-periodic.
\end{defn}
This convention facilitates the classification of these algebra types and their group structure under the graded tensor product in our general \(N\) case. In particular, we will show in Section~\ref{sc:GCSATypes} that if \(n,n'\) are coprime unitary divisors of \(N\) then the graded tensor product of an \(n\)-periodic algebra with an \(n'\)-periodic algebra is an \((nn')\)-periodic algebra.

A straightforward example of an \(n\)-periodic algebra is 
\begin{equation}
    \Cl{n} = \bbC\oplus\bbC\xi^k\oplus\cdots\oplus\bbC\xi^{(n-1)k} \subseteq Cl_N,
\end{equation}
where \(k=N/n\) as usual. Roughly speaking, we can think of this as \(Cl_n\) contained inside \(Cl_N\) so that it inherits a $\bbZ_N$-grading instead of merely possessing a $\bbZ_n$-grading. This is only sensible because \(n\) is a unitary divisor; the algebra structure on a graded tensor product \(Cl_n\grotimes Cl_n\cong Cl_n(2)\)\ of the \(\bbZ_n\)-GCSA \(Cl_n\cong\bbC[\chi]/(\chi^n-1)\) is
\begin{equation}\label{eq:Cl_little_n_algebra}
    \chi_1^n=\chi_2^n=1\;,\quad\chi_1\chi_2=\zeta_n\chi_2\chi_1\;,
\end{equation}
and the algebra structure on the graded tensor product \(\Cl{n}\grotimes\Cl{n}\cong \Cl{n}(2)\) is
\begin{equation}\label{eq:Cl_N_n_algebra}
    (\xi_1^k)^n=(\xi_2^k)^n=1,\quad\xi_1^k\xi_2^k=\zeta_N^{k^2}\xi_2^k\xi_1^k = \zeta_n^k \xi_2^k \xi_1^k\;.
\end{equation}
While \(\zeta_n\neq\zeta_n^k\) in general, the latter is still a primitive \(n\)-th root of unity if \(n\) is a unitary divisor since \(n\) and \(k\) are coprime. To make this more precise one can instead equip \(\bbZ_n\)-graded vector spaces with a braiding given by the primitive \(n\)-th root of unity \(\zeta_n^k\), and then the algebras in Eqs.~\eqref{eq:Cl_little_n_algebra} and \eqref{eq:Cl_N_n_algebra} are indeed the same. This obviously does not hold when \(n\) is not a unitary divisor, which represents the fact that certain modes \(\xi_1^{N/g},\xi_2^{N/g}\) commute with one another and are mutually bosonic. We will return to this point later in Section~\ref{sec:graded_algebras_nonunitary_divisor}.

With the notion of an \(n\)-periodic algebra established, we adapt the structure theorems and proofs given in Ref.~\cite{TurbowStructureTheoryGCSA} for the \(N=pq\) case to the arbitrary \(N\) case. Most of the relevant results only require \(n\) to be a unitary divisor instead of strictly prime. Note that we state the theorem and its proof for $\bbZ_N$-GCSAs over a general field, but we are of course only interested in the case of \(\bbK=\bbC\).

\begin{theorem}\label{thm:structure_theorem_GCSA}
    Let \(\cA\) be an \(n\)-periodic \(\bbZ_{N}\)-graded central simple algebra, where \(n\) is a unitary divisor of \(N\) with \(k=N/n\), with a distinguished element \(z\in \cA\) of degree \(k\) which generates \(\cZ(\cA)\), and \(z^n=d\in \bbK^*\). Then
    \begin{enumerate}
        \item \(\cA_{(k)}=\cA_0\oplus \cA_n \oplus \cdots \oplus \cA_{(k-1)n}\) is central simple as an ungraded algebra \textbf{and} as a \(\bbZ_k\)-GCSA.
        \item \(\cA=\cA_{(k)}[z]\) and the centraliser of \(\cA_{(k)}\) in \(\cA\) is \(C_\cA(\cA_{(k)})=\bbK[z]\).
        \item \(\cA\cong \cA_{(k)}\grotimes \bbK[z] \cong \cA_{(k)}\otimes \bbK[z] \).
    \end{enumerate}
\end{theorem}
\begin{proof}
    Since \(n,k\) are coprime by assumption, we can write any integer \(m\) as a \(\bbZ\)-linear combination \(m=rn+sk\). In particular, there exist some \(r,s\) for which we can write any of the integers \(0,1,\dots,nk-1\) as \(rn+sk \mod{N}\).

    The homogeneous parts of \(\cA_{(k)}[z]\) are of the form \(\cA_{in}z^j\), which has degree \(in+jk\mod{N}\). Therefore, by changing the possible values of \(i,j\) we obtain homogeneous parts of degree \(0,1,\dots,nk-1\). The Chinese Remainder Theorem ensures that there is a bijection between distinct pairs \(i,j\) and distinct results \(in+jk\mod{N}\), where \(i\) is understood to be an integer modulo \({k}\) and \(j\) an integer modulo \({n}\).

    Note that \(\cA_{in}z^j \subseteq \cA_{in+jk}\) by the degree argument stated above, and we wish to show that these sets are equal. Let \(a\in \cA_{in+jk}\). By hypothesis \(z^j\) is invertible with inverse \(z^{-j}=d^{-1}z^{n-j}\), so we can write \(a=(az^{-j})z^j\) where the degree of \(az^{-j}\) is \(in\). Thus \(az^{-j}\in \cA_{in}\), and hence \(a=(az^{-j})z^j \in \cA_{in}z^j\) as required. Therefore \(\cA_{in}z^j=\cA_{in+jk}\). Together with the observation from the Chinese Remainder Theorem, this yields a decomposition
    \begin{equation}\label{eq:p_periodic_algebra_decomp}
        \begin{split}
            \cA &=\bigoplus_{i=0}^{k-1}\bigoplus_{j=0}^{n-1} \cA_{in}z^j\\
            &= \cA_{(k)}\oplus \cA_{(k)}z\oplus\cdots\oplus \cA_{(k)}z^{n-1}\;.
        \end{split}
    \end{equation}
    Now we turn our attention to the subalgebra \(\cA_{(k)}\). Note that this can be viewed as a \(\bbZ_k\)-graded algebra \(\cB\) with \(\cB_i=\cA_{in}\), with the braiding given by the primitive \(k\)-th root of unity \(\tilde{\zeta}_k=\zeta_k^{n}\). We claim that this algebra is central simple as a \(\bbZ_k\)-graded algebra, as well as a central simple algebra in the ungraded sense.

    Let \(x\in \hat{Z}_k(\cA_{(k)})\), where the subscript \(k\) denotes the graded centre when taking \(\cA_{(k)}\) to be \(\bbZ_k\)-graded in the above sense. The degree of \(x\) as an element of the larger algebra \(\cA\) is a multiple of \(n\), say \(\ell n\). It therefore has degree \(\ell\) with respect to the \(\bbZ_k\) grading on \(\cA_{(k)}\). Since \(x\) is graded central by assumption, it graded commutes with all elements of \(\cA_{(k)}\). We want to show that it graded commutes with all elements of \(\cA = \cA_{(k)}\oplus \cA_{(k)}z\oplus\cdots\oplus \cA_{(k)}z^{n-1}\), so it suffices to show that it graded commutes with \(z\).

    Recall that by assumption \(z\in \cZ(\cA)\) is in the ungraded centre of \(\cA\), and so in particular \(xz=zx\). But this implies
    \begin{equation}
        xz=\zeta_N^{\ell nk}zx = \zeta_{k}^{\ell k}zx\;,
    \end{equation}
    since \(N=nk\). Notice that the second equality allows us to interpret this as a graded commutation relation between elements of \(\bbZ_k\)-graded algebras, which is made sensible by noting that \(|z|=k\) means \(z\) has $\bbZ_k$-degree \(k\equiv0\mod{k}\). We conclude that \(x\in \hat{\cZ}(\cA)\) and therefore \(\hat{\cZ}(\cA_{(k)})\subseteq \hat{\cZ}(\cA)=\bbK\) which means that \(\hat{\cZ}(\cA_{(k)})=\bbK\), i.e. \(\cA_{(k)}\) is graded central as a \(\bbZ_k\)-graded algebra as claimed.

    We next show that \(\cA_{(k)}\) is \(\bbZ_k\)-graded simple. Let \(I=I_0\oplus I_n\oplus\dots\oplus I_{(k-1)n}\) be a non-zero graded ideal of \(\cA_{(k)}\). Now consider the ideal \(J=I\oplus Iz\oplus\dots\oplus Iz^{n-1}\) of \(\cA\). This is a non-zero graded ideal by virtue of \(I\) being non-zero, but \(\cA\) is graded simple and thus \(J=\cA\). Explicitly, we have the following equality:
    \begin{equation}
        J=I\oplus Iz\oplus\dots\oplus Iz^{n-1} = \cA_{(k)}\oplus \cA_{(k)}z\oplus\dots\oplus \cA_{(k)}z^{n-1}=\cA\;.
    \end{equation}
    We can once again appeal to the Chinese Remainder Theorem to equate each term above grade by grade since each term gives a decomposition of \(\cA\) into homogeneous components of distinct degrees. In particular, degrees which are multiples of \(n\) only appear in \(I\) and \(\cA_{(k)}\) on the left and right hand side of the equation, respectively. We ultimately find that \(I_{rn}=\cA_{rn}\) for each \(r=0,1,\dots,k-1\), which is to say \(I=\cA_{(k)}\). Thus \(\cA_{(k)}\) is \(\bbZ_k\)-graded simple as claimed.

    We now show that \(\cA_{(k)}\) is furthermore central simple in the ungraded sense. Note first that \(C_\cA(\cA_{(k)})=\cZ(\cA)=\bbK[z]\) is straightforward to see in view of the decomposition \eqref{eq:p_periodic_algebra_decomp} and the fact that \(z\) generates the centre \(Z(\cA)\) by hypothesis. Thus we have
    \begin{equation}
        \cZ(\cA_{(k)})=\cA_{(k)}\cap C_\cA(\cA_{(k)}) = \cA_{(k)}\cap \cZ(\cA)\;.
    \end{equation}
    However, homogeneous elements in \(\cA_{(k)}\) have \(\bbZ_N\) degrees which are multiples of \(n\), and homogeneous elements in \(\cZ(\cA)=\bbK[z]\) are proportional to powers of \(z\) and thus have degrees which are multiples of \(|z|=k\). Since \(n\) and \(k\) are coprime by assumption, the only elements in the intersection are those with degree precisely zero. Hence \(\cZ\left(\cA_{(k)}\right)=\bbK\), so \(\cA_{(k)}\) is (ungraded) central. By Corollary 3.4 of Ref.~\cite{koc_structure_2012} it must also be simple in the ungraded sense.
    
    It is straightforward to see that the map \(az^j\mapsto a\otimes z^j\) establishes an isomorphism \(\cA_{(k)}[z]\cong\cA_{(k)}\otimes\bbK[z]\) due to centrality of \(\bbK[z]\). This is furthermore isomorphic to \(\cA_{(k)}\grotimes\bbK[z]\) since elements of the respective tensorands have degrees concentrated in multiples of \(n\) and \(k\), and \(\zeta_N^{nk}=1\).
\end{proof}
Now that this theorem has been established, let us develop some intuition. First note that \(\bbK[z]\) above is isomorphic to \(\Cl{n}\). Physically this is precisely the algebra of parafermion modes for the topologically non-trivial parafermionic phase labelled by the unitary divisor \(n\) \cite{Bondesan:2013JSMTE..10..024B}. So this theorem essentially states that all \(\bbZ_N\)-GCSAs can be characterised by the structure of their centre, which is the algebra of parafermion modes. The component \(\cA_{(k)}\) is a central simple algebra in the ordinary sense, which due to the Wedderburn-Artin theorem is nothing more than an algebra of complex matrices. This means that any two \(\bbZ_N\)-GCSAs over \(\bbC\) corresponding to the same unitary divisor are Morita equivalent, and therefore correspond to the same element in the graded Brauer group \(\grBr\). Therefore, to ascertain the structure of the graded Brauer group it suffices to simply look at graded tensor products of \(\Cl{n}\) for different unitary divisors \(n\).

\subsection{\label{sc:GCSATypes}Types of \(\bbZ_N\)-graded central simple algebras and their Brauer group}

We know that when \(N=p\) is prime, there exist only even and odd GCSAs corresponding to the only two unitary divisors -- \(n=1\) and \(n=p\) -- of \(N\) \cite{koc_structure_2012}. An application of Lemma~\ref{lemma:GCSA_nondegenerate_pairing} and the structure theorem (Theorem~\ref{thm:structure_theorem_GCSA}) implies this is also the case for \(N=p^r\), since likewise there are only two unitary divisors. When \(N=pq\) is a product of two primes, there are four different types: even, \(p\)-odd (\(q\)-periodic), \(q\)-odd (\(p\)-periodic), and fully odd \cite{TurbowStructureTheoryGCSA}. Furthermore, taking the graded tensor products of two GCSAs gives another GCSA, with the algebra types combining. By considering equivalence classes of GCSAs of the same type, this yields a group structure of \(T=\bbZ_2\) in the former case and \(T=\bbZ_2\times\bbZ_2\) in the latter case \cite{TurbowStructureTheoryGCSA}.

Let \(N\) be decomposed into \(\ell\) distinct prime power factors as in Eq.~\eqref{eq:prime_decomp_N}. Then we claim that the group of algebra types under the graded tensor product is
\begin{equation}\label{eq:claimed_group_of_types}
    T=\bbZ_2^\ell\;.
\end{equation}
We first need to define what we mean by the type of a \(\bbZ_N\)-GCSA. 
\begin{defn}\label{defn:algebra_types}
    Let \(\cA\) be a \(\bbZ_N\)-GCSA. Then:
    \begin{enumerate}
        \item If \(\cA\) is an even algebra, it is of type \(\tau(\cA)=(0,\dots,0)\in\bbZ_2^\ell\).
        \item If \(\cA\) is \(N\)-periodic we say \(\cA\) is fully odd, and it is of type \(\tau(\cA)=(1,\dots,1)\in\bbZ_2^\ell\).
        \item  If \(\cA\) is \(p_i^{r_i}\)-periodic, it is of type \(\tau(\cA)=(0,\dots,0,1,0,\dots,0)\in \bbZ_2^\ell\), where the only non-trivial entry is in the \(i\)-th position. Where necessary we write \(1_i\) to denote this non-zero entry.
        \item If \(\cA\) is \(n\)-periodic for an arbitrary unitary divisor \(n\) of \(N\), we write such a divisor generically as
        \begin{equation}\label{eq:unitary_divisor_decomp}
            n=\prod_{i=1}^\ell p_i^{\tau_i\cdot r_i}\;,
        \end{equation}
        where \(\tau_i\in \{0,1\}\) for all \(i\), and we say \(\cA\) is of type
        \begin{equation}
            \tau(\cA)=\left(\tau_1,\tau_2,\dots,\tau_\ell\right)\in \bbZ_2^\ell\;.
        \end{equation}
    \end{enumerate}
\end{defn}

One can interpret the type \(\tau\) as essentially a vector completely specifying a unitary divisor. We write it this way in anticipation of the group structure \eqref{eq:claimed_group_of_types} under graded tensor products. Given two unitary divisors \(n,n'\), we wish to characterise the \(\bbZ_N\)-graded tensor product \(\Cl{n}\grotimes \Cl{n'}\). Let \(k'=N/n'\), analogously to \(k\) for \(n\). We necessarily have in general
\begin{equation}
    (1\grotimes\xi^{k'})\cdot(\xi^k\grotimes1) = \zeta_N^{kk'}\xi^k\grotimes\xi^{k'}\;.
\end{equation}
Let us first restrict to the case where the divisors \(n,n'\) are coprime \(\gcd{(n,n')}=1\). By construction we know that we have
\begin{equation}
    kn=N=k'n'\;.
\end{equation}
But this implies that \(n\) is a divisor of \(k'n'\). Given that \(n\) is coprime with \(n'\), we can invoke Euclid's lemma to conclude that \(n\) is in fact a divisor of \(k'\), that is there exists some integer \(\kappa\) such that \(k'=\kappa n\). Thus we have \(N=\kappa n n'\) which yields \(kk'=\kappa N\). Thus for coprime divisors \(n,n'\) of \(N\), we necessarily have
\begin{equation}
    \zeta_N^{kk'}=1\;,
\end{equation}
and hence the generators of \(\Cl{n}\) and \(\Cl{n'}\) mutually commute inside \(\Cl{n}\grotimes\Cl{n'}\). Furthermore, 
\begin{equation}
    \begin{split}
        \gcd{(k,k')} &= \gcd{\bigg(\frac{N}{n},\frac{N}{n'}\bigg)}\\
        &= \gcd{(\kappa n',\kappa n)}\\
        &= \kappa\gcd{(n',n)}\\
        &=\kappa\\
        &=\frac{N}{nn'}\;.
    \end{split}
\end{equation}
By B\'{e}zout's lemma, there is some \(\bbZ\)-linear combination of \(k\) and \(k'\) which equals \(\gcd{(k,k')}=\kappa\), which by the last line we can interpret as the exponent of the generator \(\xi^\kappa\) for the subalgebra \(Cl_N^{(nn')}\). Let us fix \(mk+m'k'=\kappa\), where \(m\) can be taken modulo \(n\) and \(m'\) modulo \(n'\). Note that this implies \(mn'+m'n=1\). Since the \(\bbZ_N\)-grading in \(\Cl{n},\Cl{n'},\Cl{nn'}\), and \(\Cl{n}\grotimes \Cl{n'}\) are all inherited from that of \(Cl_N\) by construction, we have the following isomorphism of \(\bbZ_N\)-graded algebras:
\begin{equation}\label{eq:cl_n_n_prime_product}
    \begin{split}
        \Cl{n}\grotimes\Cl{n'} &\xrightarrow[]{~\sim~} \Cl{nn'}\\
        \xi^{\mu k}\grotimes \xi^{\mu'k'} &\longmapsto \xi^{\mu k + \mu' k'} = \xi^{(\mu n'+\mu'n)\kappa}\;.
    \end{split}
\end{equation}
The inverse is simply given by \(\xi^{\lambda\kappa}=\xi^{\lambda(mk+m'k')}\mapsto\xi^{\lambda m k}\grotimes\xi^{\lambda m' k'}\), where the respective exponents can be taken modulo \(n\) and \(n'\). This is essentially just the Chinese Remainder Theorem, and is analogous to the group theoretic result that \(\bbZ_n\times\bbZ_{n'}\cong\bbZ_{nn'}\) whenever \(n\) and \(n'\) are coprime. Furthermore, the fact that \(n,n'\) are both coprime unitary divisors implies that \(nn'\) is also a unitary divisor of \(N\), and thus \(\Cl{nn'}\) is correspondingly also a GCSA.

One may take in particular \(n'=k\) above, so that \(\kappa=1\) and we have \(Cl_N\cong\Cl{n}\grotimes\Cl{N/n}\). In view of the fundamental theorem of arithmetic, this allows us to use the prime factorisation of \(N\) to decompose the generalised Clifford algebra \(Cl_N\) into a \(\bbZ_N\)-graded tensor product of subalgebras for each prime power factor. Concretely, writing \(n_i=p_i^{r_i}\) as in Eq.~\eqref{eq:prime_decomp_N}, we have
\begin{equation}\label{eq:Z_N_group_decomp}
    \bbZ_N\cong \bbZ_{n_1}\times \dots\times \bbZ_{n_\ell}\;,
\end{equation}
and similarly
\begin{equation}
    Cl_N\cong \Cl{n_1}\grotimes\dots\grotimes \Cl{n_\ell}\;.
\end{equation}
In view of the $\bbZ_N$-graded algebra types introduced in \autoref{defn:algebra_types}, we note that \(\Cl{n_i}\) is of type \((0,\dots,0,1_i\,,0,\dots,0)\) where \(1_i\) denotes the only non-zero entry, which is in the \(i\)-th position. For \(i\neq j\) we clearly have that \(\Cl{n_in_j}\) is of type
\begin{equation}
    (0,\dots,0,1_i\,,0,\dots,0)+(0,\dots,0,1_j\,,0,\dots,0)=(0,\dots,0,1_i\,,0,\dots,0,1_j\,,0,\dots,0)\;.
\end{equation}
Now consider two copies of \(\Cl{n_i}\), and denote their respective degree \(k_i\) central generators as \(x,z\). Let \(x^r\grotimes z^s \in Z( \Cl{n_i}\grotimes\Cl{n_i})\). Then for all \(a,b\) we have
\begin{equation}\label{eq:odd_odd_commutativity}
    (x^r\grotimes z^s)(x^a\grotimes z^b) = (x^a\grotimes z^b)(x^r\grotimes z^s)\;.
\end{equation}
In particular, consider the case \(a=1,b=0\). Then
\begin{equation}
    (x^r\grotimes z^s)(x\grotimes 1)=\zeta^{k_i^2 s}(x^{r+1}\grotimes z^s)=\zeta^{k_i^2 s}(x\grotimes 1)(x^{r}\grotimes z^s)\;,
\end{equation}
so if we want this to equal the right hand side of Eq.~\eqref{eq:odd_odd_commutativity}, we require \(k_i^2s=0\mod{N}\), thus \(s=0\) or \(s=tn_i\) for some integer \(t\). In either case we have \(k_i s=0\mod{N}\). The degree of \(z^s\) is \(k_is=0\mod{N}\), so we conclude \(z^s\in \bbC\) since the only degree zero elements in \(\Cl{n_i}\cong \bbC[z]\) are elements of the underlying field. Repeating this argument instead with \(a=0,b=1\) yields an analogous result for \(x^r\). Therefore \(Z( \Cl{n_i}\grotimes\Cl{n_i})=\bbC\), implying that the algebra is of even type. In other words, for each \(i\)-th component \(\tau_i\) of \(\tau\in\bbZ_2^\ell\) we have \(\tau_i+\tau_i=0\). Then indeed we see that under the operation of the graded tensor product, we have not only a set but a group of periodic algebra types given by \(T=\bbZ_2^\ell\). Since a key corollary of the structure theorem is that complex \(\bbZ_N\)-GCSAs are essentially represented by algebras of the form \(\Cl{n}\) for a unitary divisor \(n\), this means that we can equate the \(\bbZ_N\)-graded Brauer group \(\grBr=\grBr(\bbC)\) of \(\bbC\) with the group \(T\) of types, i.e.
\begin{equation}
    \grBr=\bbZ_2^\ell\;.
\end{equation}

Let us offer some physical intuition for what we have just derived. In Ref.~\cite{2013PhRvB..88h5115M} it was shown in the case of \(N=p\) a prime number that two topologically non-trivial parafermion chains can be combined into a single effective chain in the trivial phase. Thus the phases considered possess a \(\bbZ_2\) group structure under stacking. The derivation therein was based on a consideration of hopping terms in the associated combined chain Hamiltonian when the anyonic statistics of the parafermions is taken into account, and the implications this has for the fractionalisation of the charge operator in the combined chain. Here we have effectively reproduced this observation instead through a classification of \(\bbZ_N\)-GCSAs, which arise naturally out of the parafermion modes. Moreover we have demonstrated that there is an effective \(\bbZ_2\) stacking rule for each unique prime factor of \(N\), and that non-trivial phases associated to distinct prime factors can be combined into a non-trivial phase associated to their product.

We finally note here in passing that parafermionic MPS provide an alternative avenue to derive the stacking rules of two non-trivial phases through their graded tensor product. An illustration of this computation can be found in Appendix~\ref{sec:appdx_mMPS_stacking_technicals} for the special case of two algebras of the same type.

\subsection{Graded algebras corresponding to non-unitary divisors of \(N\)}\label{sec:graded_algebras_nonunitary_divisor}
For illustrative purposes, let us return to the case of a $\bbZ_N$-graded algebra corresponding to a non-unitary divisor \(n\) of \(N\), and specifically take \(\Cl{n}\). The choice of this algebra for consideration in particular is motivated by the fact that it represents the algebra of a parafermion boundary mode, and it is known that phases labelled by non-unitary divisors feature spontaneous symmetry breaking of the parafermion parity \(\bbZ_N\to\bbZ_{N/g}\) with $g=\gcd(n,N/n)$, potentially alongside residual parafermionic topological order \cite{Bondesan:2013JSMTE..10..024B}. 

We have shown that such an algebra possesses a non-trivial graded centre, so it is not a GCA. We can go one step further and fully characterise this graded centre. Suppose \(x\in \hat{\cZ}(Cl_N^{(n)})\) is a homogeneous element in the graded centre. As in the proof of \autoref{lemma:GCSA_implies_unitary} we can write such an element as
\begin{equation}
    x=\xi^{i k}=\xi^{i sg},\quad i=0,1,\dots,n-1\;.
\end{equation}
Since \(x\) is graded central, it in particular graded commutes with the generator \(\xi^k=\xi^{sg}\), which imposes the constraint that there exists some \(j\in\bbZ\) such that
\begin{equation}
    i s^2g^2=j N=j rs g^2\quad\implies\quad i s=j r\;.
\end{equation}
Since \(r,s\) are coprime this implies \(i=d r\) for some \(d\). Note that \(d\) can be taken modulo \(g\) since \(i=gr\) implies \(\xi^{i k}=1\). We conclude that any distinct value of \(d=0,1,\dots, g-1\) yields a distinct homogeneous element in the graded centre. Thus we obtain the decomposition
\begin{equation}
    \hat{\cZ}(Cl_N^{(n)}) = \bbC\oplus \bbC \xi^{rsg} \oplus\cdots\oplus\bbC\xi^{(g-1)rsg}\;.
\end{equation}
The fact that this is non-trivial and contains exactly \(g\) homogeneous direct summands is unsurprising in view of the physical picture, since we can interpret it as a reflection of the fact that such algebras correspond to phases featuring spontaneous symmetry breaking of the \(\bbZ_N\) parafermionic parity group down to \(\bbZ_{N/g}\), in general alongside topological order \cite{Bondesan:2013JSMTE..10..024B}. Note that in the special case \(n=g\), i.e. \(r=1\), then the entire algebra \(Cl_N^{(n)}\) is graded-commutative, and there is correspondingly no topological order present, only symmetry breaking. In particular if \(n=p_j^{\lambda_j}\) (\(0<\lambda_j<r_j\)) so that
\begin{equation}
    k=N/n=\prod_{i=1}^\ell p_i^{r_i-\delta_{ij}\lambda_j}\;,
\end{equation}
we see that \(g=p_j^{\min(\lambda_j,r_j-\lambda_j)}\). Thus whenever \(\lambda_j\leq\frac{1}{2}r_j\) we necessarily have \(g=n\) and therefore no non-trivial topological phase, only symmetry breaking with a \(g\)-fold ground state degeneracy. This special case generalises straightforwardly to the case when \(n\) may contain more than one prime power factor. In general \(n=\prod_{i=1}^{\ell}p_i^{\lambda_i}\) where \(0\leq\lambda_i\leq r_i\), so \(k=\prod_{i=1}^\ell p_i^{r_i-\lambda_i}\) and
\begin{equation}
    g=\prod_{i=1}^\ell p_i^{\min(r_i-\lambda_i,\lambda_i)}\;.
\end{equation}
If there are any \(\lambda_j\) with \(0<\lambda_j<r_j\) then \(n\) is non-unitary, and if for all \(j\) we have \(\lambda_j\leq\frac{1}{2} r_j\), then \(g=n\) and there is only spontaneous symmetry breaking. If there is at least one \(j\) for which \(\lambda_j>\frac{1}{2}r_j\) then there is at least some residual topological order in addition to spontaneous symmetry breaking.

While in general we might naively like to think of \(\Cl{n}\) as more or less a \(\bbZ_n\)-graded \(Cl_n\) embedded as a \(\bbZ_N\)-graded subalgebra living inside \(Cl_N\), in the non-unitary case this intuitive impression fails to hold. From a purely group theoretic or number theoretic perspective this is not surprising: \(n\) being non-unitary means we cannot include \(\bbZ_n\) into \(\bbZ_N\) as a direct summand. We can also see this reflected on the level of graded algebras, which in turn reflects the underlying physical situation. On the one hand, \(Cl_n\grotimes Cl_n\) as a graded tensor product of \(\bbZ_n\)-graded algebras features powers of the primitive root of unity \(\zeta_n\) as the braiding cross-terms in its algebra multiplication structure as sketched in Eq.~\eqref{eq:Cl_little_n_algebra}.

However, \(\Cl{n}\grotimes\Cl{n}\) as a graded tensor product of \(\bbZ_N\)-graded algebras features \(\zeta_N^{k^2}=\zeta_{rsg^2}^{s^2g^2}=\zeta_r^s\) factors as in Eq.~\eqref{eq:Cl_N_n_algebra}. We note that \(r,s\) are coprime, so while \(\zeta_r^s\) fails to be a primitive \(n\)-th root of unity, it is a primitive \(r\)-th root of unity. Since it is precisely these root of unity terms that algebraically capture the physical parafermion statistics, we see that the naive impression should be corrected to instead interpreting \(\Cl{n}\) as ``truly'' a \(\bbZ_r\)-graded algebra of effective \(\bbZ_r\) parafermion modes, instantiated as a \(\bbZ_N\)-graded subalgebra of \(Cl_N\).\footnote{This intuition can probably be formalised as a statement about \(\bbZ_r\)-graded algebras (with a certain braiding) being embedded into a category of \(\bbZ_N\)-graded algebras by a braided monoidal functor, but we elect not to delve into those details here.} 

If we recast \(\Cl{n}\) as \(\bbZ_r\)-graded, we note that it decomposes as
\begin{equation}
\begin{split}
    \Cl{n}=&\left(\bbC\oplus\bbC\xi^{rk}\oplus\cdots\oplus\bbC\xi^{(g-1)rk}\right)\\
    &\oplus\xi^{k}\left(\bbC\oplus\bbC\xi^{rk}\oplus\cdots\oplus\bbC\xi^{(g-1)rk}\right)\\
    &\oplus\cdots\\
    &\oplus\xi^{(r-1)k}\left(\bbC\oplus\bbC\xi^{rk}\oplus\cdots\oplus\bbC\xi^{(g-1)rk}\right)\;.
\end{split}
\end{equation}
We recognise each bracketed term as the graded centre \(\hat{\cZ}_N(\Cl{n})\), where we have used a subscript \(N\) to clarify that this is with respect to the \(\bbZ_N\) grading. Note that in the case \(g=n\) (corresponding to \(r=1\)) we simply have \(\Cl{n}=\hat{\cZ}_N\big(\Cl{n}\big)\), i.e. all of the parafermion modes \(\xi^{mk}\) are mutually bosonic for all \(m\), so that \(\Cl{n}\) coincides with the bracketed term. As a \(\bbZ_r\)-graded algebra, each bracketed term contains elements which all have degree zero. As such, we can construct \(g\) orthogonal idempotents
\begin{equation}
    e_i=\frac{1}{g}\sum_{j=0}^{g-1}\zeta_g^{ij}\xi^{jrk}\;,\quad i\in\bbZ_g\;,
\end{equation}
which satisfy \(1=\sum_{i=0}^{g-1}e_i\). Then \(\Cl{n}\) decomposes into a sum of ideals
\begin{equation}
    \Cl{n}=\bigoplus_{i=0}^{g-1} e_i\Cl{n}\;.
\end{equation}
Crucially, while these are not \(\bbZ_N\)-graded ideals, they \emph{are} \(\bbZ_r\)-graded ideals. This explicitly realises \(\Cl{n}\) as a non-simple \(\bbZ_r\)-graded algebra with \(g\) \(\bbZ_r\)-graded simple direct summands.

A natural question arises: is \(e_i\Cl{n}\) a \(\bbZ_r\)-GCSA for each \(i\)? The answer is yes. Note first that everything commutes, so each ideal coincides with its own (ungraded) centre. Note further that if \(r=1\) then this centre is simply \(\bbC\), which is the trivial case in which there is only spontaneous symmetry breaking present. If \(r>1\) then suppose \(x=e_ic\xi^{\mu k}\in\hat{\cZ}_r\big(e_i\Cl{n}\big)\) is a homogeneous element in the \(\bbZ_r\)-graded centre of a given ideal, where generically \(\mu=0,\dots,n-1\) and \(c\in\bbC\), which we can take to be \(c=1\) without loss of generality. This means that for all homogeneous elements \(e_i\xi^{\nu k}\in e_i\Cl{n}\) we have
\begin{equation}
    e_i\xi^{\mu k}e_i\xi^{\nu k}= e_i\xi^{\nu k}e_i\xi^{\mu k}=\zeta_r^{\mu\nu}e_i\xi^{\nu k}e_i\xi^{\mu k}\;,
\end{equation}
but everything commutes so we must have \(\mu\nu=0\) modulo \(r\) for all \(\nu=0,\dots,n-1\), implying \(\mu=d r\) for some integer \(d\). But then \(e_i\xi^{d rk}=\zeta_g^{-d i}e_i\in \bbC e_i\). Thus the \(\bbZ_r\)-graded centre of \(e_i\Cl{n}\) only consists of scalar multiples of \(e_i\), i.e. \(\hat{\cZ}_r\big(e_i\Cl{n}\big)\cong\bbC\). Thus each ideal is central and simple as a \(\bbZ_r\)-graded algebra, and we furthermore recognise
\begin{equation}
    e_i\Cl{n}\cong \frac{\bbC[\chi]}{(\chi^r-1)}\cong Cl_r\;,
\end{equation}
where the isomorphisms are of \(\bbZ_r\)-graded algebras. 

All of this is to say that when \(n\) is a non-unitary divisor of \(N\), the corresponding algebra \(\Cl{n}\) of parafermion modes decomposes as a \(g\)-fold direct sum of \(\bbZ_r\)-parafermion algebras. The decomposition precisely reflects the spontaneous symmetry breaking of parafermion parity \(\bbZ_N\to\bbZ_{N/g}\), where each summand of the algebra represents one of the \(g\) degenerate ground states \cite{Bondesan:2013JSMTE..10..024B}. In an open chain there is an additional contribution of a factor of \(n/g=r\) to the degeneracy which reflects the topologically protected effective \(\bbZ_r\) parafermion modes \cite{Bondesan:2013JSMTE..10..024B}. The total degeneracy in an open chain is \(n\)-fold as expected in view of the Fradkin-Kadanoff duality, by which this parafermion chain corresponds to a \(\bbZ_n\)-broken phase of \(\bbZ_N\) clock spins. The topological degeneracy is lifted when suitable closed boundary conditions are imposed \cite{Bondesan:2013JSMTE..10..024B}. This distinction between symmetry-broken degeneracy and topological degeneracy is an important feature of parafermion chains, and we have shown that this can be formally instantiated on a purely algebraic footing in terms of the structure of parafermion mode algebras, and to what extent they fail to be central simple in the graded sense.

We end this section by noting that because the algebras for non-unitary \(n\) we have considered here are not GCSAs, they do not fall within the purview of the graded Brauer group. Physically they correspond to phases which exhibit symmetry-breaking, and they are accordingly not invertible. They therefore do not feature in our analysis of the stacking law for parafermionic topological phases.

\section{Topological invariants for parafermionic systems with symmetries}\label{sec:symmetries_of_parafermions}

We now turn our attention to 1D systems of parafermions which are symmetric under the action of a global internal symmetry group \(G\). We first of all explain how $G$ can be interpreted as an extension of the intrinsic parafermionic symmetry $\bbZ_N$ in Section~\ref{sec:parafermion_groups_as_extensions}. In view of the Fradkin-Kadanoff duality between gapped bosonic phases possessing a \(\bbZ_N\) symmetry and parafermionic phases, this insight is then used to draw a correspondence between  bosonic SPT phases, classified in terms of cohomology groups $H^2(G,U(1))$ (see Refs.~\cite{Pollmann:2012PhRvB..85g5125P,Chen:2011PhRvB..83c5107C,Schuch:2011PhRvB..84p5139S,Duivenvoorden:2012arXiv1206.2462D}), and parafermionic phases protected by the same group \(G\) reinterpreted as a parafermionic symmetry group. We achieve this through the lens of a novel \emph{paracohomology} construction, generalising the established supercohomology approach for classifying fermionic phases \cite{Gu:2014PhRvB..90k5141G,Kapustin:2018PhRvB..98l5101K,Turzillo:2019PhRvB..99c5103T,Turzillo:2024JHEP...10..034T}. 

The classification of bosonic SPT phases can also be treated on the grounds of their postulated correspondence with invertible \(G\)-equivariant topological quantum field theories, which makes use of \(G\)-equivariant algebras arising in MPS descriptions of these phases \cite{Shiozaki:2017JHEP...04..100S,Kapustin:2017JHEP...03..006K}. This has been further extended to a classification of fermionic SRE phases -- including both SPT phases as well as the non-trivial Majorana chain, and their combinations -- in terms of \(G\)-equivariant (central simple) superalgebras \cite{Kapustin:2018PhRvB..98l5101K, Turzillo:2019PhRvB..99c5103T}. We adopt this algebraic perspective and provide a construction of \(G\)-equivariant $\bbZ_N$-graded central simple algebras, and show that these permit a classification precisely by a set of invariants comprising paracohomology pairs in addition to the type invariants associated with the graded Brauer group \(\grBr\) constructed in Section~\ref{sc:GCSATypes}. We leave it to Section~\ref{sec:stacking} to investigate the group structure of the resulting full invariant.

\subsection{\label{sec:parafermion_groups_as_extensions}General symmetries as extensions of parafermionic parity}

Let us consider a parafermionic system that is invariant under a global internal symmetry group \(G\). We note that parafermionic degrees of freedom come equipped with the intrinsic \(\bbZ_N\) parafermion parity symmetry and are naturally expressed in a charge eigenbasis as in Eq.~\eqref{eq:local_charge_operator}. We impose for convenience that the general action of \(G\) does not contain elements which non-trivially act on the \(\bbZ_N\) symmetry elements, for instance via parafermion charge conjugation. Under these circumstances, a parafermionic symmetry group \(G\) always contains a distinguished \emph{central} element \(z\) called the parafermion parity operator that generates a central \(\bbZ_N\) subsymmetry,\footnote{We sometimes think of \(\bbZ_N\) multiplicatively as powers of \(z\) and sometimes additively as integers modulo \(N\) depending on the context. The choice at the time will be clear and will be motivated by computational or notational convenience.} though this does not necessarily mean \(\bbZ_N\) is a direct summand of \(G\). The most general case is instead that \(\bbZ_N\) realises a central extension of the form
\begin{equation}\label{eq:parafermion_extension}
    1\xrightarrow{\quad} \bbZ_N \xrightarrow{~i~} G \xrightarrow{~b~} G_b \xrightarrow{\quad} 1\;,
\end{equation}
where \(G_b=G/\bbZ_N\) is the remaining quotient bosonic symmetry group. This is analogous to the realisation of fermionic symmetry groups for \(N=2\) \cite{Gu:2014PhRvB..90k5141G,Turzillo:2024JHEP...10..034T}. We call the first named map \(i\) since it is an inclusion of \(\bbZ_N\) as a subsymmetry of $G$, and we call the quotient map \(b\) for ``bosonic''. 

We typically furnish such an extension above with \emph{set-theoretic} maps \(s:G_b\to G\) satisfying \(b\circ s=\id_{G_b}\) and \(t:G\to \bbZ_N\) satisfying \(t\circ i=\id_{\bbZ_N}\), which we call a \emph{section} and a \emph{trivialisation}, respectively. We impose the constraint \(t\circ s=0\), where on the right-hand side we mean the trivial map. Note that the section map essentially chooses a representative for cosets in the quotient group \(G_b\), so this choice of compatibility between \(t\) and \(s\) is such that we make a consistent choice of representative that in essence contains no powers of parafermion parity symmetry, with respect to the chosen trivialisation. The choice of these maps typically has some physical motivation, which we shall come back to later. It is important to stress that these maps need not be group homomorphisms. When they are, this means that the short exact sequence in Eq.~\eqref{eq:parafermion_extension} \emph{splits} and the parafermionic symmetry group is accordingly a direct product \(G\cong G_b\times\bbZ_N\).\footnote{It is a direct product instead of a semi-direct one because we assumed $\bbZ_N$ to be central. If we permitted an action of the subgroup \(G_b\) on \(\bbZ_N\) by outer automorphisms we would instead obtain \(\bbZ_N \rtimes G_b\).}

Given a section function \(s\), one can characterise the extension \eqref{eq:parafermion_extension} by the failure of \(s\) to be a group homomorphism. Concretely, for \(g_b,h_b\in G_b\) we necessarily have
\begin{equation}\label{eq:section_failure}
    s(g_b)s(h_b)=z^{\psi(g_b,h_b)}s(g_bh_b)\;.
\end{equation}
The term \(\psi\) in the exponent is a map \(G_b\times G_b\to \bbZ_N\) (with $\bbZ_N$ interpreted additively) which precisely encodes this failure, though it is not unique in this regard. Namely, we have some freedom to choose a different section function \(s'\), as long as it satisfies the defining constraint \(b\circ s'=\id_{G_b}\). We can relate such an equivalent section \(s'\) to the original \(s\) as \(s'(g_b)=z^{q(g_b)}s(g_b)\) where $q:G_b\to\bbZ_N$. Then we find
\begin{equation}
\begin{split}
    s'(g_b)s'(h_b) &= z^{q(g_b)+q(h_b)}s(g_b)s(h_b)\\
    &=z^{q(g_b)+q(h_b)+\psi(g_b,h_b)}s(g_bh_b)\\
    &=z^{q(g_b)+q(h_b)-q(g_bh_b)+\psi(g_b,h_b)}s'(g_bh_b)\;,
\end{split}
\end{equation}
which defines a new map \(\psi'=\psi +\delta q\). Here \(\delta\) means the coboundary map applied to the 1-cochain (function) \(q\in C^1(G_b,\bbZ_N)\). Consistency of \(\psi\) with respect to associativity of multiplication in \(G\) imposes \(\delta\psi=0\). We can thus specify the overall parafermionic symmetry group $G$ in terms of the bosonic group \(G_b\) together with a choice of extension class \([\psi]\in H^2\left(G_b,\bbZ_N\right)\). The sequence~\eqref{eq:parafermion_extension} splits and we thus have \(G\cong G_b\times\bbZ_N\) precisely when \(\psi=\delta q\) for some function \(q:G_b\to\bbZ_N\), which on the level of group cohomology translates into \([\psi]=0\). In other words this means we can consistently choose a section map that is a \emph{group homomorphism} so that elements \(g\in G_b\) correspond to elements \((g,0)\in G\) in a way that is compatible with the group structure. While \(\psi\) captures the failure of \(s\) to be a homomorphism, the failure of the trivialisation \(t\) to be a homomorphism is also captured by \(\psi\) since \(b^*\psi=-\delta t\). Note that this does not mean \(\psi\) is trivial, only its pullback by the bosonic projection map \(b\). 

While it is certainly interesting to consider non-split cases, we will focus on the split case. In fact, we will argue in Section~\ref{sc:EquivarianceNontrivial} that the complete set of all non-trivial intrinsically parafermionic topological phases that exhibit parafermionic zero-modes \emph{only} arises when we have such a split symmetry group. Otherwise the only topologically non-trivial phases are those corresponding to unitary divisors \(n\) where the symmetry group partially splits as \(G\cong (G/\bbZ_n)\times\bbZ_n\) alongside parafermionic SPT phases. If there is no non-trivial subgroup \(\bbZ_n\subseteq \bbZ_N\) for which \(G\cong (G/\bbZ_n)\times\bbZ_n\) then the only invertible phases are parafermionic SPT phases.

The previous discussion was implicitly assuming that the symmetry group $G$ is implemented by means of unitary operators. However, many physical systems possess an invariance under time-reversal \(\bbZ_2^T\), which acts on the physical Hilbert space as an anti-unitary operator. Parafermions have a natural setting as boundary degrees of freedom in fractional quantum Hall systems \cite{Lindner:2012PhRvX...2d1002L,Clarke:2013NatCo...4.1348C} which rely on the presence of a magnetic field -- which explicitly breaks time-reversal symmetry -- but there are other potential realisations of parafermions which thus make it sensible to consider time-reversal in the context of parafermionic gapped phases \cite{Cheng:2012PhRvB..86s5126C,2015PhRvB..91w5112S,2015PhRvL.115f5301M}.

Provision for anti-unitary symmetries, including time-reversal, can be made by specifying a homomorphism \(\theta:G\to\bbZ_2\), where \(\theta(g)=0\) indicates that the group element \(g\) is implemented as a unitary symmetry while it is realised as an anti-unitary symmetry for \(\theta(g)=1\). We note that the parafermionic parity \(\bbZ_N\) itself is always a unitary symmetry group.

Since \(\bbZ_N\) lies in the kernel of the map \(\theta\), the map descends to a unique map \(\overline{\theta}:G_b\to\bbZ_2\) satisfying \(\overline{\theta}\circ b=\theta\). We denote the kernel of this map as \(G_0\), and it is the subgroup consisting of all bosonic symmetry group elements which are implemented as unitary transformations. This is to say that alongside the central extension defining the parafermionic symmetry group \(G\), we also have an extension
\begin{equation}
    1\xrightarrow{\quad} G_0 \xrightarrow{\quad} G_b \xrightarrow{~\theta~} \bbZ_2 \xrightarrow{\quad} 1\;.
\end{equation}
We will leave an analysis of anti-unitary symmetries in the context of parafermion phases to future work and assume $\theta(g)=0$ from now on.

\subsection{Paracohomology invariants}\label{subsec:paracohomology}

There is a widely celebrated result that \emph{bosonic} SPT phases in one spatial dimension protected by symmetry group \(G\) are classified by group cohomology \(H^2(G,U(1))\) \cite{Chen:PhysRevB.87.155114,Pollmann:2012PhRvB..85g5125P,Gaiotto:2019JHEP...05..007G}. Here \(U(1)\) is the abelian group regarded as a \(G\)-module. We are restricting to the case where \(G\) is a unitary symmetry group, so \(U(1)\) is a trivial \(G\)-module. This cohomological classification can be realised explicitly for Hamiltonians with ground states that take the form of matrix product states, for which the symmetry acts on the virtual (entanglement) degrees of freedom via projective representations, which are in one-to-one correspondence with the second cohomology group \cite{Pollmann:2012PhRvB..85g5125P}. Alternatively but equivalently, such matrix product ground states of bosonic SPT phases with open boundary conditions host fractionalised edge degrees of freedom which transform projectively (anomalously) under the action of the symmetry group $G$. 

In view of the Fradkin-Kadanoff transformation, which affords a dictionary between bosonic and parafermionic gapped phases, we argue that the set of parafermionic SPT phases is also given by \(H^2(G,U(1))\) where \(G\) is the given parafermionic symmetry group. We now outline a procedure to take this data and recast it to describe such phases in terms of cohomological data for the bosonic subsymmetry \(G_b\). Note that this is sensible in the context of topological phases of parafermions, in which the \(\bbZ_N\) symmetry is necessarily unbroken.\footnote{At least for topological phases of parafermions that we are mostly interested in. This is not the case for parafermion condensate phases, which feature spontaneous symmetry breaking of \(\bbZ_N\), possibly alongside topological order. We refer to Ref.~\cite{Bondesan:2013JSMTE..10..024B} for a detailed discussion of such cases in the absence of additional symmetries.} Our exposition follows an analogous procedure for the classification of fermionic SPT phases in terms of supercohomology \cite{Gu:2014PhRvB..90k5141G,Turzillo:2024JHEP...10..034T, Gaiotto:2016IJMPA..3145044G, Kapustin:2018PhRvB..98l5101K}.

We recast a cohomology class \([\omega]\in H^2(G,U(1))\) into a pair
\begin{equation}
    (\omega, \nu)\in C^2(G,U(1))\times C^1(G,\bbZ_N)\;,
\end{equation}
where \(\omega\) is a representative of the cohomology class satisfying the 2-cocycle condition \(\delta\omega=0\), that is
\begin{equation}
  \label{eq:CocycleCondition}
    \delta\omega(g,h,k)=\omega(h,k) + \omega(g,hk)-\omega(g,h)-\omega(gh,k)=0\;,
\end{equation}
and \(\nu\) is a \(\bbZ_N\)-valued cochain that is defined by
\begin{equation}\label{eq:nu_g}
    \frac{1}{N}\nu(g)=\omega(z,g)-\omega(g,z)\;,
\end{equation}
up to coboundary transformations. Recall that \(z\) denotes the distinguished parafermion parity generator. The factor of \(1/N\) appearing in the above expression is really a map that takes the \(\bbZ_N\)-valued cochain \(\nu\), taken as an additive group, to the group \(U(1)\cong \mathbb{R}/\bbZ\) considered also as an additive group. Let us observe that \(\nu\) as defined satisfies \(\nu(z^rg)=\nu(g)\) for any \(g\in G\) and any \(r=0,\dots,N-1\). It is trivially true for \(r=0\). Suppose it is true for \(r-1\), and compute
\begin{equation}
    \begin{split}
        \omega(z,z^rg)-\omega(z^rg,z)
        &=\omega(z,z^{r-1}gz)-\omega(zz^{r-1}g,z)\\
        &= \omega(z,z^{r-1}g)-\omega(z^{r-1}g,z)\;,
    \end{split}
\end{equation}
using the 2-cocycle condition \eqref{eq:CocycleCondition} for \(\omega\) and centrality of \(z\). By induction we have the claimed result.

Furthermore, for \(g\in G\) and any \(r\), we have
\begin{equation}
    \begin{split}
        \omega(z^r,g) &= \omega(z^{r-1},g)+\omega(z,z^{r-1}g)-\omega(z,z^{r-1})\;,\\
        \omega(g,z^r) &= \omega(g,z^{r-1})+\omega(gz^{r-1},z)-\omega(z^{r-1},z)\;.
    \end{split}
\end{equation}
By the previous result, and noting that \(\nu(z)=0\), we have
\begin{equation}
    \omega(z^r,g)-\omega(g,z^r)=\omega(z^{r-1},g)-\omega(g,z^{r-1}) + \frac{1}{N}\nu(g) = \frac{r}{N}\nu(g)\;,
\end{equation}
where the second equality follows by a similar inductive argument.

At present, the element \(\nu\) appearing in the pair \((\omega,\nu)\) does not contain any information not already captured by \(\omega\), since it is completely defined by \(\omega\). As such, this pair is essentially the same information as the \(G\)-cocycle \(\omega\). We wish to further recast the pair \((\omega,\nu)\) into a pair that explicitly depends on the bosonic quotient \(G_b\), but crucially still retains the original data of \(\omega\). This is physically motivated by the consideration that the \(\bbZ_N\) parafermion parity symmetry is an intrinsic feature, and by contrast the bosonic quotient symmetry is in a sense ``additional''. However, note that one cannot break the \(G_b\) symmetry separately from \(\bbZ_N\) when the extension class \([\psi]\in H^2(G_b,\bbZ_N)\) is non-trivial.

Given a section map \(s:G_b\to G\) with extension class \([\psi]\in H^2(G_b,\bbZ_N)\) we can define a pair
\begin{equation}\label{eq:paracohomology_pair_pullback}
    (\alpha,\beta)=(s^*\omega,s^*\nu)\in C^2(G_b,U(1))\times C^1(G_b,\bbZ_N)\;,
\end{equation}
as the pullback of \((\omega,\nu)\) by \(s\), giving us the defining data of what we shall henceforth call a \emph{paracohomology} class representative, by analogy with supercohomology \cite{Gu:2014PhRvB..90k5141G} for the \(\bbZ_2\) case. These cochains are subject to the conditions
\begin{equation}\label{eq:alpha_beta_coboundary}
    \begin{split}
        \delta\alpha &= \frac{1}{N}\beta\cup\psi\;,\\
        \delta\beta &= 0\;,
    \end{split}
\end{equation}
with equivalence under transformations of the form
\begin{equation}\label{eq:alpha_gauge_transformation}
    \alpha \mapsto \alpha + \delta\mu_1 + \frac{1}{N}\mu_0\cup\psi\;,
\end{equation}
where \(\mu_1\in C^1(G_b,U(1))\) is a \(G_b\) 1-cochain, i.e.\ a map \(G_b\to U(1)\), and \(\mu_0\in C^0(G_b,\bbZ_N)\cong\bbZ_N\) is an element of \(\bbZ_N\) as an additive group. Here \(\cup\) denotes the \emph{cup product}. This operation is specified on the level of cochains by
\begin{equation}\label{eq:cup_product}
    (\kappa\cup\lambda)(g_1,\dots,g_k,g_{k+1},\dots,g_{k+l}) = \kappa(g_1,\dots,g_k)\lambda(g_{k+1},\dots,g_{k+l})\;,
\end{equation}
where \(\kappa\in C^k(G,A)\) is a \(k\)-cochain and \(\lambda\in C^l(G,A)\) is an \(l\)-cochain, each valued in the same module (abelian group) \(A\). The right hand side of Eq.~\eqref{eq:cup_product} is a \((k+l)\)-cochain in \(C^{k+l}(G,A)\). We write \(A\) here since the expression is a general cohomological construction, but note that in our case we only ever compute cup products for which \(A=\bbZ_N\). An important feature of the cup product is that it is antisymmetric \emph{in cohomology} on odd cochains,
\begin{equation}
    \kappa\cup\lambda \sim (-1)^{kl}\lambda\cup\kappa\;,
\end{equation}
a feature that will appear frequently in Section~\ref{sec:stacking} when we derive the stacking structure of invertible parafermionic phases.

An important aspect of our paracohomology construction is that the constraints on \(\alpha\) in Eq.~\eqref{eq:alpha_beta_coboundary} together with its gauge freedom in Eq.~\eqref{eq:alpha_gauge_transformation} render it not generally a 2-cocycle with equivalence up to 1-coboundaries. Rather it is closed under a modified coboundary map 
\begin{equation}\label{eq:modified_coboundary}
    \Delta=\begin{pmatrix}
        \delta & -\frac{1}{N}(\cdot)\cup\psi \\
        0 & \delta
    \end{pmatrix} :\quad C^2(G_b,U(1))\times C^1(G_b,\bbZ_N)\to C^3(G_b,U(1))\times C^2(G_b,\bbZ_N)\;.
\end{equation}
We let \(\mathbb{A}\times\mathbb{B}\) denote the set of paracohomology pairs. Here \(\mathbb{A}\) is the set of equivalence classes of \(U(1)\)-valued \(G_b\) 2-cochains \([\alpha]\) in the kernel of \(\Delta\) under the coarser equivalence relation imposed by identifying classes \([\alpha']\sim[\alpha]\) when they differ by multiples of \(\frac{1}{N}\psi\). The factor \(\mathbb{B}\subseteq H^1(G_b,\bbZ_N)\) is the subset of \(\bbZ_N\)-valued 1-cocycles \(\beta\) for which there exists a corresponding \(\alpha\) satisfying Eq.~\eqref{eq:alpha_beta_coboundary}. If we write \(\Delta=\Delta^2\) in Eq.~\eqref{eq:modified_coboundary} and define an analogous \(\Delta^1\) defined on \(C^1(G_b,U(1))\times C^0(G_b,\bbZ_N)\) then we recognise a bijection between the set \(\mathbb{A}\times\mathbb{B}\) of paracohomology pairs and \(\bbH^2=\ker{\Delta^2}/\mathrm{im}\,\Delta^1\).

Restricting our attention to the trivial extension class, for which we may take \(\psi=0\), yields a split parafermionic symmetry group \(G\cong \bbZ_N\times G_b\). In this situation we have \(\delta\alpha=0\) with equivalence up to coboundary transformations, so we in fact have
\begin{equation}\label{eq:paracohomology_equiv_class_pairs}
    [\alpha,\beta]\in \mathbb{A}\times\mathbb{B}= H^2(G_b,U(1))\times H^1(G_b,\bbZ_N)\;.
\end{equation}
Physically, we may think of the invariant \(\alpha\) as measuring the fractionalisation of the bosonic subsymmetry \(G_b\) acting on the edge modes of an open system. The parameter \(\beta\) measures the commutator between projective \(G_b\) symmetry actions and the action of parafermion parity. This is equivalently a measurement of the degree of each projective symmetry action as a map with respect to the intrinsic \(\bbZ_N\)-grading of the Hilbert spaces on which they act. 

We wish to emphasise that the collection of all such paracohomology pairs describes the invariants of parafermionic SPT phases as a \emph{set}. The group structure is in general distinct from that on the right hand side of Eq.~\eqref{eq:paracohomology_equiv_class_pairs} and is determined by the behaviour of these invariants under stacking, which we determine in Section~\ref{sec:stacking}.

\subsection{\(G\)-equivariant \(\bbZ_N\)-graded algebras}\label{sec:equivariant_algebra_classification}

In order to extend our classification of purely topological parafermionic phases in Section~\ref{sc:GCSATypes} to include additional group symmetries these symmetries need to be incorporated into the structure of the \(\bbZ_N\)-graded algebras classifying them. To be precise, we consider an enriched classification of \(\bbZ_N\)-graded (central simple) algebras \(\cA\) upon which a symmetry group \(G\) acts via graded algebra automorphisms. This naturally leads us to study the notion of \emph{$G$-equivariant} \(\bbZ_N\)-graded (central simple) algebras.

As a parafermionic symmetry group, \(G\) can be regarded as a central extension of a bosonic symmetry group \(G_b\) by the central subgroup \(\bbZ_N\) generated by the parafermionic parity operator, as discussed in Section~\ref{sec:parafermion_groups_as_extensions}. For graded central simple algebras \(\cA\) which are matrix algebras (\(\tau(\cA)=0\)), we argue in the present section via an analogue of the Skolem-Noether Theorem in Lemma~\ref{lemma:graded_skolem_noether_theorem} that a group action compatible with the graded algebra structure is necessarily an inner automorphism. Moreover we show that this amounts to a conjugation action by projective \(G\)-representation matrices of definite parity. Notably, this has no imposition on whether the parafermionic symmetry group is a split extension or not. However, our analysis in Section~\ref{sc:GCSATypes} established that there are more types of graded central simple algebras, in particular non-trivial type algebras characterised by \(\tau(\cA)\neq0\) that have a generalised Clifford algebra \(\Cl{n}\) as their non-trivial (ungraded) centre. To be able to consider equivariant algebras of non-trivial type -- which we intuitively think of as the algebra of local operators acting on the parafermionic boundary degrees of freedom in a topologically non-trivial phase -- we show that the parafermionic symmetry group is required to split as \(G\cong G_b\times\bbZ_N\). 

Let us motivate the last observation on intuitive physical grounds; we present a more formal argument later in Section~\ref{sc:EquivarianceNontrivial}. The Fradkin-Kadanoff transformation renders an equivalence between symmetry breaking patterns of \(\bbZ_N\) labelled by unitary divisors \(n\) on the bosonic side of the duality and topological phases on the parafermionic side \cite{Fendley_2012,Bondesan:2013JSMTE..10..024B}. To be able to speak of topological parafermionic phases with additional symmetries, we require the ability to consider symmetry breaking patterns of the \(\bbZ_N\) subgroup of \(G\) without breaking any other component. This is only possible if \(\bbZ_N\) is a direct factor of \(G\).

The action of the \(\bbZ_N\) subgroup on the algebra \(\cA\) is induced by the grading, i.e.~if \(z\in G\) denotes the generator of parafermion parity, then for all \(a\in \cA\) we have
\begin{equation}\label{eq:algebra_natural_parity_action}
    z\vartriangleright a=\zeta_N^{|a|}a\;.
\end{equation}
The form of the full \(G\)-action in general depends on the type of the \(\bbZ_N\)-GCSA in question. Let us recall from Definition~\ref{defn:algebra_types} that the type of an algebra \(\cA\) is characterised by a string \(\tau\) of zeros and ones defining an element of the group \(T=\bbZ_2^\ell\), with each factor corresponding to a prime power unitary divisor of \(N\). The simplest cases are trivial or even type algebras with \(\tau=(0,\dots,0)\), or odd type algebras with \(\tau=(1,\dots,1)\).

In the ungraded setting there is a fundamental result regarding automorphisms of central simple algebras known as the Skolem-Noether theorem (see, e.g., Ref.~\cite{Gille:MR3727161}). This states that every automorphism \(\varphi\) of a central simple algebra \(\cA\) is an inner automorphism with respect to an invertible element \(u\in \cA^\times\), i.e.
\begin{equation}
    \varphi(a)=uau^{-1}\;.
\end{equation}
This does not naively generalise to the graded setting, but an analogous result still holds. We present the following result based partially on Refs.~\cite{riehm_equivariant_2005} and \cite{Vela:MR1894056}.
\begin{lemma}\label{lemma:graded_skolem_noether_theorem}
    Let \(\cA\) be a $\bbZ_N$-GCSA and let \(\varphi:\cA\to \cA\) be a graded automorphism. Then we have the following:
    \begin{enumerate}
        \item If \(\cA\) is even, or if \(\varphi\) is the identity on \(\cZ(\cA)\), then \(\varphi\) is an inner automorphism with respect to an invertible homogeneous element \(u\in \cA_0^\times\cup\dots\cup \cA_{N-1}^\times\).
        \item If \(\cA\) is not of even type, i.e.\ is \(n\)-periodic for some unitary divisor \(n\), and \(\varphi\) is not the identity on \(\cZ(\cA)\), then there exists \(r\in\{0,1,\dots, n-1\}\) for which \(\varphi\) is the composition of an inner automorphism with respect to a homogeneous element \(u\in \cA_{(k)}\) and the automorphism specified on the degree \(k=N/n\) generator \(\xi\in \cZ(\cA)\) (recall Lemma~\ref{prop:centre_degree_divisor} and Theorem~\ref{thm:structure_theorem_GCSA}) by
        \begin{equation}\label{eq:skolem_noether_action_on_centre}
            \xi\mapsto \zeta_n^r\xi\;,
        \end{equation}
        i.e. the map
        \begin{equation}
            \id_{\cA_{(k)}}\oplus \zeta_n^r\,\id_{\cA_{(k)}\xi}\oplus \cdots\oplus \zeta_n^{r(n-1)}\,\id_{\cA_{(k)}\xi^{n-1}}:
            \quad \cA_{(k)}\otimes \cZ(\cA) \to \cA_{(k)}\otimes \cZ(\cA)\;.
        \end{equation}
    \end{enumerate}
\end{lemma}
\begin{proof}
     Consider the first case. If \(\cA\) is even then it is central simple as an ungraded algebra, hence \(\varphi\) is an inner automorphism with respect to an element \(u\) by the Skolem-Noether theorem. If \(\cA\) is furthermore concentrated in degree zero, then \(u=u_0\in \cA_0=\cA\). Suppose that \(\cA\) is not concentrated in degree zero. The element \(u\) can generically be written as
     \begin{equation}
         u=u_0+u_1+\dots+u_{N-1}\;,
     \end{equation}
     where each \(u_i\in \cA_i\) is homogeneous. Note that some of the \(u_i\) may be equal to zero, but since \(u\) is invertible there must be at least one non-zero term. Let \(j\in\{0,\dots, N-1\}\) be the smallest integer such that \(u_j\neq0\). Then consider a homogeneous element \(a_q\in \cA_q\) of degree \(q\). Applying \(\varphi\) gives another element \(\varphi(a_q)=u a_q u^{-1}=b_q\in \cA_q\), since \(\varphi\) preserves degrees. We then have
     \begin{equation}
         ua_q=\sum_{i=0}^{N-1}u_i a_q = \sum_{i=0}^{N-1} b_q u_i = b_q u\;.
     \end{equation}
     For these to be equal, each of their homogeneous components must be pairwise equal. In particular \(u_ja_q=b_qu_j=ua_qu^{-1}u_j\) which implies \(u^{-1}u_ja_q=a_qu^{-1}u_j\) for any arbitrary homogeneous element \(a_q\in \cA_q\). Thus \(u^{-1}u_j\in \cZ(\cA)=\bbC\), i.e.\ there exists some \(\mu\in\bbC^\times\) such that
     \begin{equation}
         u=\mu u_j\in \cA_j\;.
     \end{equation}
     If, on the other hand, \(\cA\) is \(n\)-periodic and \(\varphi\) is the identity on \(\cZ(\cA)\), which by the structure theorem (Theorem~\ref{thm:structure_theorem_GCSA}) is equal to the centraliser \(C_\cA(\cA_{(k)})\) where $k=N/n$, then it is in particular the identity on \(\cZ(\cA_{(k)})\). Hence \(\varphi\) is an inner automorphism with respect to some element \(u\in \cA_{(k)}\), up to an arbitrary power of a degree \(k\) generator \(\xi\) of \(\cZ(\cA)\). By Theorem~\ref{thm:structure_theorem_GCSA}, \(\cA_{(k)}\) is an even type \(\bbZ_k\)-graded algebra, hence by the previous case \(u\in \cA_{(k)}\) is homogeneous.\footnote{Any equivalent invertible element \(u\xi^s\in\cA\) with \(s=1,\dots,n-1\) differs from \(u\) in degree by \(sk\) but has the same degree \(|u\xi^s|_k=|u|_k\) with respect to the effective \(\bbZ_k\) grading on \(\cA_{(k)}\), and we can without loss of generality always take \(\varphi\) to be represented by \(u\in\cA_{(k)}\) so that the \(\bbZ_N\) degree is well-defined.}

     If \(\varphi\) is not the identity on \(\cZ(\cA)\) note that \(\varphi(\xi)=\mu\xi\) for some \(\mu\in\bbC^\times\) since \(\varphi\) preserves the grading and centrality of \(\xi\). Furthermore, \(\xi^n=1\) implies \((\varphi(\xi))^n=1\) and thus \(\mu^n=1\) implies \(\mu\) is an \(n\)-th root of unity, which we can generically take to be \(\mu=\zeta_n^r\) as claimed.
\end{proof}

Even type algebras have trivial centre according to Theorem~\ref{thm:structure_theorem_GCSA}, hence they do not contain an element corresponding to the degree \(k\) generator \(\xi^k\) that appears in the generalised Clifford subalgebra \(\Cl{n}\), our archetypal \(n\)-periodic GCSA. However, an application of the generalised Skolem-Noether theorem in Lemma~\ref{lemma:graded_skolem_noether_theorem} allows for the construction of an analogous element which captures the graded structure of an even type algebra, in aid of which we now draw a useful corollary.
\begin{lemma}\label{lemma:skolem_noether_element}
    Let \(\cA\) be an even type GCSA. Then there exists a degree zero homogeneous element \(u\) such that \(uau^{-1}=\zeta_N^{|a|}a\) for all homogeneous elements \(a\in \cA\).
\end{lemma}
\begin{proof}
    Apply Lemma~\ref{lemma:graded_skolem_noether_theorem} to the graded automorphism \(\varphi:a\mapsto \zeta_N^{|a|}a\). The corresponding element \(u\) is homogeneous, and furthermore satisfies \(\varphi(u)=uuu^{-1}=u\), thus \(|u|=0\) and hence \(u\in \cA_0\).
\end{proof}
For any even type algebra \(\cA\), an element of the form \(u\) implementing the grading action of \(\bbZ_N\) will be referred to as the \emph{Skolem-Noether element} of \(\cA\). Note that this element is defined up to a non-zero scalar and there is freedom to choose \(u^N\), which we take to be \(1\).

With Lemma~\ref{lemma:graded_skolem_noether_theorem} and the definition of the Skolem-Noether element in hand, we can now consider \(\bbZ_N\)-graded central simple algebras upon which the group \(G\) acts. To preserve the algebraic and grading structure of these algebras, the group action must be given by graded algebra automorphisms for each group element \(g\in G\), i.e.\ a \(G\)-equivariant \(\bbZ_N\)-GCSA \(\cA\) possesses a map
\begin{equation}
    \varphi:G\to \mathrm{Aut}_\mathrm{gr}(\cA)\;.
\end{equation}
For later convenience we introduce the notation \(\varphi_g\coloneqq\varphi(g)\).

Suppose \(\cA'\) is another \(G\)-equivariant \(\bbZ_N\)-GCSA, with action \(\varphi':G\to\mathrm{Aut}_{\mathrm{gr}}(\cA')\). Since the graded tensor product of two grade-preserving automorphisms is again a grade-preserving automorphism, \(\cA\grotimes\cA'\) naturally possesses a \(G\)-equivariant structure given by the map \(\varphi\grotimes\varphi'\). As in the case of graded Brauer equivalence defined in Eq.~\eqref{eq:graded_brauer_equiv}, we can define an equivalence relation on \(G\)-equivariant \(\bbZ_N\)-GCSAs: consider \emph{grade-preserving linear representations} \((R, W)\) where \(R_m:G\to GL(W_m)\) for \(m=0,1,\dots, N-1\) and \(W_m\) is the eigenspace on which \(z\in G\) acts by \(\zeta_N^m\). Then let \(\mathcal{E}=\Endo{(W)}\) be the equivariant GCSA (EGCSA) on which \(g\in G\) acts as an inner automorphism with respect to \(R(g)\). Just as an endomorphism algebra represents the trivial element in \(\grBr\), the equivariant algebra \(\mathcal{E}\) represents the trivial element in the equivariant graded Brauer group. Equivalence of EGCSAs is defined as in Eq.~\eqref{eq:graded_brauer_equiv} but now simply with the stipulation that the endomorphism algebras carry the ``trivial'' equivariant structure of \(\mathcal{E}\) and that the isomorphism is \(G\)-equivariant. The fact that this is an equivalence relation amounts to the fact that the isomorphism \(\Endo{(W)}\grotimes\Endo{(W')}\cong \Endo{(W\grotimes W')}\) is equivariant \cite{riehm_equivariant_2005}. This will feature in our analysis of stacking in Section~\ref{sec:stacking}.

We proceed with a detailed discussion of what form the group action takes depending on the type of the algebra in question, first for even algebras and then for general non-trivial type algebras.

\subsubsection{Equivariance for even type algebras}\label{sec:even_algebra_equivariance}

Let us first consider the case of an even type graded central simple algebra \(\cA\) acted upon by \(G\). According to the structure theorem (Theorem~\ref{thm:structure_theorem_GCSA}), \(\cA\) is also central simple as an ungraded algebra, hence it is an endomorphism algebra and takes the general form \(\cA=\Endo{(W)}\). From Lemma~\ref{lemma:graded_skolem_noether_theorem} we know that any graded automorphism \(\varphi\in \mathrm{Aut}_\mathrm{gr}\Endo{(W)}\), in particular the group action \(\varphi_g\) for any \(g\in G\), is inner. Furthermore, each inner automorphism \(\varphi_g\) is with respect to a homogeneous element \(V(g)\in \Endo{(W)}\). By Lemma~\ref{lemma:skolem_noether_element} we can in particular identify \(Z\coloneqq V(z)\in \Endo{(W)}\) as the Skolem-Noether element implementing the action of the generator \(z\in\bbZ_N\subseteq G\) of parafermion parity.

Explicitly the \(G\)-action takes the form
\begin{equation}\label{eq:even_alg_graded_automorphism}
    \varphi_g(M)=V(g)MV(g)^{-1}
    \quad\text{ for all }\quad M\in\Endo{(W)}\;,
\end{equation}
and for homogeneous elements \(M\in\Endo{(W)}\) of degree \(|M|\in\bbZ_N\) we have
\begin{equation}
    ZMZ^{-1}=\zeta_N^{|M|}M\;.
\end{equation}
Note that by construction \(\varphi:G\to\mathrm{Aut}_\mathrm{gr}\Endo{(W)}\) is a group homomorphism. Applying this to Eq.~\eqref{eq:even_alg_graded_automorphism} demonstrates that the linear maps \(V(g):W\to W\) need only be representations up to a scalar, namely
\begin{equation}\label{eq:proj_rep_eta}
    V(g)V(h)=\eta(g,h)V(gh)\;,
\end{equation}
where \(\eta(g,h)\in\bbC^\times\). In other words, the maps \(V(g)\) form a projective representation of \(G\) on \(W\).\footnote{Note that one can equivalently think of projective representations as a genuine group homomorphism from \(G\) to \(PGL(W)\), the projective general linear group.} Concretely, we see that even type \(G\)-equivariant \(\bbZ_N\)-graded algebras are necessarily endomorphism algebras \(\Endo{(W)}\) of a projective representation \((V,W)\) of \(G\). Conversely, given any projective representation of \(G\) containing a central subgroup \(\bbZ_N\), the (non-projective) action of \(\bbZ_N\) induces a particular grading on the vector space \(W\). The algebra of endomorphisms on this space then has the structure of a \(G\)-equivariant \(\bbZ_N\)-graded algebra.

We may freely rescale the \(V(g)\) such that we can take \(\eta(g,h)\) in Eq.~\eqref{eq:proj_rep_eta} to be a phase factor, for which we write
\begin{equation}\label{eq:mult_eta_add_alpha_2_cocycle}
    \eta(g,h)=\exp{(2\pi i\,\omega(g,h))}\;,
\end{equation}
where \(\omega(g,h)\in \bbR/\bbZ\cong U(1)\). Any projective representation such as \(V\) is described by a 2-cocycle \(\omega\) representing an equivalence class in \(H^2(G,U(1))\). According to our paracohomology theory of Section~\ref{subsec:paracohomology} such a representative can be recast as a pair \((\alpha,\beta)\), which in the case where \(G\cong G_b\times \bbZ_N\) can be taken as a representative of an equivalence class in the set product \(H^2\left(G_b,U(1)\right)\times H^1\left(G_b,\bbZ_N\right)\). The invariant \(\alpha\) is a 2-cocycle for the bosonic subgroup \(G_b\), which is simply the restriction of \(\omega\) that captures the projectivity of the restricted projective representation maps \(V(g_b)\) for \(g_b\in G_b\). On the other hand, recall that the invariant \(\beta\) is the restriction of the \(\nu\) invariant defined in Eq.~\eqref{eq:nu_g}, which measures the commutation between \(Z\) and \(V(g)\). Therefore \(\beta:G_b\to\bbZ_N\) is a homomorphism which measures the degree \(|V(g_b)|\) of each transformation \(V(g_b)\) as a linear map on the graded vector space \(W\), i.e.
\begin{equation}
    ZV(g_b)Z^{-1}=\zeta_N^{\beta(g_b)}V(g_b)\quad\text{for all}\quad g_b\in G_b\;.
\end{equation}

We ultimately see that when a \(G\)-equivariant structure is imposed, the classification of even type algebras with \(\tau=0\in \bbZ_2^\ell=\grBr\) is enhanced to also include paracohomological invariants. In other words, Morita equivalence classes of such algebras are represented by the tuple \((\alpha,\beta,0)\) in the set \(H^2(G_b,U(1))\times H^1(G_b,\bbZ_N)\times \grBr\).

\subsubsection{Equivariance for non-trivial type algebras}\label{sc:EquivarianceNontrivial}

Consider now the case when \(\cA\) is a \(\bbZ_N\)-GCSA of non-trivial type. From the structure theorem (Theorem~\ref{thm:structure_theorem_GCSA}) and Theorem~\ref{thm:GCSA_implies_unitary_divisor}, we know that \(\cA\) is \(n\)-periodic\footnote{Recall Definition~\ref{defn:n_periodic_algebra}.} for some unitary divisor \(n>1\), and takes the general form \(\cA=\cA_{(k)}\grotimes \Cl{n}\cong \cA_{(k)}\otimes \Cl{n}\), where \(\cA_{(k)}\) is an even type \(\bbZ_k\)-graded central simple algebra for \(k=N/n\) and \(\Cl{n}\cong\bbC[\xi_n]\) is a generalised \(\bbZ_N\)-graded Clifford algebra generated by \(\xi_n\) of degree \(k\). Furthermore, \(\cA_{(k)}\) is central simple as an ungraded algebra and can consequently be taken as an endomorphism algebra \(\Endo{(W)}\) for an effectively \(\bbZ_k\)-graded vector space \(W\), which is \(\bbZ_N\)-graded with degrees concentrated in multiples of \(n\).

Suppose \(\cA\) furthermore has the structure of a \(G\)-equivariant \(\bbZ_N\)-GCSA. Firstly, we consider the automorphism~\eqref{eq:algebra_natural_parity_action} which implements the grading on \(\cA\) in view of Lemma~\ref{lemma:graded_skolem_noether_theorem}. Consider a general element \(M\otimes\xi_n^{s}\in \cA\) with \(|M|=rn\), where \(r=0,1,\dots,k-1\) and \(s=0,1,\dots,n-1\). Then with \(\varphi_z\) representing the grading automorphism, we find
\begin{equation}
    \varphi_z(M\otimes\xi_n^{s})=\zeta_N^{rn+sk} M\otimes\xi_n^{s}=\zeta_k^{r}M\otimes\zeta_n^{s}\xi_n^{s}\;.
\end{equation}
Since \(n\) is unitary and hence coprime with \(k\) by hypothesis, we see that the natural action of \(\bbZ_N\subseteq G\) decomposes into an action of \(\mathbb{Z}_n\) and \(\mathbb{Z}_k\) separately on each respective factor \(\Cl{n}\) and \(\cA_{(k)}=\Endo{(W)}\), with each group acting trivially on the alternate factor. This reflects the fact that we have the decomposition \(\bbZ_N\cong \bbZ_n \times \bbZ_k\). In particular, applying the previous results of Section~\ref{sec:even_algebra_equivariance} to the even algebra \(\cA_{(k)}\) means we can explicitly encode the action of \(\bbZ_k\) as conjugation by a corresponding Skolem-Noether element \(Z_k\).\

Indeed, for a given \(n\) (hence also \(k\)), we can invoke B\'{e}zout's identity to write \(an+bk=1\mod{N}\). We then regard \(\bbZ_k\) as a subgroup of \(\bbZ_N\) consisting of multiples of \(an\in\bbZ_N\). The action of this central \(\bbZ_k\) subgroup on \(W\) endows it with a \(\bbZ_N\) grading concentrated in degrees \(d an\) for \(d=0,1,\dots,k-1\), which can be interpreted as a \(\bbZ_k\) grading. In addition to \(\bbZ_k\), elements \(g_b\in G_b\) act on \(\cA_{(k)}\) as conjugation by \(V(g_b)\). In combination with the trivial action by \(\bbZ_n\), this specifies the action of \(G\) as a whole on \(\cA_{(k)}\).

For the factor \(\Cl{n}\), we again invoke Lemma~\ref{lemma:graded_skolem_noether_theorem}. In this case we can in general write
\begin{equation}
    \varphi_g\left(\xi_n\right)= \zeta_N^{kr(g)} \xi_n\;,
\end{equation}
where \(g\in G\) is any element, though we note that \(\bbZ_k\subseteq\bbZ_N\) acts trivially. As \(\varphi\) is a homomorphism from \(G\) to \(\mathrm{Aut}_\mathrm{gr}(\Cl{n})\), \(r\) can be regarded as a homomorphism \(G\to\bbZ_n\) for which \(r(z)=r(z^{bk})=bk\) due to the action of the grading on \(\xi_n\). We note that \(bk\equiv 1\mod{n}\) due to B\'{e}zout's identity \(an+bk=1\), so as a \(\bbZ_n\)-valued homomorphism we in fact have \(r(z^{bk})=1\). Recall that \(G\) is, in general, a potentially non-trivial central extension of \(G_b\) by \(\bbZ_N\) fitting into the exact sequence \eqref{eq:parafermion_extension}. Write \(\beta=s^*r=r\circ s:G_b\to\bbZ_n\) where \(s:G_b\to G\) is the fixed section function. Recall that \(s\) is not generally a homomorphism, with its failure in this regard encoded by Eq.~\eqref{eq:section_failure}. Consider then \(g,h\in G_b\), which act in succession on \(\xi_n\) as
\begin{equation}\label{eq:phi_sg_phi_sh}
    \begin{split}
        \varphi_{s(g)}\circ\varphi_{s(h)}(\xi_n)
        &= \varphi_{s(g)}(\zeta_n^{\beta(h)}\xi_n)\\
        &=\zeta_n^{\beta(g)+\beta(h)}\xi_n\;.
    \end{split}
\end{equation}
On the other hand, using the homomorphism property \(\varphi_{s(g)}\circ\varphi_{s(h)}=\varphi_{s(g)s(h)}\) results in
\begin{equation}\label{eq:phi_z_psi_sgh}
    \begin{split}
        \varphi_{z^{\psi(g,h)}}\circ\varphi_{s(gh)}(\xi_n)
        &= \varphi_{z^{\psi(g,h)}}(\zeta_n^{\beta(gh)}\xi_n)\\
        &= \zeta_n^{\psi(g,h)+\beta(gh)}\xi_n\;.
    \end{split}
\end{equation}
Identifying Eqs.~\eqref{eq:phi_sg_phi_sh} and~\eqref{eq:phi_z_psi_sgh} realises \(\psi(g,h)\) as a coboundary, but \emph{only modulo} \(n\). This means that we can in particular alter our choice of section by \(s'(g)=z^{-\beta(g)}s(g)\) to consider the representative 2-cocycle \(\psi'=\psi-\delta\beta\) of the extension to take values in multiples of \(n\) in \(\bbZ_N\).

What does this mean concretely? It means we have a choice of section which allows us to realise the group \(G\) as \(G'\times\bbZ_n\) where \(G'=G/\bbZ_n\). In other words, the extension Eq.~\eqref{eq:parafermion_extension} may not split, though the group partially splits. In the case \(n=N\) this means that in order to realise topological phases of \(\bbZ_N\) parafermions which are symmetric under a global symmetry \(G\), we must have the extension Eq.~\eqref{eq:parafermion_extension} split and consequently \(G\cong G_b\times\bbZ_N\). Since it is these parafermionic phases that we are interested in, for the remainder of the paper we will assume this to be the case. Specialising back to the situation at hand with general \(n\), we note that in view of \(\bbZ_N\cong\bbZ_k\times\bbZ_n\) (recall, \(n\) and \(k\) are coprime by hypothesis) we can take the parafermionic group to be \(G=G_b\times\bbZ_N\cong G_b\times\bbZ_k\times\bbZ_n\).

Let us now discuss the action of $G_b\times\bbZ_k$ more explicitly. We write \(Q_k\coloneqq V\left(z^{an}\right)\) for the generator of $\bbZ_k$. In a basis ordered with respect to the grading we can represent \(Q_k\) as a block diagonal matrix \(Q_k=\mathrm{diag}{\bigl(I,\zeta_N^{an}I,\dots,\zeta_N^{(k-1)an}I\bigr)}\), so that for any homogeneous element \(M\in\Endo{(W)}\) we have
\begin{equation}\label{eq:Z_k_endomorphism_algebra_action}
    Q_k M Q_k^{-1} = \zeta_N^{an|M|}M\;.
\end{equation}
The action of \(g\in G_b\) on the algebra \(\Endo{(W)}\) is, by construction, conjugation  by \(V(g)\), which together with Eq.~\eqref{eq:Z_k_endomorphism_algebra_action} and the definition of \(Q_k\) gives the action of \(G_b\times\bbZ_k\). The general form of the \(G\)-action on the whole algebra \(\cA\) is then determined by
\begin{equation}\label{eq:equi_odd_algebra_action}
    \begin{split}
        \varphi_g(M\otimes \xi_n) &= \zeta_N^{k\beta\left(g\right)} V(g) M V(g)^{-1}\otimes \xi_n\;,\quad g\in G_b\times\bbZ_k\;,\\
        \varphi_{z^{bk}}(M\otimes \xi_n) &= \zeta_n M\otimes \xi_n\;,
    \end{split}
\end{equation}
where we note that \(\zeta_N^k=\zeta_{n}\) is a primitive \(n\)-th root of unity. The term \(\beta\) in Eq.~\eqref{eq:equi_odd_algebra_action} effectively defines a \(\bbZ_n\)-valued homomorphism on \(G_b\).\footnote{\emph{A priori} \(\beta\) as it appears in Eq.~\eqref{eq:equi_odd_algebra_action} is a homomorphism from \(G_b\times\bbZ_k\), but since \(k\) is coprime to \(n\) it is necessarily trivial on the \(\bbZ_k\) subgroup, so restricting the domain to \(G_b\) loses no information.} To make this clear in the notation, we write it as \(\beta\equiv\beta_n\). We will see imminently that both choices of notation are actually equivalent when we assemble all of the invariants together in a certain fashion.

Restricting to the even-type \(\bbZ_k\)-graded component \(\Endo{(W)}\) of \(\cA\) reduces to the even case covered in the previous Section~\ref{sec:even_algebra_equivariance}, though now the group equivariance is with respect to \(G_b\times\bbZ_k\subseteq G\). Therefore, alongside the \(\beta_n\) invariant appearing in the action on the generalised Clifford algebra component, the component \(\Endo{(W)}\) in the algebra \(\cA\) comes with the 2-cocycle datum \(\omega\) representing an equivalence class in \(H^2\left(G_b\times\bbZ_k,U(1)\right)\). We can apply the paracohomology techniques of Section~\ref{subsec:paracohomology} to decompose $\omega$ into a pair \(\left(\alpha,\beta_k\right)\in Z^2\left(G_b,U(1)\right)\times Z^1\left(G_b,\bbZ_k\right)\), since \(\bbZ_k\) is the central subgroup of \(G_b\times\bbZ_k\). The grading on \(\Endo{(W)}\) induced by that of \(W\) is precisely captured by the datum \(\beta_k\). We thus seemingly have two \(\beta\) parameters. It is useful to distinguish them, since they represent conceptually different aspects of the symmetry action: \(\beta_k\) is the \(\bbZ_k\)-degree of projective representation maps which act on a trivial type algebra, whereas \(\beta_n\) in Eq.~\eqref{eq:equi_odd_algebra_action} does not have such an interpretation as a degree. Indeed, the symmetry action on \(\Cl{n}\) is not generally given by conjugation by some homogeneous element, since the usual Skolem-Noether theorem does not apply in this case, instead being replaced with Lemma~\ref{lemma:graded_skolem_noether_theorem}. One may regard \(\Cl{n}\) as (isomorphic to) a subalgebra of a full matrix algebra (see Section~\ref{subsubsec:non_trivial_algebras_as_subalgebras}), so that it makes sense to think of the action as conjugation by a projective representation matrix. But even in this situation such a matrix has an ill-defined parity, since one can freely multiply it by any power of the degree \(k\) central element \(\xi_n\). 

Despite these structural differences we can assemble \(\beta_n\) and \(\beta_k\) together into a single invariant. This is partially informed by foresight, since we will show in Section~\ref{sec:stacking} that the different invariants for algebras of different type mix together and are effectively treated on the same footing in the stacking law of topological phases. To this end, and in view of B\'{e}zout's identity, we write
\begin{equation}\label{eq:beta_bezout_decomp}
    \beta = an\beta_k + bk\beta_n\;.
\end{equation}
This realises the two invariants from each part of the algebra \(\cA\) as a single invariant satisfying \(\beta_n=\beta \mod{n}\) and \(\beta_k=\beta\mod{k}\). Furthermore, it is clear from Eq.~\eqref{eq:beta_bezout_decomp} that \(k\beta=k\beta_n\mod{N}\), meaning that Eq.~\eqref{eq:equi_odd_algebra_action} can indeed equally be written with \(\beta\) or \(\beta_n\) in the exponent. The construction in Eq.~\eqref{eq:beta_bezout_decomp} makes \(\beta\) into a \(\bbZ_N\)-valued group homomorphism, which we regard as a representative of an element in \(H^1(G_b,\bbZ_N)\). 

All of this is simply to say that for all different types of algebras, we can always collate the data of the \(G\)-equivariant structure into a pair \((\alpha,\beta)\) which is analogous to the particular case of the cohomology pairs appearing in even type (\(\tau=0\)) algebras. Ultimately, the Morita equivalence classes of \(G\)-equivariant \(\bbZ_N\)-GCSAs for a split parafermionic symmetry group \(G\cong G_b\times\bbZ_N\) are characterised by the representative tuple
\begin{equation}
    ([\alpha],[\beta],\tau)\in H^2(G_b,U(1))\times H^1(G_b,\bbZ_N)\times \grBr,
\end{equation}
where \(\tau\) is the element of the Brauer group \(\grBr=\bbZ_2^\ell\) satisfying Eq.~\eqref{eq:unitary_divisor_decomp}. At present we again stress that this is a \emph{set}, and the group structure is to be determined in Section~\ref{sec:stacking} where we derive the stacking rules.

\subsubsection{Alternative description for non-trivial type algebras}\label{subsubsec:non_trivial_algebras_as_subalgebras}

As alluded to in Section~\ref{sc:EquivarianceNontrivial}, it can be natural to think of non-trivial type algebras as subalgebras within a larger full endomorphism algebra, including specifically in the context of parafermionic MPS. As a concrete example, consider the following matrices in \(M_{n}(\bbC)\cong\Endo{\left(\bbC^n\right)}\):
\begin{equation}
    \Sigma_n=\begin{pmatrix}
        0&0&\cdots&0&1\\
        1&0&\cdots&0&0\\
        0&1&\cdots &\vdots&\vdots\\
        \vdots&\vdots&\ddots&\vdots&\vdots\\
        0&0&\cdots &1&0
    \end{pmatrix},\quad Z_n=\begin{pmatrix}
        1\\
        &\zeta_n\\
        &&\zeta_n^2\\
        &&&\ddots\\
        &&&&\zeta_n^{n-1}
    \end{pmatrix}.
\end{equation}
These are the \(n\times n\) shift and clock matrices, as introduced in Section~\ref{sc:Basics}. We write them differently here to distinguish their role. They generate the (even type \(\bbZ_n\)-graded) algebra \(M_{n}(\bbC)\) of \(n\times n\) matrices, and they satisfy the algebraic relations
\begin{equation}
    \Sigma_n^n=I_{n},\quad Z_n^n=I_{n},\quad Z_n\Sigma_n=\zeta_n\Sigma_n Z_n\;.
\end{equation}
Note that here by \(\bbC^n\) we really mean the \(\bbZ_N\)-graded vector space \(\bbC^{1|0|\cdots|0|1|0|\cdots}\), where the \(1\)s are in positions which are multiples of \(k=N/n\). The last relation is therefore precisely the statement that the grading is implemented by the action of the Skolem-Noether element \(Z_n\). In particular, the matrix \(\Sigma_n\) regarded as a linear map on \(\bbC^n\) has degree \(k\) with respect to \(\bbZ_N\), noting that \(\zeta_n=\zeta_N^k\). If we denote by \(\bbC\left[\Sigma_n\right]\) the subalgebra of \(M_{n}(\bbC)\) generated by \(\Sigma_n\), we can see rather trivially by the above relations that \(\Cl{n}\cong \bbC[\Sigma_n]\) as \(\mathbb{Z}_N\)-graded algebras. 

If \(\Cl{n}\) furthermore has the structure of a \(G\)-equivariant algebra, then by Section~\ref{sc:EquivarianceNontrivial} there is a \(\beta_n\in H^1(G_b,\bbZ_n)\) characterising this group action. If we regard the \(G\)-equivariant algebra consisting of the pair \((\Cl{n},\beta_n)\) as isomorphic to the matrix subalgebra \(\Cspan{\Sigma_n}\) \emph{as \(G\)-equivariant algebras}, then \(\Cspan{\Sigma_n}\) must also carry a group action specified by \(\beta_n\), which we can realise explicitly as
\begin{equation}\label{eq:G_action_conjugation_by_Z}
    g\vartriangleright \Sigma_n = Z_n^{\beta_n(g)}\Sigma_n Z_n^{-\beta_n(g)} = \zeta_n^{\beta_n(g)} \Sigma_n.
\end{equation}
This is simply to say that, while the generalised Skolem-Noether Theorem (Lemma~\ref{lemma:graded_skolem_noether_theorem}) states that a group action on the central generator of a non-trivial type algebra is not given by an inner automorphism, we can effectively ``extend'' the algebra such that the group action is an inner automorphism with respect to the larger algebra (cf.\ statements made in Ref.~\cite{Fidkowski:2011PhRvB..83g5103F} in the \(N=2\) case). The utility of this characterisation is that it affords an explicit, unified construction of projective representation matrices for \(G\)-equivariant GCSAs of both trivial type and non-trivial type. This is at once a natural and useful perspective in view of the representation of ground states for parafermionic topological phases as pMPS.

Recall that according to the structure theorem (Theorem~\ref{thm:structure_theorem_GCSA}), any $\bbZ_N$-GCSA of non-trivial type is \(n\)-periodic for some unitary divisor \(n\), and takes the form \(\cA=\Endo{(W)}\otimes\Cl{n}\) where \(W\) is a \(\bbZ_k\)-graded vector space, say of dimension \(D\). Thus we can in turn think of \(n\)-periodic \(\mathbb{Z}_N\)-GCSAs as matrix (sub)algebras of the form \(\cA\cong \cM_D\otimes\bbC\left[\Sigma_n\right]\), where \(\cM_D\) is the \(\bbZ_k\)-graded algebra of \(D\times D\) matrices.\footnote{If we are to be pedantic, \(\cM_D\) here is somewhat defective notation since the \(\bbZ_k\)-graded vector space \(W\cong\bbC^D\) is not just a vector space -- it has a particular decomposition. This can be resolved if we consider \(D\) not just as a non-negative integer, but really as a tuple \(D=(D_0,D_1,\dots,D_{N-1})\). To keep the notation less cluttered we elide this and always take a certain grading for granted when we write \(D\).} If \(\cA\) furthermore has the structure of a \(G\)-equivariant GCSA, there is a projective representation \(\widetilde{V}:G\to \cM_D\cong \Endo{(W)}\) with associated paracohomology class representatives \((\alpha,\beta_k)\) realising the \(G\)-action on \(\cM_D\). The action on the full algebra \(\cA\) is implemented as conjugation by\footnote{Note that this is so because \(\gcd{(n,k)}=1\) implies no non-trivial root of unity cross terms coming from the graded tensor product.}
\begin{equation}\label{eq:group_action_odd_matrix_subalg}
    V(g)= \widetilde{V}(g)\otimes Z_n^{\beta(g)}\;,
\end{equation}
where \(\beta_n\equiv\beta\) mod \(n\) characterises the action as in Eq.~\eqref{eq:G_action_conjugation_by_Z}. As mentioned in Section~\ref{sc:EquivarianceNontrivial}, it is important to note that the above expression as it stands is not unique; there is freedom to multiply \(V(g)\) by any power of \(1\otimes\Sigma_n\), the central generator of \(\cA\), which yields a new projective representation matrix that satisfies the same defining relation but has a different parity with respect to \(\bbZ_n\subseteq \bbZ_N\). Thus the \(\bbZ_n\) parity of \(V(g)\) is ill-defined, and only the \(\bbZ_k\) parity as captured by \(\beta_k(g)\) coming from the \(\widetilde{V}(g)\) component is material. On the face of it, this freedom seems to have problematic implications for the representative 2-cocycle \(\alpha\) characterising the projective representation \(V\), since multiplying on the left by \(1\otimes\Sigma_n^{\epsilon(g)}\) for some homomorphism \(\epsilon:G\to\bbZ_n\) changes \(\alpha\) by a term \(\frac{1}{n}\beta_n\cup \epsilon\). However, this can be resolved by imposing that the matrix \(V(g)\) implementing the projective group action always takes the form of Eq.~\eqref{eq:group_action_odd_matrix_subalg} and has degree zero with respect to \(\bbZ_n\subseteq\bbZ_N\). This means the present characterisation matches the known results we have already established in Section~\ref{sc:EquivarianceNontrivial} through the graded Skolem-Noether Theorem of Lemma~\ref{lemma:graded_skolem_noether_theorem}.

\section{Stacking of parafermion phases and equivariant graded Brauer groups}\label{sec:stacking}

\begin{figure}
    \centering
    \begin{subfigure}[b]{0.45\linewidth}
        \centering
        \begin{tikzpicture}[thick]
            \def\semimajA{0.4}
            \def\semiminB{0.3}
            \pgfmathsetmacro{\foci}{sqrt((\semimajA)^2-(\semiminB)^2)}
            \foreach \j in {0,2,4} {
                \node[ellipse, draw=black, fill=pastel_peach!90, minimum width=\semimajA*2 cm, minimum height=\semiminB*2 cm] (\j) at (\j,0) {};
                \node[circle, fill=black, minimum size=0.15cm, inner sep=0pt] (mode \j L) at (\j-\foci,0) {};
                \node[circle, fill=black, minimum size=0.15cm, inner sep=0pt] (mode \j R) at (\j+\foci,0) {};
            }
            \foreach \j in {1,3,5} {
                \node[ellipse, draw=black, fill=pastel_green!90, minimum width=\semimajA*2 cm, minimum height=\semiminB*2 cm] (\j) at (\j,-1) {};
                \node[circle, fill=black, minimum size=0.15cm, inner sep=0pt] (mode \j L) at (\j-\foci,-1) {};
                \node[circle, fill=black, minimum size=0.15cm, inner sep=0pt] (mode \j R) at (\j+\foci,-1) {};
            }
        \end{tikzpicture}
        \caption{Two separate chains}
        \label{subgif:two_parallel_chains}
    \end{subfigure}
    \hfill
    \begin{subfigure}[b]{0.45\linewidth}
        \centering
        \begin{tikzpicture}[thick]
            \def\semimajA{0.4}
            \def\semiminB{0.3}
            \pgfmathsetmacro{\foci}{sqrt((\semimajA)^2-(\semiminB)^2)}
            \foreach \j in {0,2,4} {
                \node[ellipse, draw=black, fill=pastel_peach!90, minimum width=\semimajA*2 cm, minimum height=\semiminB*2 cm] (\j) at (\j,0) {};
                \node[circle, draw=black, fill=black, minimum size=0.15cm, inner sep=0pt] (mode \j L) at (\j-\foci,0) {};
                \node[circle, draw=black, fill=black, minimum size=0.15cm, inner sep=0pt] (mode \j R) at (\j+\foci,0) {};
            }
            \foreach \j in {1,3,5} {
                \node[ellipse, draw=black, fill=pastel_green!90, minimum width=\semimajA*2 cm, minimum height=\semiminB*2 cm] (\j) at (\j,0) {};
                \node[circle, draw=black, fill=black, minimum size=0.15cm, inner sep=0pt] (mode \j L) at (\j-\foci,0) {};
                \node[circle, draw=black, fill=black, minimum size=0.15cm, inner sep=0pt] (mode \j R) at (\j+\foci,0) {};
            }
        \end{tikzpicture}
        \caption{Stacked chain}
        \label{subfig:stacked_chain}
    \end{subfigure}
    \caption{Schematic depiction of two chains being stacked. Note the order is important.}
    \label{fig:stacking_of_chains}
\end{figure}
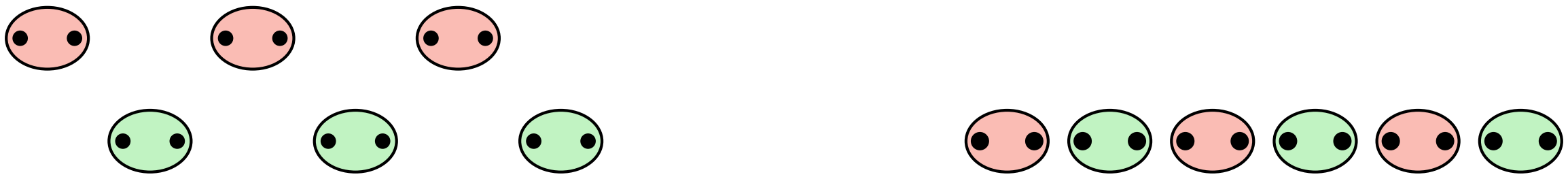

In the final part of this paper we determine how the topological invariants of parafermionic systems behave under the operation of \textit{stacking} one system on top of another. In the present context of lattice models the stack of two systems is the system defined on the tensor product Hilbert space with no additional interactions, where the time-evolution is given by \(U_{12}=U_1\otimes U_2\) and accordingly the Hamiltonian is \(H_{12}=H_1\otimes I_2+I_1\otimes H_2\) \cite{Turzillo:2024JHEP...10..034T}. In field theoretic language this is typically cast in the form of taking the product of partition functions. Even in the absence of explicit interactions between two parafermion chains this procedure is slightly subtle, as the commutation relations~\eqref{eq:ParafermionAlgebra} of parafermionic modes have an explicit site ordering dependence, and this ordering needs to be redefined if two linear chains are stacked. We will follow a concrete proposal for the stacking of parafermionic phases that was investigated in Ref.~\cite{2013PhRvB..88h5115M} and is summarised in Figure~\ref{fig:stacking_of_chains}. In this section we will show that, in our formalism, this procedure translates into the computation of the graded Brauer group associated with the graded tensor product of equivariant \(\bbZ_N\)-graded central simple algebras. It will be seen that this prescription naturally gives rise to non-abelian stacking groups, significantly extending an earlier observation by Ref.~\cite{2013PhRvB..88h5115M}.

\subsection{Preliminary remarks}

Without any additional symmetry except for intrinsic parafermion parity \(\bbZ_N\), we have shown in Section~\ref{sc:GCSATypes} that the stacking law is given by addition of type invariants \(\tau\) in the graded Brauer group \(\grBr=\bbZ_2^\ell\) in the general case where \(N\) has $\ell$ unique prime factors.
When \(N=p\) is a prime number, the classification of \(\bbZ_N\)-graded central simple algebras is particularly simple: over the complex numbers \(\bbC\) there are only two Morita equivalence classes of such algebras which are classified by a \(\bbZ_2\)-valued invariant \(\tau\). They respectively correspond to the topologically trivial and non-trivial \(\bbZ_p\) parafermionic phases first described in \cite{2013PhRvB..88h5115M,Bondesan:2013JSMTE..10..024B} based on the observations of \cite{Fendley_2012}. Despite the similarity to the Majorana case \cite{Kitaev_2001,Fidkowski:2011PhRvB..83g5103F}, we shall however see that the inclusion of extra internal symmetries leads to invariants that behave differently even in the \(N=p\) case when \(p>2\). In particular, we show that the stacking law of the invariants is in general non-abelian, which was something that was already argued for the special case of \(G=\bbZ_p\times\bbZ_p\) in Ref.~\cite{2013PhRvB..88h5115M} from a more physical perspective.

In Section~\ref{sec:symmetries_of_parafermions} we established the invariants that describe \(G\)-equivariant GCSAs. We shall denote the group of parafermionic SPT phases\footnote{This means SPT in the strict sense, so it does not include the intrinsically parafermionic SRE phases such as those represented by topologically non-trivial parafermion chains that host parafermionic edge modes.} protected by the parafermionic symmetry group \(G\cong G_b\times\bbZ_N\) as \(\mathcal{S}_{\bbZ_N}(G)\), where the group operation is the operation of stacking phases. It is in general given by a group extension
\begin{equation}\label{eq:parafermionic_SPT_group_extension}
    1\xrightarrow{\quad} H^2(G_b,U(1))\xrightarrow{\quad} \mathcal{S}_{\bbZ_N}(G)\xrightarrow{\quad} H^1(G_b,\bbZ_N) \xrightarrow{\quad} 1\;,
\end{equation}
corresponding to the paracohomology pairs \([\alpha,\beta]\) in Eq.~\eqref{eq:paracohomology_equiv_class_pairs} of Section~\ref{subsec:paracohomology}.

The set of all invertible parafermionic phases appends to the set of pairs \([\alpha,\beta]\) the additional invariant \(\tau\in\grBr\), representing non-trivial type algebras. In physical terms this symbolises the presence of parafermionic edge modes of a particular type in a topologically non-trivial parafermion chain. The group \(\Omega_{\bbZ_N}(G)\) of all invertible parafermionic phases with symmetry \(G\) can be obtained by computing the \(G\)-equivariant graded Brauer group, and it is in turn an extension of the form
\begin{equation}\label{eq:SPT_Brauer_group_extension}
    1\xrightarrow{\quad} \mathcal{S}_{\bbZ_N}(G) \xrightarrow{\quad} \Omega_{\bbZ_N}(G) \xrightarrow{\quad} \grBr\xrightarrow{\quad} 1\;.
\end{equation}
The cardinality of \(\Omega_{\bbZ_N}(G)\) is strictly larger than that of \(\mathcal{S}_{\bbZ_N}(G)\) due to the existence of intrinsic parafermionic topological order as described by the generalised Clifford algebras of parafermion modes contained within \(\grBr\).\footnote{At least when the group \(G\) splits, which is the case under consideration. Recall that it is necessary for \(G\) to split in order to consider parafermionic topological order in the first place.}

There are different ways we can go about revealing the stacking structure of parafermionic algebras when additional symmetries are incorporated. We can for instance define graded algebra isomorphisms between tensor products of graded algebras and a graded algebra of some standard form, and then try to redefine the projective action of \(G\) so that it takes the standard form. This is analogous to the procedure done in \cite{Kapustin:2018PhRvB..98l5101K} for the fermionic case. We will not take this route in the main text since it is less amenable to the general case, but for reference we present this approach in Appendix~\ref{sec:stacking_by_isomorphisms} for the special case \(N=p\).

In this section we instead adopt a different approach. We take two given \emph{equivariant} graded central simple algebras (EGCSAs) \(\cA_1\) and \(\cA_2\), and consider their graded tensor product \(\cA_1\grotimes \cA_2\). We then utilise the generalisation of the Skolem-Noether Theorem established in Lemma~\ref{lemma:graded_skolem_noether_theorem} in order to explicitly construct the projective representation map \(V_{12}(g)\) implementing the action of group element \(g\) as an inner automorphism on (the even part of) \(\cA_1\grotimes \cA_2\). We also provide a construction for when a non-trivial type algebra is formulated as a subalgebra of a larger (even type) full endomorphism algebra, for which we can realise the generator of the non-trivial periodic centre as a shift matrix and its \(G\)-action as conjugation by a clock matrix. This has the benefit of being directly applicable to ground states of topological phases described by parafermionic MPS, where the local MPS tensors are matrices which generate an EGCSA corresponding to the phase of the system.

\subsection{Even-even stacking}\label{subsubsec:even_even_stacking}

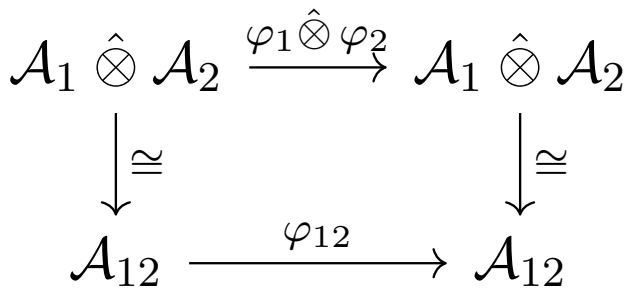
\begin{figure}
\[
\begin{tikzcd}
\cA_1\grotimes \cA_2 \arrow[r, "\varphi_1\grotimes\,\varphi_2"] \arrow[d, "\cong"] & \cA_1\grotimes \cA_2 \arrow[d, "\cong"] \\
 \cA_{12} \arrow[r, "\varphi_{12}"] & \cA_{12}
\end{tikzcd}
\]
  \caption{\label{fig:Lifting}Lifting of group actions from $\cA_1$ and $\cA_2$ to the graded tensor product $\cA_1\grotimes \cA_2$. The vertical arrows refer to isomorphisms as graded (\textit{a priori} not necessarily equivariant) algebras. The isomorphisms are as equivariant graded algebras when this diagram commutes.}
\end{figure}

We begin with the relatively simple case of stacking two even type algebras, thus obtaining the product structure for the group \(\mathcal{S}_{\bbZ_N}(G)\) of parafermionic \(G\)-SPT phases outlined in Eq.~\eqref{eq:parafermionic_SPT_group_extension}.

Let \(\cA_1\) and \(\cA_2\) be two equivariant GCSAs of even type, which we can take to be of the form \(\Endo{\left(W_j\right)}\) for \(j=1,2\) by Theorem~\ref{thm:structure_theorem_GCSA}. Denote their respective paracohomology data as \((\alpha_j,\beta_j)\in C^2(G_b,U(1))\times H^1(G_b,\bbZ_N)\). From our derivation of the graded Brauer group \(\grBr\), we know that their graded tensor product is again of even type and can be canonically identified with \(\cA_{12}=\Endo{\left(W_1\grotimes W_2\right)}\) as a \(\bbZ_N\)-graded algebra. Since the \(G\)-action \(\varphi_j\) on each algebra \(\cA_j\) is a graded automorphism, the graded tensor product \(\varphi_1\grotimes\varphi_2\) is again a graded map which defines the equivariant structure on \(\cA_1\grotimes \cA_2\) simply given by acting on each component with the corresponding automorphism. Under the identification \(\cA_1\grotimes \cA_2\cong \cA_{12}\) as graded algebras, for this to be an isomorphism of \emph{equivariant} algebras it is required that the \(G\)-action \(\varphi_{12}\) on \(\cA_{12}\) is
\begin{equation}
    \varphi_{12,g}(M_1\grotimes M_2)=\varphi_{1,g}(M_1)\grotimes\varphi_{2,g}(M_2)\;.
\end{equation}
This is summarised pictorially in Figure~\ref{fig:Lifting}. Once again invoking the graded Skolem-Noether Theorem of Lemma~\ref{lemma:graded_skolem_noether_theorem}, the above can be implemented as conjugation by projective representation maps \(V_{12}(g)\). We claim that this can be achieved by
\begin{equation}\label{eq:even_even_proj_matrix}
    V_{12}(g)=Z_1^{-\beta_2(g)} V_1(g)\grotimes Z_2^{\beta_1(g)} V_2(g)\;,\quad\text{for all } g\in G\;,
\end{equation}
where \(Z_j\coloneqq V_j(z)\) is the Skolem-Noether element (recall Lemma~\ref{lemma:skolem_noether_element}) implementing the grading for each \(\cA_j\), and where \(\beta_j(g)\) is the degree of each \(V_j(g)\) which can be extracted by the action of \(Z_j\) according to
\begin{equation}\label{eq:Z_j_inner_action_V_j}
    Z_j V_j(g)Z^{-1}_j = \zeta_N^{\beta_j(g)} V_j(g)\;,\quad\text{for } j=1,2,\quad \text{for all } g\in G\;.
\end{equation} 
First, we calculate the inverse 
\begin{equation}
    V_{12}(g)^{-1}
 =\zeta_N^{\beta_1(g)\beta_2(g)}\big( V_1(g)^{-1}Z_1^{\beta_2(g)}\grotimes V_2(g)^{-1} Z_2^{-\beta_1(g)} \big)\;,
\end{equation}
where the first factor on the right hand side compensates contributions arising from the graded nature of the tensor product. We then compute the adjoint action
\begin{align}
        V_{12}(g)\left(M_1\grotimes M_2\right)V_{12}(g)^{-1} &= \left(Z_1^{-\beta_2(g)} V_1(g)\grotimes Z_2^{\beta_1(g)} V_2(g)\right)\left(M_1\grotimes M_2\right) V_{12}(g)^{-1}\nonumber\\
        &= \zeta_N^{\beta_2(g)|M_1|}\left(Z_1^{-\beta_2(g)} V_1(g) M_1\grotimes Z_2^{\beta_1(g)} V_2(g) M_2\right) V_{12}(g)^{-1}\nonumber\\
        &= \zeta_N^{\beta_2(g)|M_1|-\beta_1(g)|M_2|}\left(Z_1^{-\beta_2(g)}\varphi_{1,g}\left(M_1\right)Z_1^{\beta_2(g)}\grotimes Z_2^{\beta_1(g)}\varphi_{2,g}\left(M_2\right) Z_2^{-\beta_1(g)}\right)\nonumber\\
    &=\varphi_{1,g}\left(M_1\right)\grotimes\varphi_{2,g}\left(M_2\right)\nonumber\\
    &= \varphi_{12,g}\left(M_1\grotimes M_2\right)\;,
\end{align}
where we have used the fact that each \(\varphi_{j,g}\) is an even (i.e.\ graded linear) map, and so preserves the parity of \(M_j\) by hypothesis, and consequently the action on \(\varphi_{j,g}(M_j)\) by \(Z_j^r\) is multiplication by \(\zeta_N^{r|M_j|}\). Note also that in going from the second to the third line, we obtained a root of unity term with exponent \(-\beta_1(g)|V_2(g)M_2|=-\beta_1(g)\beta_2(g)-\beta_1(g)|M_2|\), the first part of which precisely cancels out the prefactor appearing in \(V_{12}(g)^{-1}\). Thus Eq.~\eqref{eq:even_even_proj_matrix} indeed defines an element with respect to which \(\varphi_{12}\) is an inner automorphism, as desired.

With the projective representation map \(V_{12}(g)\) now explicitly identified, we note that it has \(\bbZ_N\) degree
\begin{equation}
    \beta_{12}(g)=|V_1(g)| + |V_2(g)| = \beta_1(g)+\beta_2(g)\;,
\end{equation}
since each \(Z_j\) has degree zero. Thus the \(\beta\) invariant representing the degree of the projective representation maps for the \(G\)-action on the stacked algebra is \(\beta_{12}=\beta_1+\beta_2\). 

To find a representative 2-cocycle \(\alpha_{12}\) measuring the projective class of this action, we note that using Eq.~\eqref{eq:Z_j_inner_action_V_j} yields
\begin{equation}
    V_1(g)Z_1^{-\beta_2(h)}=\zeta_N^{\beta_1(g)\beta_2(h)} Z_1^{-\beta_2(h)} V_1(g)\;,
\end{equation}
and also
\begin{equation}
    V_2(g) Z_2^{\beta_1(h)} = \zeta_N^{-\beta_2(g)\beta_1(h)} Z_2^{\beta_1(h)} V_2(g)\;.
\end{equation}
We use the abbreviation \(\eta_j(g,h)=\exp{(2\pi i \alpha _j(g,h))}\), where \(\alpha_j\) is a representative 2-cocycle for a projective class in \(H^2(G_b,U(1))\) associated to each projective representation \(V_j(g)\) as in Eq.~\eqref{eq:mult_eta_add_alpha_2_cocycle}. We then compute
\begin{equation}
    \begin{split}
        V_{12}(g)V_{12}(h) &= \big(Z_1^{-\beta_2(g)} V_1(g)\grotimes Z_2^{\beta_1(g)} V_2(g)\big)\big(Z_1^{-\beta_2(h)} V_1(h)\grotimes Z_2^{\beta_1(h)} V_2(h)\big)\\
        &= \zeta_N^{\beta_2(g)\beta_1(h)}\big(Z_1^{-\beta_2(g)} V_1(g)Z_1^{-\beta_2(h)} V_1(h)\big)\grotimes\big(Z_2^{\beta_1(g)} V_2(g)Z_2^{\beta_1(h)} V_2(h)\big) \\
        &=\zeta_N^{\beta_1(g)\beta_2(h)}\big(Z_1^{-\beta_2(gh)}V_1(g)V_1(h)\grotimes Z_2^{\beta_1(gh)} V_2(g)V_2(h)\big)\\
        &= \eta_1(g,h)\eta_2(g,h)\zeta_N^{\beta_1(g)\beta_2(h)} V_{12}(gh)\;.
    \end{split}
\end{equation}
From this we extract
\begin{equation}
    \alpha_{12}(g,h)=\alpha_1(g,h)+\alpha_2(g,h) + \frac{1}{N}\beta_1(g)\beta_2(h)\;.
\end{equation}
Note that \(\frac{1}{N}\cdot\) is the map which embeds the additive group \(\bbZ_N=\left\{0,1,\dots, N-1\right\}\) into the additive group \(\bbR/\bbZ\cong U(1)\). We note that we can take the expression \(\beta_1(g)\beta_2(h)\) as a cochain representing a cup product \((\beta_1\cup\beta_2)(g,h)\) (recall Eq.~\eqref{eq:cup_product}).

For completeness let us also include the third invariant \(\tau\) representing the algebra type. In the case of trivial (even) type algebras, we have defined \(\tau=0\) as a shorthand to mean the element \((0,\dots,0)\in T=\bbZ_2^\ell\). Then all of the invariants for an even type \(G\)-equivariant \(\bbZ_N\)-GCSA are assembled into a tuple for which we have therefore derived the stacking rule in this special case to be
\begin{equation}\label{eq:sec_even_even_final}
    (\alpha_1,\beta_1,0)\stack(\alpha_2,\beta_2,0)=\bigg(\alpha_1+\alpha_2+\frac{1}{N}\beta_1\cup\beta_2, \beta_1 + \beta_2, 0\bigg)\,,
\end{equation}
where we use the symbol \(\stack\) to denote parafermionic stacking, which is the group operation on the group \(\Omega_{\bbZ_N}(G)\) of invertible parafermionic phases.

\subsection{Even-odd stacking}\label{sec:even_odd_stacking}

Instead of jumping directly into the most general case, it is more instructive to first take some care to establish the rule for stacking an even type algebra with a fully odd type (\(n=N,k=1\)) algebra. To that end, let \(\cA_1=\Endo{(W_1)}\) be an even type algebra with invariant \(\left(\alpha_1,\beta_1,0,\dots,0\right)\), and let \(\cA_2=\Endo{\left(W_2\right)}\otimes Cl_N\) be an odd type non-trivial algebra, with invariants \(\left(\alpha_2,\beta_2,1,\dots,1\right)\), and central generator \(\xi\) of degree \(1\). Here \(W_2\) is an ordinary vector space carrying no distinguished grading, but it does possess a potentially non-trivial projective representation \(V_2:G_b\to GL(W_2)\) of the bosonic subgroup. 

We know from the structure theorem (Theorem~\ref{thm:structure_theorem_GCSA}) that the resulting algebra \(\cA_1\grotimes \cA_2\) will be of fully odd type \(\tau_{12}=(1,\dots,1)\), hence isomorphic as a graded algebra to \((\cA_1\grotimes \cA_2)_0\otimes \cZ(\cA_1\grotimes \cA_2)\) where \((\cA_1\grotimes \cA_2)_0\) is an ungraded matrix algebra and \(\cZ(\cA_1\grotimes \cA_2)\) denotes the centre. Lemma~\ref{lemma:graded_skolem_noether_theorem} dictates that a graded automorphism implementing a symmetry action is in general given by an inner automorphism with respect to a homogeneous element \(V_{12}\in(\cA_1\grotimes \cA_2)_0\), followed by a root of unity acting on the non-zero degree elements in the centre \(\cZ(\cA_1\grotimes \cA_2)\). We can thus find a candidate element \(V_{12}(g)\) by ascertaining its conjugation action on \((\cA_1\grotimes \cA_2)_0\). We claim that for each \(g\in G\) this can be implemented by the projective representation map
\begin{equation}
    V_{12}(g)= Z_1^{-\beta_2(g)}V_1(g)\grotimes V_2(g) \otimes \xi^{-\beta_1(g)}\;.
\end{equation}
First we note that
\begin{equation}
    V_{12}(g)^{-1}=c_{g}V_1(g)^{-1}Z_1^{\beta_2(g)} \grotimes V_2(g)^{-1}\otimes \xi^{\beta_1(g)}\;,
\end{equation}
where the prefactor is \(c_g=\zeta_N^{-\beta_1(g)\beta_1(g)}\). Now, degree zero elements in \(\cA_1\grotimes \cA_2\) are of the form \(M_{1,-r}\grotimes M_2\otimes \xi^r\) for \(r\in\bbZ_N\), where \(M_{1,-r}\in (\cA_1)_{-r}\) has grade \(-r\) and \(M_2\in \Endo{(W_2)}\) can be any map, since \(W_2\) is trivially graded. We compute
\begin{align}
    V_{12}(g)\big(M_{1,-r}\grotimes M_2\otimes \xi^r\big)V_{12}(g)^{-1}
    &= \zeta_N^{r\beta_1(g)}\big(Z_1^{-\beta_2(g)}V_1(g)M_{1,-r}\grotimes V_2(g)M_2\otimes\xi^{r-\beta_1(g)}\big)V_{12}(g)^{-1}\nonumber\\
    &=\big(\varphi_{1,z}^{-\beta_2(g)}(\varphi_{1,g}(M_{1,-r}))\grotimes\varphi_{2,g}(M_2)\otimes\xi^r\big)\nonumber\\
    &=\zeta_N^{r\beta_2(g)}\big(\varphi_{1,g}(M_{1,-r})\grotimes\varphi_{2,g}(M_2)\otimes\xi^r\big)\;,
\end{align}
which is precisely the group action \(\varphi_{1,g}\grotimes\varphi_{2,g}\) on \(\cA_1\grotimes \cA_2\). Note that in the above we have suppressed some explicit computations for the sake of space. In particular, in going from the first line to the second line we obtain a \(\zeta_N^{-\beta_1(g)\left(r-\beta_1(g)\right)}\) term from the graded tensor product, which cancels out the \(\zeta_N^{r\beta_1(g)}\) term as well as the \(c_g\) prefactor. The last line follows from the fact that conjugation by \(V_1(g)\) is grade-preserving, so acting with (a power of) \(\varphi_{1,z}\) just yields the degree of \(M_{1,-r}\).

Now that we have constructed an inner automorphism with respect to a projective representation map \(V_{12}(g)\), we can find the corresponding \(\alpha_{12}\) and \(\beta_{12}\) invariants for the stacked algebra. Since this algebra is of non-trivial type, the latter invariant is found by examining the group action on its degree \(1\) central generator. It is straightforward to see that this generator is \(Z_1^{-1}\grotimes I\otimes \xi\): for any \(M_1\grotimes M_2\otimes\xi^r \in \cA_1\grotimes \cA_2\) we have
\begin{equation}
    \begin{split}
        (M_1\grotimes M_2\otimes\xi^r)(Z_1^{-1}\grotimes I\otimes \xi) &= M_1 Z_1^{-1} \grotimes M_2 \otimes \xi^{r+1} \\
        &= \zeta_N^{|M_1|} Z_1^{-1}M_1 \grotimes M_2 \otimes \xi^{r+1} \\
        &= \zeta_N^{|M_1|-|M_1|} (Z_1^{-1}\grotimes I\otimes \xi)(M_1\grotimes M_2\otimes\xi^r)\\
        &= (Z_1^{-1}\grotimes I\otimes \xi)(M_1\grotimes M_2\otimes\xi^r)\;.
    \end{split}
\end{equation}
The action of \(G\) on this generator is given by acting with \(\varphi_{j,g}\) on each tensorand. Noting that \(V_1(g)Z_1^{-1}V_1(g)^{-1}=\zeta_N^{\beta_1(g)}Z_1^{-1}\) and \(\varphi_{2,g}(\xi)=\zeta_N^{\beta_2(g)} \xi\) by construction, this yields
\begin{equation}
    \beta_{12}=\beta_1+\beta_2\;.
\end{equation}
To find the representative \(2\)-cocycle $\alpha_{12}$ we compute
\begin{equation}
    \begin{split}
        V_{12}(g)V_{12}(h) &= \zeta_N^{-\beta_1(g)\beta_1(h)}\big(Z_1^{-\beta_2(g)}V_1(g)Z_1^{-\beta_2(h)}V_1(h)\grotimes V_2(g) V_2(h)\otimes\xi^{-\beta_1(g)-\beta_1(h)}\big)\\
        &= \zeta_N^{\beta_1(g)\big(\beta_2(h)-\beta_1(h)\big)}\eta_1(g,h)\eta_2(g,h)\big(Z_1^{-\beta_2(gh)}V_1(gh)\grotimes V_2(gh)\otimes \xi^{-\beta_1(gh)}\big)\;,
    \end{split}
\end{equation}
where as before we write \(\eta_j=\exp{(2\pi i \alpha_j)}\) for \(j=1,2\). Note that the contribution \(-\frac{1}{N}\beta_1(g)\beta_1(h)\) as a \(U(1)\)-valued function is cohomologous to zero, since for any homomorphism \(\beta:G_b\to\bbZ_N\) embedded in \(U(1)\) we can always write \(\frac{1}{N}\beta\cup\beta=\delta\mu\) with \(\mu(g)=-\frac{N+1}{2N}\beta(g)^2\), which is well-defined for all \(N\). We therefore find the following representative 2-cocycle for the stacked algebra:
\begin{equation}
    \alpha_{12}=\alpha_1+\alpha_2+\frac{1}{N}\beta_1\cup\beta_2\;.
\end{equation}
On the level of the \(\alpha\) and \(\beta\) invariants, we see that this stacking law is essentially the same as in the even-even case. For completeness we write it out explicitly:
\begin{equation}\label{eq:stacking_law_even_fully_odd}
    (\alpha_1,\beta_1,0,\dots,0)\stack(\alpha_2,\beta_2,1,\dots,1)=\bigg(\alpha_1+\alpha_2+\frac{1}{N}\beta_1\cup\beta_2, \beta_1 + \beta_2, 1,\dots,1\bigg)\;.
\end{equation}
In the next section we will see that there will be modifications when we exchange the order, i.e.\ stack an odd algebra on the left with an even algebra on the right.

\subsection{Odd-even stacking}\label{sec:odd_even_stacking}
Let \(\cA_1=\Endo{(W_1)}\otimes Cl_N\) be an odd-type algebra and \(\cA_2=\Endo{(W_2)}\) an even type algebra. We repeat the above procedure of Section~\ref{sec:even_odd_stacking}, where now it can be shown that the inner automorphism implementing the group action on \((\cA_1\grotimes \cA_2)_0\) is
\begin{equation}\label{eq:odd_even_inner}
    V_{12}(g) = V_1(g)\otimes \xi^{-\beta_2(g)}\grotimes Z_2^{-\beta_1(g)} V_2(g)\;,
\end{equation}
with inverse
\begin{equation}
    V_{12}(g)^{-1} = c_g (V_1(g)^{-1}\otimes \xi^{\beta_2(g)}\grotimes V_2(g)^{-1}Z_2^{\beta_1(g)})\;,
\end{equation}
where \(c_g=\zeta_N^{-\beta_2(g)\beta_2(g)}\). The central generator of \(\cA_1\grotimes \cA_2\) is \(I\otimes \xi \grotimes Z_2\) since
\begin{equation}
    \begin{split}
        (I\otimes \xi \grotimes Z_2)(M_1\otimes \xi^r \grotimes M_2) &= M_1\otimes \xi^{r+1} \grotimes Z_2 M_2 \\
        &= \zeta_N^{|M_2|} M_1 \otimes\xi^{r+1} \grotimes M_2 Z_2 \\
        &= \zeta_N^{|M_2|-|M_2|} (M_1\otimes \xi^r \grotimes M_2)(I\otimes \xi \grotimes Z_2)\\
        &= (M_1\otimes \xi^r \grotimes M_2)(I\otimes \xi \grotimes Z_2)\;,
    \end{split}
\end{equation}
for all \(M_1\otimes \xi^r \grotimes M_2\in \cA_1\grotimes \cA_2\). The group action on \(I\otimes \xi \grotimes Z_2\) is
\begin{equation}
    \varphi_g\left(I\otimes \xi \grotimes Z_2\right)= \zeta_N^{\beta_1(g)-\beta_2(g)}I\otimes \xi \grotimes Z_2,
\end{equation}
since \(V_2(g)Z_2 V_2(g)^{-1}=\zeta_N^{-\beta_2(g)}Z_2\), so the \(\beta\) invariant for this stacked algebra is
\begin{equation}\label{eq:beta_odd_even}
    \beta_{12}=\beta_1-\beta_2.
\end{equation}
We also compute
\begin{equation}
    \begin{split}
        V_{12}(g)V_{12}(h) &= \big(V_1(g)\otimes\xi^{-\beta_2(g)}\grotimes Z_2^{-\beta_1(g)}V_2(g)\big)\big(V_1(h)\otimes\xi^{-\beta_2(h)}\grotimes Z_2^{-\beta_1(h)}V_2(h)\big)\\
        &=\zeta_N^{\beta_2(g)\big(-\beta_2(h)+\beta_1(h)\big)}\eta_1(g,h)\eta_2(g,h)\big(V_1(gh)\otimes\xi^{-\beta_2(gh)}\grotimes Z_2^{-\beta_1(gh)}V_2(gh)\big)\;.
    \end{split}
\end{equation}
Once again ignoring terms cohomologous to zero, and also noting that \(\beta_2\cup\beta_1\sim -\beta_1\cup\beta_2\) by the antisymmetry of the cup product, a representative \(2\)-cocycle is:
\begin{equation}\label{eq:alpha_odd_even}
    \alpha_{12}=\alpha_1+\alpha_2-\frac{1}{N}\beta_1\cup \beta_2.
\end{equation}
Crucially, note the sign difference in \(\beta_2\) compared to the previous case. Collating everything together, we obtain the explicit stacking law in this special case:
\begin{equation}\label{eq:odd_even_stacking_law}
(\alpha_1,\beta_1,1,\dots,1)\stack(\alpha_2,\beta_2,0,\dots,0)=\bigg(\alpha_1+\alpha_2-\frac{1}{N}\beta_1\cup\beta_2, \beta_1 - \beta_2, 1,\dots,1\bigg).
\end{equation}
We can summarise this by saying that \(\tau_1=(1,\dots,1)\) has a non-trivial action on \(\beta_2\), which we write as \(\beta_2^{(\tau_1)}=-\beta_2\). This demonstrates precisely the non-abelian nature of parafermionic stacking first seen in Ref.~\cite{2013PhRvB..88h5115M}. We will show in the following section that a similar kind of action occurs in the general case.

\subsection{General non-trivial algebras}\label{sec:general_non_trivial_stacking}

In the previous sections we have given a treatment of even-even stacking (Section~\ref{subsubsec:even_even_stacking}), even-odd stacking (Section~\ref{sec:even_odd_stacking}), and odd-even stacking (Section~\ref{sec:odd_even_stacking}).
The algebras considered corresponded to extreme cases \(\tau=(0,\dots,0)\) and \(\tau=(1,\dots,1)\). However, Section~\ref{sc:GCSATypes} established that in general the type of a \(\bbZ_N\)-GCSA is a tuple in \(\grBr=\bbZ_2^\ell\). Armed with the structure theorem (Theorem~\ref{thm:structure_theorem_GCSA}) and the invariants characterising the equivariance structure outlined in Section~\ref{sc:EquivarianceNontrivial}, we now proceed with an investigation of the stacking law in the most general case. To this end we provide a separate treatment of different combinations and assemble the result into a general stacking law. The computations essentially follow from the previous parts, albeit with care taken to resolve the \(\beta\) invariants for each algebra into constituent components and resynthesise the final result depending on the types of the algebras considered, in keeping with the general schema outlined in Section~\ref{sc:EquivarianceNontrivial} (in particular recall Eq.~\eqref{eq:beta_bezout_decomp}).

\subsubsection{Case 1: \(\tau_1=0\) and \(\tau_2\neq0\)}\label{sec:non_trivial_stacking_case1}
Let \(\cA_1=\Endo{(W_1)}\) be a trivial type GCSA with associated paracohomology pair \((\alpha_1,\beta_1)\), and let \(\cA_2=\Endo{\left(W_2\right)}\otimes \Cl{n}\) be a non-trivial type algebra corresponding to the unitary divisor \(n\), with associated paracohomology invariants \((\alpha_2,\beta_{2,k})\) for the even part and \(\beta_{2,n}\) for the non-trivial central part. Write \(an+bk=1\mod{N}\), where \(k=N/n\) is the \(\bbZ_N\) degree of the generator \(\xi_n\) of \(\Cl{n}\). In this case we have the projective map
\begin{equation}
    V_{12}(g)= Z_1^{-\beta_2(g)}V_1(g)\grotimes  Z_2^{\beta_{1,k}(g)}V_2(g) \otimes \xi_n^{-b\beta_1(g)}\;,
\end{equation}
which implements the group action on those elements in \(\cA_1\grotimes \cA_2\) which have degree zero with respect to \(\bbZ_n\), i.e. elements with \(\bbZ_N\) degrees which are multiples of \(n\). Such an element takes the general form
\begin{equation}
    M_{1,rn-sk}\grotimes M_2\otimes \xi_n^s \in (\cA_1\grotimes \cA_2)_{(k)}\;.
\end{equation}
Note that this is sensible because it follows from the structure theory of \(\bbZ_N\)-GCSAs that \((\cA_1\grotimes \cA_2)_{(k)}\) is an even type algebra, and so our invocation of the graded Skolem-Noether Theorem (Lemma~\ref{lemma:graded_skolem_noether_theorem}) in order to derive an inner automorphism through the action of \(V_{12}(g)\) is with respect to this component. 

The generator of the (\(n\)-periodic) centre \(\cZ(\cA_1\grotimes \cA_2)\) is \(Z_1^{-k}\grotimes 1\otimes \xi_n\), and the group action on this gives the modulo \(n\) component of \(\beta_{12}\): \(\beta_{12,n}=\beta_{1,n}+\beta_{2,n}\). Furthermore, the map \(V_{12}(g)\) has a degree of \(an\beta_1(g)+an\beta_2(g)\). Putting both of these facts together, we find \(\beta_{12}=\beta_1+\beta_2\), as in the special case considered previously. 

It is also straightforward to check that the representative \(2\)-cocycle is unaffected. We compute
\begin{align}
        V_{12}(g)V_{12}(h) &= \big(Z_1^{-\beta_2(g)} V_1(g)\grotimes Z_2^{\beta_{1,k}(g)}V_2(g)\otimes \xi_n^{-b\beta_1(g)}\big)\big(Z_1^{-\beta_2(h)} V_1(h)\grotimes Z_2^{\beta_{1,k}(h)}V_2(h)\otimes \xi_n^{-b\beta_1(h)}\big) \nonumber\\
        &= \zeta_N^{(an\beta_2(g)-bk\beta_1(g))\beta_1(h)}\zeta_N^{\beta_1(g)\beta_2(h)}\zeta_N^{-an\beta_2(g)\beta_1(h)}\eta_1(g,h)\eta_2(g,h) \nonumber\\
        &\quad\times\big(Z_1^{-\beta_2(gh)}V_1(gh)\grotimes Z_2^{\beta_{1,k}(gh)}V_2(gh) \otimes \xi_n^{-b\beta_1(gh)}\big)\nonumber\\
        &=\zeta_N^{-bk\beta_1(g)\beta_1(h)}\eta_1(g,h)\eta_2(g,h)\zeta_N^{\beta_1\cup\beta_2(g,h)} V_{12}(gh)\;,
\end{align}
where as before \(\eta_j=\exp(2\pi i\alpha_j)\) and we have used the fact that \(\beta_j\) is a homomorphism, for \(j=1,2\). We recognise the right hand side as \(c_{g,h} \exp{(2\pi i \alpha_{12}(g,h))} V_{12}(gh)\) where the prefactor \(c_{g,h}=\zeta_N^{-bk\beta_1\cup\beta_1(g,h)}\) contains an exponent which is cohomologous to zero.

Altogether this simply gives
\begin{equation}
    (\alpha_1,\beta_1,0)\stack(\alpha_2,\beta_2,\tau)=\Bigl(\alpha_1+\alpha_2+\frac{1}{N}\beta_1\cup\beta_2,\beta_1+\beta_2,\tau\Bigr)\;
\end{equation}
which we note is of the same form as the stacking rule of Eq.~\eqref{eq:stacking_law_even_fully_odd} for the special case \(\tau_2=(1,\dots,1)\).

\subsubsection{Case 2: \(\tau_1\neq0\) and \(\tau_2=0\)}\label{sec:non_trivial_stacking_case2}
We now repeat the analysis from the previous case but with the roles of \(\cA_1\) and \(\cA_2\) swapped. Let \(\cA_1=\Endo{(W_1)}\otimes\Cl{n}\) be the \(n\)-periodic algebra and \(\cA_2=\Endo{(W_2)}\) be the even type algebra. The central generator of \(\cA_1\grotimes\cA_2\) is \(1\otimes \xi_n\grotimes Z_2^k\). The group action on this gives
\begin{equation}
    \varphi_g(1\otimes \xi_n\grotimes Z_2^k)=\zeta_N^{k\beta_1(g)-k\beta_2(g)} 1\otimes \xi_n\grotimes Z_2^k\;,
\end{equation}
and thus for the modulo \(n\) component of \(\beta\) we have 
\begin{equation}
    \beta_{12,n}=\beta_{1,n}-\beta_{2,n}\;.
\end{equation}

Applying the Skolem-Noether theorem, we find that the group action on the trivially \(\bbZ_n\)-graded component \((\cA_1\grotimes \cA_2)_{(k)}\) of \(\cA_1\grotimes \cA_2\) can be implemented by the projective map
\begin{equation}
    V_{12}(g)= Z_1^{-\beta_{2,k}(g)}V_1(g)\otimes\xi_n^{-b\beta_2(g)} \grotimes Z_2^{(an-bk)\beta_{1}(g)}V_2(g)\;.
\end{equation}
A comment is in order. We note that the exponent of \(Z_2\) appearing above has two separate contributions, one from the effectively \(\bbZ_k\)-graded even-even stacking of \(\Endo{\left(W_1\right)}\) with \(\Endo{\left(W_2\right)}\), and another from the effectively \(\bbZ_n\)-graded odd-even stacking of \(\Cl{n}\) with \(\Endo{\left(W_2\right)}\). The latter carries a minus sign in keeping with the expression Eq.~\eqref{eq:odd_even_inner}.

We can ascertain the \(\bbZ_k\) component of \(\beta_{12}\) by considering the degree of the projective representation map \(V_{12}(g)\), which is \(an\beta_1(g)+an\beta_2(g)\). This is to say that 
\begin{equation}
    \beta_{12,k}=\beta_{1,k}+\beta_{2,k}\;,
\end{equation}
which is precisely the same as the previous case. 

By computing \(V_{12}(g)V_{12}(h)\) and ignoring terms which are cohomologous to zero we find
\begin{equation}
    \begin{split}
        V_{12}(g)V_{12}(h) &= \big(Z_1^{-\beta_{2,k}(g)}V_1(g)\otimes\xi_n^{-b\beta_2(g)} \grotimes Z_2^{(an-bk)\beta_{1}(g)}V_2(g)\big) \\
        &\quad\times\big(Z_1^{-\beta_{2,k}(h)}V_1(h)\otimes\xi_n^{-b\beta_2(h)} \grotimes Z_2^{(an-bk)\beta_{1}(h)}V_2(h)\big) \\
        &= \zeta_N^{\beta_2(g)(an\beta_1(h)-bk\beta_2(h))}\zeta_N^{-(an-bk)\beta_1(h)\beta_2(g)}\zeta_N^{an\beta_1(g)\beta_2(h)}\eta_1(g,h)\eta_2(g,h)\\
        &\quad \times \big(Z_1^{-\beta_{2,k}(gh)}V_1(gh)\otimes \xi_n^{-b\beta_2(gh)} \grotimes Z_2^{(an-bk)\beta_1(gh)}V_2(gh)\big) \\
        &= c_{g,h} \eta_1(g,h)\eta_2(g,h)\zeta_N^{an\beta_1\cup\beta_2(g,h)+bk\beta_2\cup\beta_1(g,h)} V_{12}(gh)\;,
    \end{split}
\end{equation}
where the prefactor \(c_{g,h}=\zeta_N^{-bk\beta_2\cup\beta_2(g,h)}\) contains an exponent which is cohomologous to zero. We see that in this case the 2-cocycle \(\alpha_{12}\) effectively contains a contribution \(\frac{an}{N}\beta_{1,k}\cup\beta_{2,k}\) coming from the \(\bbZ_k\)-graded even components, and a \(\frac{bk}{N}\beta_{2,n}\cup\beta_{1,n} \sim-\frac{bk}{N}\beta_{1,n}\cup\beta_{2,n}\) contribution coming from the effective \(\bbZ_n\)-even \(\cA_2\) and the effectively \(\bbZ_n\)-odd \(\cZ(\cA_1)=\Cl{n}\) component. These can be collated together modulo \(N\) as \(\frac{1}{N}\beta_1\cup\beta_2^{(\tau)}\) where \(\beta_2^{(\tau)}\coloneqq an\beta_{2,k}-bk\beta_{2,n}\) since 
\begin{equation}
    \begin{split}
        \beta_1\cup\beta_2^{(\tau)} & = (an\beta_{1,k} + bk\beta_{1,n})\cup(an\beta_{2,k} - bk\beta_{2,n})\\
        &= anan\beta_{1,k}\cup\beta_{2,k} - anbk\beta_{1,k}\cup\beta_{2,n} \\
        &\quad+ bkan\beta_{1,n}\cup\beta_{2,k}-bkbk\beta_{1,n}\cup\beta_{2,n}\ \\
        &= an\beta_{1,k}\cup \beta_{2,k} - bk\beta_{1,n}\cup\beta_{2,n}\;,
    \end{split}
\end{equation}
by virtue of the fact that \(an+bk=1\) so that \(anan\equiv an\) and \(bkbk\equiv bk\) modulo \(N\), and the cross terms vanish due to \(nk=N\). We have thus found a representative \(2\)-cocycle of the form
\begin{equation}
    \alpha_{12}=\alpha_1+\alpha_2 +\frac{1}{N}\beta_1\cup\beta_2^{(\tau)}\;.
\end{equation}
In other words, \(\tau\) effectively acts on the \(\beta_2\) invariant for the even type tensorand on the right by a minus sign only on the corresponding modulo \(n\) component. In view of our canonical prime decomposition of \(N\) given in Eq.~\eqref{eq:prime_decomp_N}, any unitary divisor \(n\) can be written as a product of some number of the \(n_i=p_i^{r_i}\) divisors, and it is these factors for which \(\tau_i=1\). A general compact expression for the action of \(\tau\) on \(\beta\) is then
\begin{equation}\label{eq:type_action_on_parity_invariant}
    \beta^{(\tau)}=(-1)^{\tau_i}\beta\mod{n_i}\;,
\end{equation}
for each \(n_i\). Note that this generalises the action seen in the \(n=N\) case in Eqs.~\eqref{eq:beta_odd_even} and \eqref{eq:alpha_odd_even}.

We have derived the stacking law in this case to be
\begin{equation}
    (\alpha_1,\beta_1,\tau)\stack (\alpha_2,\beta_2,0) = \Bigl(\alpha_1+\alpha_2+\frac{1}{N}\beta_1\cup \beta_2^{(\tau)}\;, \beta_1+\beta_2^{(\tau)}, \tau\Bigr)\;.
\end{equation}
Note that in the case of \(n=N\) this matches our previous expression Eq.~\eqref{eq:odd_even_stacking_law}. We again witness the generally non-abelian group structure, which we can see effectively occurs on the level of each unique prime factor of \(N\).

\subsubsection{Case 3: coprime \(n_1,n_2\)}\label{sec:non_trivial_stacking_case3}
Now consider the case where \(\cA_1=\Endo{\left(W_1\right)}\otimes \Cl{n_1}\) and \(\cA_2=\Endo{\left(W_2\right)}\otimes \Cl{n_2}\) are \(n_1\)-periodic and \(n_2\)-periodic type algebras, respectively, where we assume that \(\gcd{\left(n_1,n_2\right)}=1\).\footnote{Here the subscript \(j\) on the unitary divisor \(n_j\) labels which algebra it corresponds to; it is not necessarily the same index as in Eq.~\eqref{eq:prime_decomp_N}.} The graded tensor product \(\cA_1\grotimes \cA_2\) will be \(n_1n_2\)-periodic, i.e.\ of type \(\tau_{12}=\tau_1+\tau_2 \in\grBr\). Denote \(k_j=N/n_j\), and \(\kappa=\gcd{\left(k_1,k_2\right)}=N/n_1n_2\). We apply B\'{e}zout's identity to write
\begin{subequations}
    \label{eq:bezout_system}
    \begin{align}
        a_1n_1+b_1k_1 &= 1,\label{eq:bezout_system_a}\\
        a_2n_2 + b_2k_2 &= 1,\label{eq:bezout_system_b}\\
        a_{12}n_1n_2 + b_{12}\kappa &= 1,\label{eq:bezout_system_c}\\
        m_1k_1+m_2k_2&=\kappa. \label{eq:bezout_system_d}
    \end{align}
\end{subequations}
In view of the type of the product \(\cA_1\grotimes \cA_2\), it is useful to use the above expressions to write
\begin{equation}\label{eq:Z_N_decomp_kappa_n1_n2}
    a_1a_2n_1n_2 + b_1k_1 + b_2k_2 = 1\mod{N},\tag{\ref*{eq:bezout_system}e}
\end{equation}
which effectively gives an isomorphism \(\bbZ_N\cong \bbZ_\kappa\times\bbZ_{n_1}\times\bbZ_{n_2}\). Note that one can show \(a_{12}n_1n_2=a_1a_2n_1n_2\) modulo \(N\) by taking the product Eqs.~\eqref{eq:bezout_system_a} and \eqref{eq:bezout_system_b}. 

Let us explain each aspect of the construction for the group action on the tensor product algebra. First note that for \(\cA_1=\Endo{\left(W_1\right)}\otimes \Cl{n_1}\), the vector space \(W_1\) and hence the even type algebra \(\Endo{\left(W_1\right)}\) possesses a \(\bbZ_{k_1}\) grading, which with respect to the \(\bbZ_N\) grading is given by degrees which are multiples of \(a_1n_1\). Since \(k_1=\kappa n_2\) is itself a product of unitary divisors, we can split this into an effective \(\bbZ_\kappa\times\bbZ_{n_2}\) grading. Explicitly by way of Eq.~\eqref{eq:Z_N_decomp_kappa_n1_n2} we can express the degree of \(V_1(g)\) as
\begin{equation}
    a_1n_1\beta_1(g)=\left(a_1a_2n_1n_2+b_2k_2\right)\beta_1(g)\;.
\end{equation}
One obtains a similar expression for \(\beta_2(g)\), viz.
\begin{equation}
    a_2n_2\beta_2(g)=\left(a_1a_2n_1n_2+b_1k_1\right)\beta_2(g)\;.
\end{equation}
The projective map \(V_{12}(g)\) implementing the \(G\)-action by conjugation on \((\cA_1\grotimes \cA_2)_{(\kappa)}\) will have degree zero with respect to \(\bbZ_{n_1n_2}\), i.e.\ the overall degree is a multiple of \(n_1n_2\) with respect to \(\bbZ_N\). Thus the \(V_1(g)\) factor will appear alongside a \(\xi_{n_2}^{-b_2\beta_1(g)}\) factor, and similarly the \(V_2(g)\) factor will appear alongside a \(\xi_{n_1}^{-b_1\beta_2(g)}\) factor. From this we can construct
\begin{equation}
    V_{12}(g)= Z_1^{-\beta_2(g)} V_1(g)\otimes \xi_{n_1}^{-b_1\beta_2(g)} \grotimes Z_2^{\left(a_1n_1-b_1k_1\right)\beta_1(g)} V_2(g) \otimes \xi_{n_2}^{-b_2\beta_1(g)}\;.
\end{equation}
The component of \(\beta_{12}\) modulo \(\kappa\) is extracted from the degree of \(V_{12}(g)\), which is straightforwardly
\begin{equation}
    |V_{12}(g)| = a_1a_2n_1n_2\bigl(\beta_1(g)+\beta_2(g)\bigr)\;.
\end{equation}

The generator of the centre of \(\cA_1\grotimes \cA_2\) is \(Z_1^{-m_2k_2}\otimes \xi_{n_1}^{m_1}\grotimes Z_2^{m_1k_1}\otimes \xi_{n_2}^{m_2}\), which by construction has degree \(\kappa\). The group action on this element is given by the group action on each component by a corresponding graded automorphism. To be explicit, we compute each term separately:
\begin{subequations}
    \begin{align}
        g\vartriangleright Z_1^{-m_2k_2} &= \zeta_N^{a_1n_1m_2k_2\beta_1(g)}Z_1^{-m_2k_2}\;, \\
        g\vartriangleright \xi_{n_1}^{m_1} &= \zeta_N^{m_1k_1\beta_1(g)}\xi_{n_1}^{m_1}\;,\\
        g\vartriangleright Z_2^{m_1k_1} &= \zeta_N^{-a_2n_2m_1k_1\beta_2(g)}Z_2^{m_1k_1}\;, \\
        g\vartriangleright \xi_{n_2}^{m_2} &= \zeta_N^{m_2k_2\beta_2(g)}\xi_{n_2}^{m_2}\;.
    \end{align}
\end{subequations}
Assembling these together yields a group action on the central generator of \(\cA_1\grotimes \cA_2\) given by multiplication by a root of unity term (recall Eq.~\eqref{eq:skolem_noether_action_on_centre}) with exponent
\begin{equation}
    \begin{split}
        a_1n_1m_2k_2\beta_1(g)+m_1k_1\beta_1(g) - a_2n_2m_1k_1\beta_2(g)+m_2k_2\beta_2(g)
        &= m_2k_2\bigl(\beta_1(g)+\beta_2(g)\bigr)\\
        &\,+m_1k_1\bigl(\beta_1(g)-\beta_2(g)\bigr)\;,
    \end{split}
\end{equation}
where we have used the fact that \(a_jn_j=1-b_jk_j\) for \(j=1,2\) and \(k_1k_2=\kappa N=0\mod{N}\). We recognise that \(\beta_2^{(\tau_1)}=-\beta_2(g)\mod{n_1}\), and is equal to \(\beta_2(g)\) otherwise. This combined with B\'{e}zout's identity means we can write the root of unity term above as
\begin{equation}
    \zeta_N^{\kappa(\beta_1(g)+\beta_2^{(\tau_1)}(g))}=\zeta_{n_1n_2}^{\beta_1(g)+\beta_2^{(\tau_1)}(g)}.
\end{equation}
This gives us the modulo \(n_1n_2\) component of the \(\beta_{12}\) invariant for the group action on the non-trivial \(n_1n_2\)-periodic centre of the type \(\tau_{12}=\tau_1+\tau_2\) algebra \(\cA_1\grotimes \cA_2\). By computing \(V_{12}(g)V_{12}(h)\) and ignoring terms which are cohomologous to zero, we find a representative \(2\)-cocycle \(\alpha_{12}=\alpha_1+\alpha_2+\frac{1}{N}\beta_1\cup \beta_2^{(\tau_1)}\).

In summary, for this special case of \(\gcd(n_1,n_2)=1\) we have shown
\begin{equation}
    (\alpha_1,\beta_1,\tau_1)\stack(\alpha_2,\beta_2,\tau_2)=\Bigl(\alpha_1+\alpha_2+\frac{1}{N}\beta_1\cup\beta_2^{(\tau_1)},\beta_1+\beta_2^{(\tau_1)},\tau_1+\tau_2\Bigr)\;,
\end{equation}
which generalises both Eq.~\eqref{eq:stacking_law_even_fully_odd} and Eq.~\eqref{eq:odd_even_stacking_law}.

\subsubsection{Case 4: non-coprime \(n_1,n_2\)}\label{sec:non_trivial_stacking_case4}
It remains to consider the case where \(n_1\) and \(n_2\) are not necessarily coprime. Note that \(\cA\grotimes \cB\cong \cA\otimes \cB\cong \cB\otimes \cA\cong \cB\grotimes \cA\) whenever \(\cA\) and \(\cB\) are graded algebras possessing homogeneous elements with degrees concentrated in multiples of integers \(k,k'\) for \(n=N/k\) and \(n'=N/k'\) coprime divisors of \(N\). This is because the root of unity term appearing in the product structure of \(\cA\grotimes \cB\) (and \(\cB\grotimes \cA\)) is always unity, a fact which we used when we derived the graded Brauer group \(\grBr\) in Section~\ref{sc:GCSATypes}. This fact in combination with the associativity of the graded tensor product and the decomposition of generalised Clifford algebras implies that we can reduce the case when \(n_1\) and \(n_2\) are non-coprime to the case when they are equal.

We now present a concrete algorithm for the aforementioned reduction procedure. Let \(\cA_1=\Endo{(W_1)}\otimes\Cl{n_1}\) and \(\cA_2=\Endo{(W_2)}\otimes \Cl{n_2}\) be non-trivial type EGCSAs, with respective paracohomology data \((\alpha_j,\beta_j)\) for \(j=1,2\). Write \(n=\gcd{(n_1,n_2)}\) so that \(n_j=n_j'n\) for \(j=1,2\), where \(n_1'\) and \(n_2'\) are coprime. Note that since \(n_1,n_2\) are by assumption unitary divisors then we must have that \(n_j'\) and \(n\) are coprime. By Eq.~\eqref{eq:cl_n_n_prime_product} we can decompose each generalised Clifford algebra as \(\Cl{n_j}\cong \Cl{n_j'}\grotimes\Cl{n}\), with corresponding type invariants \(\tau_j=\tau_j'+\tau\). We then have
\begin{equation}
    \begin{split}
        \cA_1\grotimes\cA_2 &= \big(\Endo{(W_1)}\otimes\Cl{n_1}\big) \grotimes \big(\Endo{(W_2)}\otimes\Cl{n_2}\big) \\
        &\cong \Endo{(W_1)} \grotimes \Cl{n_1'} \grotimes \Cl{n} \grotimes \Endo{(W_2)} \grotimes \Cl{n_2'} \grotimes \Cl{n} \\
        &\cong \Endo{(W_1)}\grotimes\Cl{n_1'}\grotimes\Endo{(W_2)}\grotimes\Cl{n}\grotimes\Cl{n_2'}\grotimes\Cl{n} \\
        &\cong \Endo{(W_1)}\grotimes\Cl{n_1'}\grotimes\Endo{(W_2)}\grotimes\Cl{n_2'}\grotimes\Cl{n}\grotimes\Cl{n}\;.
    \end{split}
\end{equation}
The isomorphisms above are as equivariant graded algebras. In particular, the third line follows from the fact that \(\Endo{(W_2)}\) is effectively \(\bbZ_{k_2}\)-graded and \(k_2\) and \(n_2=n_2'n\) are coprime, so the action of \(\tau=\tau_1-\tau_1'=\tau_2-\tau_2'\) on \(\beta_2\) is trivial.

It therefore suffices to consider the case \(\Cl{n}\grotimes \Cl{n}\), which we explicitly realise as \(\Endo{\left(\bbC^n\right)}\) (thought of as a \(\bbZ_N\)-graded algebra) by the following graded algebra isomorphism:
\begin{equation}\label{eq:cl_n_matrix_algebra_iso}
    \xi_{n,1}^r\grotimes\xi_{n,2}^s\mapsto \Sigma_n^r\bigl(\zeta_n^{(n-1)/2}\Sigma_n Z_n^k\bigr)^s\;,
\end{equation}
where \(\Sigma_n, Z_n\) are \(n\times n\) shift and clock matrices as in Section~\ref{subsubsec:non_trivial_algebras_as_subalgebras}. Recall that \(Z_n\) is the Skolem-Noether element of the even type algebra \(\Endo{(\bbC^n)}\), which implements the grading. This makes it manifest that the assignment Eq.~\eqref{eq:cl_n_matrix_algebra_iso} is grade-preserving. To see that it is indeed an algebra isomorphism, observe that \((\xi_{n,1}\grotimes 1)(1\grotimes\xi_{n,2})=\zeta_N^{-k^2}(1\grotimes\xi_{n,2})(\xi_{n,1}\grotimes 1)\). On the other hand, we have
\begin{equation}
    \Sigma_n \Sigma_n Z^k_n=\zeta_n^{-k}\Sigma_n Z^k_n \Sigma_n=\zeta_N^{-k^2}\Sigma_n Z^k_n \Sigma_n\;.
\end{equation}
Since we are in the \(G_b\)-equivariant setting, we suppose that the two copies of \(\Cl{n}\) in the graded tensor product algebra under consideration carry respective actions characterised by \(\beta_1\) and \(\beta_2\). On \(\Endo{\left(\bbC^n\right)}\) the action  can explicitly be written as conjugation by the projective representation matrix
\begin{equation}\label{eq:non_trivial_stacking_projective_matrix}
    S(g)= \Sigma_n^{-b\beta_2(g)}\bigl(\zeta_n^{(n-1)/2}\Sigma_n Z^k_n\bigr)^{b\beta_1(g)}\;.
\end{equation}
As a map on the \(\bbZ_N\)-graded vector space \(\bbC^n\), this has degree
\begin{equation}
    |S(g)|=bk\beta_1(g)-bk\beta_2(g)\;.
\end{equation}
This is the \(\beta\) invariant for the even type\footnote{Recall \(\tau+\tau=0\).} algebra \(\Endo{(\bbC^n)}\cong {\Cl{n;\,\beta_1}}\grotimes{\Cl{n;\,\beta_2}}\), where we have included \(\beta_j\) invariants in the superscripts as an \emph{ad hoc} indication that each of the \(n\)-periodic algebras should be regarded as an EGCSA with a specified action. Furthermore, the defining relations between \(\Sigma_n\) and \(Z_n\) yield
\begin{equation}\label{eq:non_trivial_stacking_projective_2cocycle}
\begin{split}
    S(g)S(h)&=\Sigma_n^{-b\beta_2(g)}\bigl(\zeta_n^{(n-1)/2}\Sigma_n Z^k_n\bigr)^{b\beta_1(g)}\Sigma_n^{-b\beta_2(h)}\bigl(\zeta_n^{(n-1)/2}\Sigma_n Z^k_n\bigr)^{b\beta_1(h)}\\
    &=\zeta_n^{-kb^2\beta_1(g)\beta_2(h)}\Sigma_n^{-b\beta_2(g)-b\beta_2(h)}\bigl(\zeta_n^{(n-1)/2}\Sigma_n Z^k_n\bigr)^{b\beta_1(g)+b\beta_1(h)}\\
    &=\zeta_n^{-b\beta_1(g)\beta_2(h)} S(gh)\;.
\end{split}
\end{equation}
This gives a representative \(-\frac{bk}{N}\beta_1\cup\beta_2(g,h)=\frac{bk}{N}\beta_1\cup\beta_2^{(\tau)}\) for the projective 2-cocycle characterising this algebra. Including the paracohomological data of the \(G_b\) 2-cocycles \(\alpha_1,\alpha_2\) from \(V_1(g)\in\Endo{(W_1)},V_2(g)\in\Endo{(W_2)}\) in addition to the \(\beta\) terms coming from the parities \(\beta_{1,k_1}(g)=|V_1(g)|\) and \(\beta_{2,k_2}(g)=|V_2(g)|\) as well as from the group action on each \(\Cl{n_1'},\Cl{n_2'}\) allows us to reassemble the full stacking law for \(\cA_1\grotimes\cA_2\) in the general case.

Ultimately by putting every special case together we obtain the complete stacking law which is valid for the graded tensor product of any equivariant \(\bbZ_N\)-GCSAs:
\begin{equation}
    (\alpha_1,\beta_1,\tau_1)\stack(\alpha_2,\beta_2,\tau_2)=\Bigl(\alpha_1+\alpha_2+\frac{1}{N}\beta_1\cup\beta_2^{(\tau_1)},\beta_1+\beta_2^{(\tau_1)},\tau_1+\tau_2\Bigr)\;.
\end{equation}
One can check that this defines an associative operation, which coheres with the fact that the graded tensor product is associative. We also see that any given triple \((\alpha,\beta,\tau)\) has an inverse given by \((-\alpha,-\beta^{(\tau)},\tau)\), where we recall that \(\frac{1}{N}\beta\cup\beta\) is zero in cohomology.

\subsection{Alternative form of stacking for non-trivial type algebras}

Using the alternative realisation of non-trivial type equivariant graded algebras outlined in Section~\ref{subsubsec:non_trivial_algebras_as_subalgebras}, we can similarly arrive at an alternative construction of stacking for such algebras. The benefit of this construction is that an explicit realisation of non-trivial type algebras as subalgebras within a larger matrix algebra is directly amenable to the matrix product state formalism. After all, our motivation to consider a classification of graded algebras was partially informed by the fact that ground states of invertible parafermionic phases are concretely realised in the form of parafermionic MPS (as discussed in Section~\ref{sc:ParafermionicMPS}), for which the local tensors generate a \(\bbZ_N\)-GCSA. In the absence of additional on-site symmetries it is precisely the type of this algebra that characterises the topological phase to which the ground state belongs. Additional on-site symmetries can be incorporated using the standard MPS equivariance conditions~\cite{Sanz:2009PhRvA..79d2308S,Schuch:2011PhRvB..84p5139S,cirac_matrix_2021}, and the local tensors thus span an algebra which further possesses a \(G\)-equivariant structure \cite{Shiozaki:2017JHEP...04..100S,Kapustin:2017PhRvB..96g5125K,Kapustin:2017JHEP...03..006K}.

 Let \(\cA_1\) and \(\cA_2\) be non-trivial \(n_1\)- and \(n_2\)-periodic algebras, respectively. For now we consider the case \(\gcd{\left(n_1,n_2\right)}=1\), and take the algebras to be realised as \(\cA_j=\Endo{(W_j)}\otimes \Cspan{\Sigma_{n_j}}\) for \(j=1,2\). We know that \(\cA_{12}=\cA_1\grotimes \cA_2\) is \(n_1n_2\)-periodic. Essentially the only modification we need to make for this alternative form of stacking is to employ the general construction for even-even stacking as in Eq.~\eqref{eq:even_even_proj_matrix}, albeit simply restricted to the (sub)algebra we are concerned with, and with the included consistency condition that the resulting projective map \(V_{12}\) has trivial parity with respect to the effective \(\bbZ_{n_{1}n_{2}}\)-grading of the centre \(\cZ(\cA_{12})\).

Let \(V_j(g)=\widetilde{V}_j(g)\otimes Z_{n_j}^{\beta_j(g)}\) implement the projective symmetry action for each respective \(\cA_j\), \(j=1,2\). Each \(V_j(g)\) has a \(\bbZ_{k_j}\subseteq\bbZ_N\) parity captured by an invariant \(\beta_{j,k_j}\).  Na\"{i}ve application of Eq.~\eqref{eq:even_even_proj_matrix} to the \(V_j(g)\) matrices would yield a \(V_{12}\) with potentially non-trivial parity with respect to \(\bbZ_{n_1n_2}\), since \(k_1=\kappa n_2\) and \(k_2=\kappa n_1\) with \(\kappa\) as in Section~\ref{sec:non_trivial_stacking_case3}. To resolve this, we can modify each \(V_j(g)\) by multiplying it with a power of \(\xi_{n_j}=\Sigma_{n_j}\) such that its parity precisely cancels the \(\bbZ_{n_j}\) parity of \(\widetilde{V}_{j'}\), where \(j'\neq j\). The new projective maps can then be assembled according to the rule in Eq.~\eqref{eq:even_even_proj_matrix}. Concretely:
\begin{equation}
    \begin{split}
        V_{12}(g)
        &= Q_1^{-a_2n_2\beta_2(g)+b_2k_2\beta_1(g)}\widetilde{V}_1(g)
          \grotimes Z_{n_1}^{\beta_1(g)}\xi_{n_1}^{-b_1\beta_2(g)}\\
        & \qquad\grotimes Q_2^{a_1n_1\beta_1(g)-b_1k_1\beta_2(g)}\widetilde{V}_2(g)
          \grotimes Z_{n_2}^{\beta_2(g)}\xi_{n_2}^{-b_2\beta_1(g)}\;,
    \end{split}
\end{equation}
where \(Q_j=Z_{k_j}^{a_j}=\mathrm{diag}\bigl(1,\zeta_N^{a_jn_j},\dots,\zeta_N^{(k_j-1)a_jn_j}\bigr)\).

For the general case where \(\gcd{(n_1,n_2)}\neq1\), we repeat the same argument as in Section~\ref{sec:non_trivial_stacking_case4} that it suffices to consider the \(n_1=n_2=n\) case, and in turn to consider \(\Cspan{\Sigma_{n}}\grotimes \Cspan{\Sigma_{n}}\). But this simply reduces to the consideration of the same isomorphism Eq.~\eqref{eq:cl_n_matrix_algebra_iso} composed with the isomorphism \(\Cspan{\Sigma_{n}}\cong \Cl{n}\) of Section~\ref{subsubsec:non_trivial_algebras_as_subalgebras}. We note that this yields an even type algebra \(\Endo{(\bbC^n)}\cong {\Cl{n;\,\beta_1}}\grotimes{\Cl{n;\,\beta_2}}\) which is already in the form of a (full) matrix algebra, with the projective group action on the underlying module \(\bbC^n\) given by Eq.~\eqref{eq:non_trivial_stacking_projective_matrix} and the associated 2-cocycle as in Eq.~\eqref{eq:non_trivial_stacking_projective_2cocycle}.

\subsection{Summary and alternative presentations of the stacking law}

To recapitulate, we present here the final stacking law and discuss the group structure thus obtained, elaborate on the differences in stacking structure between parafermionic and bosonic SPT phases, and also provide an alternative presentation of the stacking law. From the results of Sections~\ref{subsubsec:even_even_stacking} through \ref{sec:general_non_trivial_stacking}, we found
\begin{equation}\label{eq:stacking_law}
    \boxed{(\alpha,\beta,\tau)\stack(\alpha',\beta',\tau') = \Bigl(\alpha+\alpha'+\frac{1}{N}\beta\cup\beta'^{(\tau)},\beta+\beta'^{(\tau)},\tau+\tau'\Bigr)}\;.
\end{equation}
Recall that the phases indexed by non-zero elements of \(\grBr\) correspond by way of the Fradkin-Kadanoff duality to symmetry broken phases of \(\bbZ_N\) spins, which are not invertible as bosonic phases. In the even-even stacking case considered in Section~\ref{subsubsec:even_even_stacking}, the derived stacking law presented in Eq.~\eqref{eq:sec_even_even_final} establishes that even for trivial type algebras \(\cA\) characterised by \(\tau(\cA)=0\in\grBr\) the structure of the graded tensor product yields an equivariant graded Brauer group structure which is in general distinct from the ungraded (i.e.\ bosonic) case. Let us put this in physical terms. In the absence of unpaired massless edge modes, the presence of the additional bosonic symmetry subgroup \(G_b\) alongside the intrinsic \(\bbZ_N\) symmetry potentially leads to parafermionic \(G\)-SPT phases. If \(G=G_b\times\bbZ_N\) is interpreted as a bosonic symmetry, the lack of a non-trivial braiding Eq.~\eqref{eq:para_reordering} means that the \emph{bosonic} stacking law \(\bosonstack\) in terms of the invariants \((\alpha,\beta)\in H^2(G_b,U(1))\times H^1(G_b,\bbZ_N)\) is simply
\begin{equation}
    (\alpha,\beta)\bosonstack(\alpha',\beta') = (\alpha+\alpha',\beta+\beta')\;,
\end{equation}
and the group of bosonic SPT phases described in this manner is accordingly a direct product. However, the statistics of parafermionic degrees of freedom as encoded by the braiding structure of \(\bbZ_N\)-graded vector spaces instead induces a parafermionic SPT group of the form
\begin{equation}
    \mathcal{S}_{\bbZ_N}(G) = H^2(G_b,U(1))\times_{\Lambda} H^1(G_b,\bbZ_N)\;,
\end{equation}
where the symbol \(\times_{\Lambda}\) is used to denote the group multiplication defined on the set product \(H^2(G_b,U(1))\times H^1(G_b,\bbZ_N)\) by
\begin{equation}
    (\alpha,\beta)\times_\Lambda (\alpha',\beta') = (\alpha+\alpha' + \Lambda(\beta,\beta'), \beta+\beta')\;,
\end{equation}
with the in general non-trivial extension class represented by
\begin{equation}
    \Lambda(\beta,\beta') = \frac{1}{N}\beta\cup\beta'\;.
\end{equation}
Since the cup product on 1-cochains is antisymmetric, this means it is already possible for trivial type algebras to exhibit a non-abelian stacking law. We note that it may be the case that the extension class represented by \(\Lambda\) is trivial, i.e.\ there may be some 1-cochain \(R:H^1(G_b,\bbZ_N)\to H^2(G_b,U(1))\) such that \(\Lambda=\delta R\). This topic was considered in great detail in the fermionic setting in Ref.~\cite{Turzillo:2024JHEP...10..034T}, where conditions on \(G\) were determined such that the extension class is trivial. Though we do not do so here, it would be interesting to determine analogous conditions for a parafermionic group. Nevertheless we can draw the conclusion that the Fradkin-Kadanoff duality does not in general preserve the group structure when mapping invertible bosonic phases to invertible parafermionic phases.

Including non-trivial type algebras \(\cA\) characterised by \(\tau(\cA)\neq0\) then enhances the group structure further by incorporating the action of \(\grBr\) on \(\mathcal{S}_{\bbZ_N}(G)\). We may therefore generally write the entire group of invertible parafermionic phases as
\begin{equation}\label{eq:complete_stacking_group}
    \Omega_{\bbZ_N}(G) = \big(H^2(G_b,U(1))\times_\Lambda H^1(G_b,\bbZ_N)\big)\rtimes \grBr\;,
\end{equation}
with the group operation as in Eq.~\eqref{eq:stacking_law}.

Recall that in deriving the general stacking law in Section~\ref{sec:non_trivial_stacking_case3} we utilised the Chinese Remainder Theorem so that it is possible to disentangle the \(\beta\)-invariants into components more amenable to stacking. In particular, the action of \(\tau\) on \(\beta'\) in Eq.~\eqref{eq:stacking_law} acts non-trivially by a minus sign only on the modulo \(n_\tau\) component, where \(n_\tau\) is the unitary divisor uniquely associated to \(\tau\in\grBr\). Given our unique prime factor decomposition Eq.~\eqref{eq:prime_decomp_N} we can write
\begin{equation}\label{eq:Z_N_group_decomp2}
    \bbZ_N\cong \bbZ_{n_1}\times \dots\times \bbZ_{n_\ell}\;,
\end{equation}
for each maximal prime power factor \(n_i=p_i^{r_i}\). This affords a decomposition of the \(\beta\)-invariant for any algebra into its modulo \(n_i\) components. We can thus write \(\beta\) in vectorised form as
\begin{equation}
    \beta=(\beta_1,\beta_2,\dots,\beta_\ell):\quad G_b\to \bbZ_{n_1}\times \dots\times \bbZ_{n_\ell}\;,
\end{equation}
and the action of \(\tau=(\tau_1,\tau_2,\dots,\tau_\ell)\in\bbZ_2^\ell\) is written as 
\begin{equation}
    \beta^{(\tau)} = ((-1)^{\tau_1}\beta_1,(-1)^{\tau_2}\beta_2,\dots,(-1)^{\tau_\ell}\beta_\ell)\;.
\end{equation}
In this manner we can  effectively disentangle the action of \(\grBr\) on \(H^1(G_b,\bbZ_N)\) in Eq.~\eqref{eq:complete_stacking_group} into a product of \(\bbZ_2\) actions on each component:
\begin{equation}
    H^1(G_b,\bbZ_N)\rtimes \grBr
    \cong \mathcal{K} \coloneqq \prod_{i=1}^\ell \Bigl[H^1(G_b,\bbZ_{n_i})\rtimes\bbZ_2\Bigr]\;.
\end{equation}
Note, however, that the group extension represented by \(\Lambda\) defining the group of SPT phases means that the components of the \(\beta\)-invariants are effectively mixed when acting on the \(\alpha\)-invariants, and so we do not necessarily obtain a simple decomposition for the action of \(\tau\) on \(H^2(G_b,U(1))\). We can instead take the extension class with representative \(\Psi\) given by
\begin{equation}
    \Psi((\beta,\tau),(\beta',\tau')) = \frac{1}{N}\beta\cup\beta'^{(\tau)}\;,
\end{equation}
so that we can recast \(\Omega_{\bbZ_N}(G)\) slightly as \(H^2(G_b,U(1))\times_{\Psi} \mathcal{K}\).

\section{Examples}\label{sc:Examples}

With the classification of parafermionic phases and the stacking rules for their invariants now firmly established, we investigate some examples. We give particular attention to the case of \(G_b=\bbZ_{p}\) and \(N=p>2\), since this is the simplest case that yields a non-abelian stacking rule and recovers the \(N=3\) case first considered from a different perspective in Ref.~\cite{2013PhRvB..88h5115M}.

\subsection{Symmetry group \(G=\bbZ_p\times\bbZ_p\)}\label{sec:stacking_example_Zp_Zp}

Consider the case where \(N=p\) is prime, and the full parafermionic symmetry group is \(G=\bbZ_p\times\bbZ_p\). Since \(G_b=\bbZ_p\) is a cyclic group, we have \(H^2(G_b,U(1))=\{0\}\), thus there are no non-zero \(\alpha\) invariants. 

For the \(\beta\) invariants we have
\begin{equation}
    H^1(G_b,\bbZ_p) = H^1(\bbZ_p,\bbZ_p) \cong \bbZ_p\;,
\end{equation}
since every homomorphism \(\beta:\bbZ_p\to\bbZ_p\) is determined by \(\beta(1)=g\in\bbZ_p\), for which there are \(p\) choices and the group structure of pointwise addition inherits the group structure of the image \(\bbZ_p\). Denote by \(\beta_g\) the map satisfying \(\beta(1)=g\), for \(g=0,1,\dots,p-1\). Note that \(\beta_g+\beta_h=\beta_{g+h}\).

For the type invariants, we simply have \(\Br_{\bbZ_p}=\bbZ_2\) since \(N=p\) is prime. Eliding the trivial \(\alpha\) component gives the following stacking law:
\begin{equation}
    (\beta_g , \tau)\stack (\beta_{g'},\tau') = (\beta_g + (-1)^\tau \beta_{g'}, \tau+\tau')\;.
\end{equation}
To better elucidate the group structure, we can write this multiplicatively with the following assignments:
\begin{equation}
    \begin{split}
        (0,0) &\mapsto 1,\\
        (\beta_1,0) &\mapsto \rho,\\
        (0,1) &\mapsto \sigma,
    \end{split}
\end{equation}
so that in this notation we have \((\beta_1,\tau) \mapsto \rho\sigma\) and \(\sigma\rho=\rho^{-1}\sigma\). The group of all invertible parafermionic topological phases with symmetry group \(G=\bbZ_p\times\bbZ_p\) is then
\begin{equation}
    \Omega_{\bbZ_p}(\bbZ_p\times\bbZ_p)=\langle \rho,\sigma \,|\, \rho^p=\sigma^2=(\sigma\rho)^2=1\rangle= D_{2p}\;,
\end{equation}
the dihedral group of order \(2p\). In view of the general form for the group of parafermionic topological phases as an extension of parafermionic \(G\)-SPT phases \(\mathcal{S}_{\bbZ_p}(G)\) by the graded Brauer group \(\Br_{\bbZ_p}\), we can also express this group structure equivalently as
\begin{equation}
    \Omega_{\bbZ_p}(\bbZ_p\times\bbZ_p)=\mathcal{S}_{\bbZ_p}(\bbZ_p\times\bbZ_p)\rtimes \Br_{\bbZ_p} = \bbZ_p\rtimes\bbZ_2.
\end{equation}
This is precisely the same stacking law considered in Ref.~\cite{2013PhRvB..88h5115M} for \(p=3\). It is notable that despite being a relatively simple case it reveals the non-abelian nature of parafermionic stacking that distinguishes it from the stacking of bosonic and fermionic invertible phases.

\subsection{Symmetry group \(G=\bbZ_{pq}\times \bbZ_{pq}\)}\label{sec:stacking_example_Zpq_Zpq}
Consider the case where \(N=pq\) is a product of two distinct primes, and the full parafermionic symmetry group is \(G=\bbZ_{pq}\times\bbZ_{pq}\). As in the previous case in Section~\ref{sec:stacking_example_Zp_Zp}, since \(G_b=\bbZ_{pq}\) is a cyclic group, we have \(H^2(G_b,U(1))=\{0\}\), thus there are no non-zero \(\alpha\) invariants.

For the \(\beta\) invariants we have
\begin{equation}
    H^1(G_b,\bbZ_{pq}) = H^1(\bbZ_{pq},\bbZ_{pq}) \cong \bbZ_{pq}\;,
\end{equation}
since every homomorphism \(\beta:\bbZ_{pq}\to\bbZ_{pq}\) is determined by \(\beta(1)=g\in\bbZ_{pq}\), for which there are \(pq\) choices and the group structure of pointwise addition inherits the group structure of the image \(\bbZ_{pq}\). Instead of proceeding exactly as in Section~\ref{sec:stacking_example_Zp_Zp}, let us instead make use of the fact that \(\bbZ_{pq}\cong \bbZ_{p}\times \bbZ_{q}\). We then specify a homomorphism \(\beta:\bbZ_{pq}\to \bbZ_{pq}\) by the pair \((\beta_g^p,\beta_h^q):\bbZ_{p}\times \bbZ_{q}\to \bbZ_{p}\times \bbZ_{q}\), which are each specified by
\begin{equation}
    \beta_g^p(1)=g\in \bbZ_p\;,\quad \beta_h^q(1)=h\in\bbZ_q\;.
\end{equation}

We now turn to the type invariants. In this case we have that the graded Brauer group is \(\grBr=\bbZ_2\times\bbZ_2\) owing to the two prime factors of \(N\). Eliding the trivial \(\alpha\) component gives the following stacking law:
\begin{equation}
    (\beta_g^p, \beta_h^q , \tau_p,\tau_q)\stack (\beta_{g'}^p, \beta_{h'}^q,\tau_p',\tau_q') = (\beta_g^p + (-1)^{\tau_p} \beta_{g'}^p, \beta_h^q + (-1)^{\tau_q} \beta_{h'}^q, \tau_p+\tau_p', \tau_q+\tau_q')\;.
\end{equation}
Note that the group decomposes along the same lines as \(\bbZ_{pq}\cong \bbZ_p\times\bbZ_q\), with the \(p\)-indexed terms \(\beta^p_g\) and \(\tau_p\) composing independently of the \(q\)-indexed terms \(\beta^q_h\) and \(\tau_q\). As such we can use the preceding analysis of Section~\ref{sec:stacking_example_Zp_Zp} to similarly recognise a dihedral group structure in the stacking law for each prime factor \(p,q\). We therefore find
\begin{equation}
    \Omega_{\bbZ_{pq}}(\bbZ_{pq}\times\bbZ_{pq})=\mathcal{S}_{\bbZ_{pq}}(\bbZ_{pq}\times\bbZ_{pq})\rtimes \Br_{\bbZ_{pq}} = D_{2p}\times D_{2q}\;.
\end{equation}
It is straightforward to see that this pattern persists for general \(N\), so that the stacking law for symmetry group \(G=\bbZ_N\times\bbZ_N\) is a direct product of dihedral groups \(D_{2p_i^{r_i}}\) for each unique prime power factor of \(N\) in Eq.~\eqref{eq:prime_decomp_N}.

\subsection{A non-abelian bosonic subgroup: \(G=A_4\times\bbZ_3\)}
We now consider an example where the bosonic subgroup gives rise to non-trivial \(\alpha\) invariants, namely the alternating group \(G_b=A_4\cong (\bbZ_2\times\bbZ_2)\rtimes\bbZ_3\) of even permutations on four elements. In this case we have \(H^2(A_4, U(1))=\bbZ_2\). For the \(\beta\) invariants we have \(H^1(A_4,\bbZ_3)=\Hom(A_4,\bbZ_3)\cong\bbZ_3\) since every homomorphism \(A_4\to\bbZ_3\) factors through the abelianisation \(A_4/(\bbZ_2\times\bbZ_2)\cong \bbZ_3\), i.e.\ each homomorphism is determined by the image of a single order-3 element (a 3-cycle) in \(A_4\) (cf. the treatment of the \(\beta\) invariants in Section~\ref{sec:stacking_example_Zp_Zp}).

Given two homomorphisms \(\beta,\beta'\in H^1(G_b,\bbZ_3)\), note that a cup product term of the form \(\frac{1}{3}\beta\cup\beta'\) appearing in Eq.~\eqref{eq:stacking_law} comes from a pair \((\beta,\beta')\in H^1(G_b,\bbZ_3)\times H^1(G_b, \bbZ_3) \cong \bbZ_3\times\bbZ_3\) embedded into \(H^2(G_b,U(1))\). Such a pair must have order \(1\) or \(3\), but there are no elements of order \(3\) in \(H^2(G_b, U(1))=\bbZ_2\). Therefore all such cup product terms are trivial. The type invariants \(\tau\in \bbZ_2\) still act non-trivially on the \(\beta\) invariants, so the overall group of invertible phases in this case is \(\Omega_{\bbZ_3}(A_4\times\bbZ_3)=\bbZ_2\times (\bbZ_3\rtimes\bbZ_2)\cong \bbZ_2\times D_6\).

\section{Conclusion and outlook}

In this paper, we used the perspective of equivariant \(\bbZ_N\)-graded algebras to discuss gapped phases of 1D parafermions with on-site symmetries described by a group $G$ that extends the intrinsic \(\bbZ_N\) parity symmetry. For this purpose we utilised the existence of the Fradkin-Kadanoff duality to rephrase the classification of 1D bosonic SPT phases in terms of a newly developed paracohomology. Requiring these algebras to be central and simple was shown to correspond to the problem of classifying phases that are invertible.

We provided a classification of \(\bbZ_N\)-graded central simple algebras in terms of the degrees of the generators for their centres, and demonstrated that this coheres with the known classification framework in terms of unitary divisors of $N$ \cite{2013PhRvB..88h5115M,Bondesan:2013JSMTE..10..024B}. Not only does this yield a classification, but it furthermore enabled us to compute the graded Brauer group \(\grBr\) of these algebras and hence reveal their stacking structure, which we found to be given by a copy of \(\bbZ_2\) for each unique prime factor of \(N\). Incorporating additional symmetries enhances this structure to the equivariant graded Brauer group, for which we found a general stacking law in terms of paracohomology invariants
\begin{equation}
    (\alpha,\beta,\tau)\in \big(H^2(G_b,U(1))\times_{\Lambda} H^1(G_b,\bbZ_N)\big)\rtimes\grBr\;.
\end{equation}
Most notably we demonstrated that this group is in general non-abelian, significantly extending an observation made in Ref.~\cite{2013PhRvB..88h5115M}. We provided explicit examples, in particular recovering and extending the dihedral group \(D_{2p}\) stacking law for invertible \(\bbZ_p\times\bbZ_p\)-symmetric parafermionic phases as in Ref.~\cite{2013PhRvB..88h5115M}.

With a rich zoo of topological phases in parafermionic chains at our hand it would be interesting to consider the realisation of Hamiltonians representing all the distinct phases that are predicted by our classification. In principle, given a parafermionic MPS representative of an invertible parafermionic phase, one can construct an associated parent Hamiltonian for which the MPS is the unique ground state. A realisation in terms of lattice systems would also facilitate the identification of phase transitions, with potential links to recent work on parafermionic CFTs \cite{Mong:2014arXiv1406.0846M,Wang:2018PhRvB..98o5139W,Chen:2023arXiv230901914C,Babak:2024AdTMP..28.1987B}.

While our work included some discussion of the possibility of symmetry breaking and its relation with non-unitary divisors of $N$, a full analysis of such non-invertible phases was shown to go beyond the framework of $\bbZ_N$-graded central simple algebras and will be left for future work, specifically in the presence of additional symmetries, including categorical ones. Directions of future research also include a more in-depth discussion of symmetries involving anti-unitary operators, in particular time-reversal. It is known that systems of interacting fermions with time-reversal symmetry lead to a \(\bbZ_8\) stacking rule \cite{Fidkowski:2011PhRvB..83g5103F}, which can be obtained by deriving the Brauer group of ``magnetic'' equivariant \(\bbZ_2\)-graded central simple algebras \cite{serrano_magnetic_2026}. A classification of parafermion phases with a modified time-reversal symmetry using parafermionic MPS has been developed in Ref.~\cite{Xu:2018PhRvB..97l5135X}, albeit with no treatment of stacking. A natural question is whether the equivariant graded central simple algebra perspective can be modified to obtain stacking rules in this case. Opening the perspective beyond time-reversal, other space-time symmetries such as inversion or modulated symmetries, wherein internal symmetries transform non-trivially under spatial translation \cite{2022PhRvL.129q0601S}, are also worth investigating. We note that modulated symmetries have recently been discussed in both clock model and parafermionic contexts, raising interesting questions about the nature of (partial) symmetry-breaking \cite{2023PhRvB.107s5139H,Yoshitome:2026arXiv261136358Y}.

Let us finally mention that there is another valuable perspective on the classification of phases of matter in terms of suitable topological quantum field theories (TQFTs). To be specific, in the bosonic and fermionic case the relevant algebraic structure can be articulated in terms of invertible (spin) topological quantum field theories \cite{Moore:2006hep.th....9042M,Kapustin:2015JHEP...12..052K,Gaiotto:2016IJMPA..3145044G,Kapustin:2017JHEP...03..006K,Turzillo:2020JHEP...03..019T} along with their relation to MPS \cite{Kapustin:2017PhRvB..96g5125K,Shiozaki:2017JHEP...04..100S,Turzillo:2019PhRvB..99c5103T}. It would be interesting to understand whether a similar correspondence exists between invertible parafermionic phases and so-called \(r\)-spin TQFTs \cite{{Fleury:1993IJTP...32..503F,Runkel:MR4321198,Carqueville:MR4662311,Carqueville:MR4812312}}. Establishing such a connection might be a first step in proposing a parafermionic variant of topological holography, in analogy to the bosonic and fermionic case \cite{Moradi:2022arXiv220710712M,Bhardwaj:2025ScPP...18...32B,Wen:2024arXiv240419004W}.

\subsection*{Acknowledgements}
  This research was supported by the Commonwealth through an Australian Government Research Training Program Scholarship [DOI: \url{https://doi.org/10.82133/C42F-K220}]. The authors acknowledge the use of Claude Opus 5.5 for assistance with proof reading. The authors take full responsibility for the manuscript and reported results.

\bigskip\medskip
\centerline{\bf$\ast$ $\ast$ $\ast$ Note $\ast$ $\ast$ $\ast$}
\noindent While in the process of completing this work, the paper \cite{Mudry:2026arXiv261117429M} appeared which
has considerable overlap with our own physical results but approached the problem from a different perspective.

\appendix

\section{\label{sec:appdx_paracohomology_technicals}Technical details concerning paracohomology}
\paragraph{Construction of partial gauge.}
Given an arbitrary representative 2-cocycle \(\omega\in Z^2(G,U(1))\), we wish to define a new representative \(\omega'=\omega-\delta\lambda\) for some cochain \(\lambda\in C^1(G,U(1))\) such that \(\omega'(z^rg,h)=\omega'(g,h)\) and \(\omega'(g,z^rh)=\omega'(g,h)+\omega'(g,z^r)\) for any power of \(z\in i(\bbZ_N)\subseteq G\). Throughout, we already assume the partial gauge in which \(\omega(g,1)=0\) and \(\omega(g,g^{-1})=\omega(g^{-1},g)\). To this end define
\begin{subequations}
  \label{eq:Aux1}
    \begin{align}
        \lambda(1)&=0\;,\label{eq:Aux1a}\\
        \lambda(z^r)&=\frac{r}{N}\sum_{i=1}^{N-1}\omega(z,z^i)-\sum_{j=1}^{r-1}\omega(z,z^j)+m_\lambda\frac{r}{N}\;,\label{eq:Aux1b}\\
        \lambda(z^r\overline{g})&=\lambda(\overline{g})-\omega(z^r,\overline{g}) + \lambda(z^r)\;,\label{eq:Aux1c}
    \end{align}
\end{subequations}
where by \(\overline{g}\) we mean a group element for which the fixed trivialisation set map of Section~\ref{sec:parafermion_groups_as_extensions} yields \(t(\overline{g})=0\). Here \(m_\lambda=0,\dots,N-1\) is a constant, so the above coboundary transformation is unfixed on \(\lambda(z^r)\) up to multiples of \(r/N\). Note that by construction the trivialisation also satisfies \(t(z)=1\). Note also that successive use of the 2-cocycle condition yields
\begin{equation}
  \label{eq:Aux}
    \sum_{i=1}^{r+s-1}\omega(z,z^i) - \sum_{j=1}^{r-1}\omega(z,z^j)-\sum_{k=1}^{s-1}\omega(z,z^k)=\omega(z^r,z^s).
\end{equation}
This can be seen straightforwardly by noting that, if \(V(z^r)\) is a set of projective representation maps for \(\bbZ_N\) with representative cocycle \(\omega\), then the above equation reflects associativity of the following composition:
\begin{equation}
    V(z)^{r+s}=V(z)^r V(z)^s=e^{2\pi i\sum_{j=1}^{r-1}\omega(z,z^j)}V(z^r)e^{2\pi i\sum_{k=1}^{s-1}\omega(z,z^k)}V(z^s).
\end{equation}
Note that using Eq.~\eqref{eq:Aux1b}, Eq.~\eqref{eq:Aux} can be restated as
\begin{equation}\label{eq:omega_z_coboundary}
    \lambda(z^r)+\lambda(z^s)-\lambda(z^{r+s})=\omega(z^r,z^s),
\end{equation}
since the constant terms and the first sum expression in Eq.~\eqref{eq:Aux1b} coming from each term cancel out. Consequently we can consistently define \(\lambda(z^rg)\) for \emph{any} \(g\in G\) as
\begin{equation}
    \label{eq:Aux1cp}
    \lambda(z^rg)=\lambda(z^r)-\omega(z^r,g)+\lambda(g)\;,\tag{A.1c$^\prime$}
\end{equation}
since taking \(g=z^s\overline{g}\) without loss of generality gives
\begin{equation}
    \begin{split}
        \lambda(z^{r+s}\overline{g}) &= \lambda(z^{r+s})-\omega(z^{r+s},\overline{g})+\lambda(\overline{g})\\
        &= \lambda(z^{r+s})-\big(\omega(z^{r+s},\overline{g})+\delta\omega(z^r,z^s,\overline{g})\big)+\lambda(\overline{g})\\
        &= \lambda(z^r)+\lambda(z^s)-\omega(z^r,z^s)-\big(\omega(z^s,\overline{g})+\omega(z^r,z^s\overline{g})-\omega(z^r,z^s)\big)+\lambda(\overline{g})\\
        &= \lambda(z^r)-\omega(z^r,z^s\overline{g}) + \lambda(z^s)-\omega(z^s,\overline{g})+\lambda(\overline{g})\\
        &= \lambda(z^r)-\omega(z^r,z^s\overline{g})+\lambda(z^s\overline{g})\;.
    \end{split}
\end{equation}
Note that \(\lambda(\overline{g})\) is not fixed under the gauge constraints induced by this coboundary transformation.

With this coboundary transformation specified, Eq.~\eqref{eq:omega_z_coboundary} gives
\begin{equation}
    \begin{split}
        \omega'(z^r,z^s) &= \omega(z^r,z^s)-\big(\lambda(z^r)+\lambda(z^s)-\lambda(z^{r+s})\big)\\
        &= \omega(z^r,z^s)-\omega(z^r,z^s)\\
        &= 0\;.
    \end{split}
\end{equation}
For any \(r\) and any \(g\in G\) we similarly compute, using Eq.~\eqref{eq:Aux1cp},
\begin{equation}\label{eq:omega_z_g_zero}
    \begin{split}
        \omega'(z^r,g) &= \omega(z^r,g)-\big(\lambda(g)+\lambda(z^r)-\lambda(z^rg)\big)\\
        &= \omega(z^r,g)-\omega(z^r,g)\\
        &= 0\;.
    \end{split}
\end{equation}
Combining the previous expression with the 2-cocycle condition for \(\omega'\) yields, for all \(g,h\in G\) and all \(r=0,\dots, N-1\),
\begin{equation}\label{eq:omega_z_r_g_h}
    \begin{split}
        \omega'(z^r{g},{h}) &= \omega'(z^r{g},{h})+\delta\omega'(z^r,g,h)\\
        &= \omega'({g},{h})+\omega'(z^r,{g}{h}) - \omega'(z^r,{g})\\
        &= \omega'({g},{h})\;,
    \end{split}
\end{equation}
as well as
\begin{equation}\label{eq:omega_g_z_r_h}
    \begin{split}
        \omega'(g,z^rh) &= \omega'(g,z^rh) -\delta\omega'(g,z^r,h)\\
        &= \omega'(g,z^r)+\omega'(gz^r,h)-\omega'(z^r,h)\\
        &=\omega'(z^rg,h) + \omega'(g,z^r)\\
        &=\omega'(g,h)+\omega'(g,z^r)\;,
    \end{split}
\end{equation}
which also makes use of the centrality of \(z\) in the second line.

Suppose \(\omega''=\omega'+\delta\mu\) is another 2-cocycle satisfying the same gauge constraints \eqref{eq:omega_z_r_g_h} and \eqref{eq:omega_g_z_r_h}. Then we can similarly write \(\omega''=\omega-\delta\lambda'\) for some \(\lambda'\) which potentially differs from \(\lambda\) by its values on elements of the form \(s(g_b)=\overline{g}\), which was unfixed, or by its value on \(z^r\), which is defined up to multiples \(m_{\lambda'}\frac{r}{N}\) of \(\frac{r}{N}\) for some constant \(m_{\lambda'}\). We therefore see that \(\delta\mu=\omega''-\omega'=\delta(\lambda-\lambda')\), which is to say that \(\mu\) differs from \(\lambda-\lambda'\) by a 1-cocycle \(\varepsilon\). We therefore have
\begin{equation}
    \begin{split}
        \mu(z^r{g})&=\lambda(z^r)-\lambda'(z^r)-\omega(z^r,{g})+\omega(z^r,{g})+\lambda({g})-\lambda'({g})+\varepsilon(z^r)+\varepsilon({g})\\
        &=\mu(z^r)+\mu({g})\;.
    \end{split}
\end{equation}
To see the relation between \(\mu\) and the objects \((\mu_1,\mu_0)\) in Eq.~\eqref{eq:alpha_gauge_transformation}, note that we have
\begin{equation}
    \begin{split}
        \delta\mu(s(g_b),s(h_b)) &= \mu(s(g_b))+\mu(s(h_b))-\mu(z^{\psi(g_b,h_b)}s(g_bh_b))\\
        &= \mu(s(g_b))+\mu(s(h_b))-\mu(s(g_bh_b))-\psi(g_b,h_b)\mu(z)\;.
    \end{split}
\end{equation}
Recall that \(\mu(z)=\lambda(z)-\lambda'(z)+\varepsilon(z)\) is a multiple of \(\frac{1}{N}\). So we write \(\frac{1}{N}\mu_0\coloneqq-\mu(z)\) and \(\mu_1\coloneqq s^*\mu\), which gives us precisely the residual gauge freedom for \(\alpha=s^*\omega\) as claimed.

\paragraph{Correspondence between bosonic and parafermionic invariants.}
Let us fix the partial gauge established in the previous part. Then we claim that the inverse assignment to \((\omega,\nu)\to(\alpha,\beta)=(s^*\omega,s^*\nu)\) is given by \(\omega=b^*\alpha-\frac{1}{N}b^*\beta\cup t\). 

To see that this \(\omega\) is a 2-cocycle, write \(\overline{g}=b(g)\) as shorthand and compute
\begin{align}
        \delta\omega(g,h,k) &= \omega(h,k)+\omega(g,hk)-\omega(g,h)-\omega(gh,k)\nonumber\\
        &= \alpha(\overline{h},\overline{k})+\alpha(\overline{g},\overline{hk})-\alpha(\overline{g},\overline{h})-\alpha(\overline{gh},\overline{k})\nonumber\\
        &\quad-\frac{1}{N}\big(\beta(\overline{h})t(k)+\beta(\overline{g})t(hk)-\beta(\overline{g})t(h)-\beta(\overline{gh})t(k)\big)+\frac{1}{N}\beta(\overline{g})t(k)-\frac{1}{N}\beta(\overline{g})t(k)\nonumber\\
        &=\delta\alpha(\overline{g},\overline{h},\overline{k})+\frac{1}{N}\beta(\overline{g})\delta t(h,k)-\frac{1}{N}\delta\beta(\overline{g},\overline{h})t(k)\nonumber\\
        &=0\;,
\end{align}
using the fact that \(\delta\beta=0\), \(b^*\psi=-\delta t\), and \(\delta\alpha=\frac{1}{N}\beta\cup\psi\).

To verify that \(\omega\) satisfies the partial gauge condition, as a slight abuse of notation write \(\overline{g}\in G\) as an element such that \(t(\overline{g})=0\). Observe that for any \(r=0,\dots, N-1\) we have
\begin{equation}
    \begin{split}
        \omega(z^r\overline{g},\overline{h}) &= \alpha(\overline{g},\overline{h})-\frac{1}{N}\beta(z^r\overline{g})t(\overline{h})\\
        &=\alpha(\overline{g},\overline{h})\\
        &= \omega(\overline{g},\overline{h})\;,
    \end{split}
\end{equation}
and similarly
\begin{equation}
    \begin{split}
        \omega(\overline{g},z^r\overline{h}) &= \alpha(\overline{g},\overline{h})-\frac{1}{N}\beta(\overline{g})t(z^r\overline{h})\\
        &=\alpha(\overline{g},\overline{h})-\frac{r}{N}\beta(\overline{g})\\
        &= \omega(\overline{g},\overline{h})+\omega(\overline{g},z^r)\;.
    \end{split}
\end{equation}

We now check the conditions for \(\alpha,\beta\) given \(\omega\). Let \(g_b\in G_b\) and write \(g=s(g_b)\in G\) for a lift specified by the section map \(s\). Note that \(gh=z^{\psi(g_b,h_b)}s(g_bh_b)\). We compute
\begin{equation}
    \begin{split}
        \delta\alpha(g_b,h_b,k_b) &= \alpha(h_b,k_b) + \alpha(g_b,h_bk_b)-\alpha(g_b,h_b)-\alpha(g_bh_b,k_b)\\
        &=\omega(h,k)+\omega(g,z^{-\psi(h_b,k_b)}hk)-\omega(g,h)-\omega(z^{-\psi(g_b,h_b)}gh,k)\\
        &= \omega(h,k)+\omega(g,hk)+\omega(g,z^{-\psi(h_b,k_b)})-\omega(g,h)-\omega(gh,k)\\
        &=\delta\omega(g,h,k)-\psi(h_b,k_b)\omega(g,z)\\
        &= \frac{1}{N}\beta(g_b)\psi(h_b,k_b)\\
        &=\frac{1}{N}(\beta\cup\psi)(g_b,h_b,k_b)\;,
    \end{split}
\end{equation}
where we note that \(\frac{1}{N}\beta(g_b)=-\omega(s(g_b),z)=-\omega(g,z)\) is the partial gauge-fixed form of the general expression for \(\beta\). By construction \(\beta\) is a homomorphism, i.e.\ \(\delta\beta=0\), which can be verified by noting that
\begin{equation}
    \delta\beta(g_b,h_b)=-N\left(\omega(g,z)+\omega(h,z)-\omega(z^{-\psi(g_b,h_b)}gh,z)\right),
\end{equation}
and in our partial gauge we have
\begin{equation}
    \begin{split}
        \omega(z^{-\psi(g_b,h_b)}gh,z) &= \omega(gh,z)\\
        &=\omega(g,hz)+\omega(h,z)-\omega(g,h)\\
        &=\omega(g,z)+\omega(h,z)\;,
    \end{split}
\end{equation}
where the last line follows from centrality of \(z\) and Eq.~\eqref{eq:omega_g_z_r_h}, as required.

\section{\label{sec:appdx_mMPS_stacking_technicals}Stacking of parafermionic matrix product states}

In Section~\ref{sc:ParafermionicMPS} we argued that the potentially topologically non-trivial nature of the phase with a parafermionic MPS as its ground state is captured by the type of the graded algebra generated by its local tensors \(A^i\). Since these phases form a group under stacking, which in turn corresponds to the graded tensor product of these algebras, we can reveal this structure by considering graded tensor products of the local rank-3 tensors defining matrix product states. To see this, consider two states \(\ket{\psi}\) and \(\ket{\psi'}\) in the form of Eq.~\eqref{eq:open_pMPS}, defined on chains of the same length \(L\), with corresponding local tensors \(A^i\) and \({A'}^i\). We stack them together in the particular order \(\ket{\psi}\grotimes\ket{\psi'}\), which requires taking graded tensor products of the constituent tensors and applying the reordering isomorphism \eqref{eq:para_reordering}, viz.
\begin{equation}\label{eq:general_pMPS_stacking}
    \begin{split}
        \braid\bigg(\big(\sum_{i,\,\alpha\beta} A^i_{\alpha\beta} |\alpha)\ket{i}(\beta|\big)\grotimes\big(\sum_{j,\,\gamma\delta} {A'}^j_{\gamma\delta} |\gamma)\ket{j}(\delta|\big)\bigg) &= \sum_{ij,\,\alpha\beta\gamma\delta} A^i_{\alpha\beta} {A'}^j_{\gamma\delta} \braid(|\alpha)\ket{i}(\beta|\grotimes|\gamma)\ket{j}(\delta|) \\
        &= \sum_{ij,\,\alpha\beta\gamma\delta} \zeta_N^{|i||\gamma|} A^i_{\alpha\beta}{A'}^j_{\gamma\delta} |\alpha)|\gamma)\ket{i}\ket{j}(\delta|(\beta|\;,
    \end{split}
\end{equation}
where we have moved the \(|\gamma)\) term past all of the \(\ket{i}(\beta|\) at the cost of a phase factor \(\zeta_N^{(|i|-|\beta|)|\gamma|}\), and then picked up a further phase factor \(\zeta_N^{-|\beta|(|j|-|\delta|)}\) from moving the \((\beta|\) term through the \(\ket{j}(\delta|\) terms. Recall that the overall degree of each tensor is zero by construction, so we have \(-|\beta|(|j|-|\delta|)=|\beta||\gamma|\), leaving us with the overall phase factor \(\zeta_N^{|i||\gamma|}\). By collating indices for the original virtual spaces to form one larger index of the new tensor product virtual spaces, we write the components of the stacked tensor as
\begin{equation}\label{eq:stacked_MPS_tensor_components}
    A^{ij}_{(\alpha\gamma),(\beta\delta)} = \zeta_N^{|i||\gamma|}A^i_{\alpha\beta}{A'}^{j}_{\gamma\delta}\;.
\end{equation}
Note that these tensor components are exactly those of the matrices \(A^i\otimes Z^{|i|}{A'}^j\), where \(Z_{\alpha\beta}=\zeta_N^{|\alpha|}\delta_{\alpha\beta}\) are the components of the diagonal matrix \(Z=\mathrm{diag}(I,\zeta_N I,\dots,\zeta_N^{N-1}I)\), and where \(\otimes\) denotes the usual tensor product of matrices. In fact, we can always represent the graded tensor product of matrices as a modified ordinary tensor product in this fashion, since one notes that
\begin{equation}
    \begin{split}
        (A\otimes Z^{-|A|}B)(A'\otimes Z^{-|A'|} B') &= AA'\otimes Z^{-|A|}BZ^{-|A'|}B' \\
        &= \zeta_N^{|A'||B|} AA' \otimes Z^{-|AA'|} BB'\;,
    \end{split}
\end{equation}
where \(Z\) is the Skolem-Noether element of the even type matrix algebra, which satisfies \(ZAZ^{-1}=\zeta_N^{|A|}A\). Note that the matrices \(A^i\) have grading \(-|i|\) in this sense, by construction, so that we have \(Z^{-|A^i|}=Z^{|i|}\) in the above.

Recall that the possible irreducible MPS tensors correspond to simple \(\bbZ_N\)-graded algebras. For the purposes of illustrating the stacking behaviour, it suffices to consider the case when \(A^i=X_N^i={A'}^i\), where the bases of the physical and virtual spaces simply consist of states \(\{\ket{0},\ket{1},\dots,\ket{N{-}1}\}\) indexed by their degrees. Evaluating Eq.~\eqref{eq:stacked_MPS_tensor_components} explicitly in this case gives
\begin{equation}\label{eq:stacked_odd_MPS}
    A^{ij}_{(\alpha\kappa),(\beta\lambda)} = \zeta_N^{i\kappa}\delta_{\alpha,\beta-i}\delta_{\kappa,\lambda-j}\;,
\end{equation}
where the Kronecker deltas are understood modulo $N$. As discussed above we can write that explicitly in matrix form as \(A^{ij}= X^i\otimes Z^i X^j\), where we have dropped the subscript \(N\) on clock variables momentarily to avoid clutter. Note that the stacked system displays a graded structure with respect to the representation of \(\bbZ_N\) given by powers of \(Z\otimes Z\). Note also that each \(Z\) can act separately on each tensorand, though when stacking symmetric phases together we in general want to interpret the resulting phase as also possessing the same symmetry, in this case \(\bbZ_N\). To that end we consider the diagonal subgroup \(\bbZ_N\subset \bbZ_N\times \bbZ_N\) of the stacked system. However, we wish the parity matrix to take the standard block diagonal form of \(Z\otimes I\). We thus perform a change of basis on the auxiliary spaces to make this the case, which results in a new stacked MPS tensor which is gauge-equivalent to \eqref{eq:stacked_odd_MPS}. Namely, if \(e_{\mu\nu}=e_\mu \otimes e_\nu\) denotes the tensor product basis, consider the new basis defined by
\begin{equation}\label{eq:parity_diagonal_virtual_basis}
    e'_{\mu\nu}= e_{\mu-\nu,\nu}\;.
\end{equation}
Note that \(e_{\mu\nu}\) has parity \(\mu+\nu\), so the new basis \(e'_{\mu\nu}\) is such that the first index labels the parity. In other words, in this basis \(Z\otimes Z\) is transformed into \(S^{-1}(Z\otimes Z)S =Z\otimes I\) as required, where \(S\) is the change of basis transformation. Note that applying \(A^{ij}= X^i\otimes Z^i X^j\) to \(e_{\mu-\nu,\nu}\) yields \(\zeta_N^{i(\nu-j)}e_{\mu-\nu-i,\nu-j}=\zeta_N^{i(\nu-j)}e'_{\mu-i-j,\nu-j}\), i.e.\ the new MPS tensors are
\begin{equation}
    \hat{A}^{ij}=S^{-1} A^{ij} S = X^{i+j}\otimes Z^i X^j\;.
\end{equation}
By construction, the left-hand component \(X^{i+j}\) captures the overall parity \(|A^{ij}|=|\hat{A}^{ij}|=-(i+j)\). Writing the right-hand side as \(Z^i X^j=B^{ij}\) allows us to recognise the MPS tensor in the standard form Eq.~\eqref{eq:general_MPS_A_n}. In this manner we can see manifestly that the even subalgebra spanned by the \(B^{ij}\) matrices with \(i=-j\) comprises powers of \(Y^i=Z^{-i}X^i\) and is hence reducible as a pMPS. As such, we can find a family of parity-preserving projectors \([\mathcal{P}_r,Z\otimes I]=0\) for \(r=0,1,\dots,N-1\) realising the invariant subspaces, which affords a decomposition of \(\hat{A}^{ij}\) into block-diagonal form. This suggests the MPS is decomposable, but one needs to also ascertain the boundary conditions induced by the stacked closure matrices in order to interpret whether this yields a degenerate ground state.

For the sake of completeness we provide an explicit derivation of the parity-preserving projectors. Consider \(Y=Z^{-1}X\). It maps a vector \((x_0,x_1,\dots,x_{N-1})\) to \((x_1,\zeta_N^{-1}x_2,\dots,\zeta_N^{-(N-1)}x_0)\). Solving for an eigenvector amounts to a recursion relation, where setting \(x_0=1\) gives \(x_i=\zeta_N^{i(i-1)/2}\lambda^i=\zeta_N^{T_{i-1}}\lambda^i\) for \(i=1,\dots, N-1\), where \(T_n\) denotes the triangular number \(1+2+\dots+n=n(n+1)/2\). Since \(Y^N=\zeta_N^{-N(N-1)/2}I=(-1)^{N-1} I\) the eigenvalues are roots of unity. In particular for \(q=0,1,\dots,N-1\) we have eigenvectors of the form
\begin{equation}\label{eq:stacked_MPS_even_subalgebra_eigenvectors}
    v_q=\begin{pmatrix}
        1\\\lambda_q\\\zeta_N \lambda_q^2\\\vdots\\
    \end{pmatrix},
\end{equation}
with corresponding eigenvalues \(\lambda_q=\zeta_N^{q+(N-1)/2}\). Writing \(P_q=\frac{1}{N}v_qv_q^\dagger\) gives the projector onto the corresponding eigenspace. Then
\begin{equation}
    \mathcal{P}_r = P_{r}\oplus P_{r+1}\oplus\cdots\oplus P_{r+N-1}
\end{equation}
is a block-diagonal (i.e.\ parity-preserving) projector. Furthermore, since \(\sum_{q=0}^{N-1}P_q=I_N\) we necessarily have \(\sum_{r=0}^{N-1}\mathcal{P}_r=I_{N^2}\) as required.

To make the structure of the decomposed \(\hat{A}^{ij}\) more evident, we construct a new basis \(\tilde{e}_{\mu\nu}=e_{\nu}\otimes v_{\mu-\nu}\), where the \(v_q\) are the eigenvectors of \(Y=Z^{-1}X\) as in Eq.~\eqref{eq:stacked_MPS_even_subalgebra_eigenvectors}. Note that
\begin{equation}
    Xv_q=\lambda_qv_{q+1}\;,\quad Zv_q=v_{q+1}\;,
\end{equation}
essentially by construction. Successive application of the first equality gives
\begin{equation}
    X^jv_q=\zeta_N^{q+(q+1)+\dots+(q+j-1)}\zeta_N^{\frac{j(N-1)}{2}}v_{q+j} = \lambda_{q}^j\zeta_N^{T_{j-1}}v_{q+j}\;.
\end{equation}
Together with \(X^{i+j}e_\mu = e_{\mu-i-j}\), we then compute
\begin{equation}
    \begin{split}
        \hat{A}^{ij}\tilde{e}_{\mu\nu}&=X^{i+j}\otimes Z^{i}X^j\tilde{e}_{\mu\nu}\\
        &= e_{\nu-(i+j)}\otimes \lambda_{\mu-\nu}^j\zeta_N^{T_{j-1}} v_{\mu-\nu+i+j}\\
        &=\lambda_{\mu-\nu}^j\zeta_N^{T_{j-1}} \tilde{e}_{\mu,\nu-i-j}\;.
    \end{split}
\end{equation}
The index \(\mu\) remains invariant. This allows for a gauge transformation into a block basis \(\tilde{e}_{\mu\nu}=\tilde{e}_\mu\otimes\tilde{e}_\nu\) where each block is labelled by \(\mu\), and \(\nu\) is the index for a basis within the block subspace. In the \(\mu\)-th subspace, we see that \(\hat{A}^{ij}\) after the change of basis is represented as
\begin{equation}\label{eq:stacked_pMPS_local_tensors_gauge}
    \tilde{A}^{ij}_{\mu}=\lambda_{\mu}^j\zeta_N^{T_{j-1}} X^{i+j}Z^{-j}=\zeta_N^{\mu j} X^i\big(\zeta_N^{(N-1)/2}XZ^{-1}\big)^j\;.
\end{equation}
All of the matrices \(\tilde{A}^{ij}_{\mu}\) for each \(\mu\) span the full matrix algebra of \(N\times N\) matrices, which we recognise as an even type \(\bbZ_N\)-graded central simple algebra in view of the structure theorem (Theorem~\ref{thm:structure_theorem_GCSA}). All blocks are related by a phase factor.

We now analyse the fate of the closure matrices associated to each non-trivial type pMPS upon stacking. Given closure matrices \(C_{q_1}=\Sigma_N^{q_1}\) and \(C_{q_2}=\Sigma_N^{q_2}\) of respective charges \(q_1,q_2\) for each constituent chain, we find upon implementing the gauge transformation into the block basis that the stacked closure tensor \(C_{q_1}\grotimes C_{q_2}\) in the \(\mu\)-th subspace becomes
\begin{equation}
    \tilde{C}_{\mu}=\zeta_N^{-q_2\mu} (\Sigma_N Z)^{q_2}\Sigma_N^{q_1}.
\end{equation}
The stacked pMPS in the \(\mu\) sector is accordingly
\begin{equation}
    \ket{\psi^{\mu}} = \sum_{\{(i_l,j_l)\}} \mathrm{tr}(\tilde{C}_\mu \tilde{A}^{i_1j_1}_\mu\tilde{A}^{i_2j_2}_\mu\cdots \tilde{A}^{i_Lj_L}_\mu)\,\ket{i_1j_1 i_2j_2\cdots i_L j_L}\;.
\end{equation}
The product with the trace takes the form
\begin{equation}\label{eq:closed_stacked_tensor_product_propto}
    \tilde{C}_\mu \tilde{A}^{i_1j_1}_\mu\tilde{A}^{i_2j_2}_\mu\cdots \tilde{A}^{i_Lj_L}_\mu \propto \zeta_N^{-\mu(q_2-\sum_{l=1}^L j_l)} (\Sigma_NZ)^{q_2-\sum_{l=1}^L j_l}\Sigma_N^{q_1-\sum_{l=1}^L i_l},
\end{equation}
where the constant of proportionality relating the two sides of Eq.~\eqref{eq:closed_stacked_tensor_product_propto} is a global phase factor independent of \(\mu\). The overall pMPS is a sum over all sectors labelled by \(\mu\), viz.
\begin{equation}\label{eq:stacked_pMPS_mu_decomposition}
    \ket{\psi}=\sum_{\mu=0}^{N-1}\ket{\psi^\mu},
\end{equation}
and since each \(\ket{\psi^\mu}\) is the same up to the \(\mu\)-dependent root of unity term \(\zeta_N^{-\mu(q_2-\sum_{l=1}^L j_l)}\coloneqq\tilde{\zeta}_N^\mu\), the sum Eq.~\eqref{eq:stacked_pMPS_mu_decomposition} is zero unless
\begin{equation}
    q_2=\sum_{l=1}^L j_l.
\end{equation}
Substituting this into Eq.~\eqref{eq:closed_stacked_tensor_product_propto} yields a product of \(\Sigma_N\) terms which only yield a non-zero trace in \(\ket{\psi^\mu}\) when
\begin{equation}
    q_1=\sum_{l=1}^L i_l.
\end{equation}
Thus we see that with the specified boundary conditions induced by the stacked closure tensor \(C_{q_1}\grotimes C_{q_2}\), all \(\ket{\psi^\mu}\) are equal and we have a unique state with specified charge \(q=q_1+q_2\). We can thus take \(\ket{\psi}\) to be a pMPS with local tensors as in Eq.~\eqref{eq:stacked_pMPS_local_tensors_gauge} up to a global constant. The algebra spanned by the local tensors is an even type matrix algebra, and the state is accordingly representative of a topologically trivial parafermionic phase. This reflects the \(\bbZ_2\) stacking structure of the topological parafermionic phase corresponding to the divisor \(N\). 

In view of the standard form Eq.~\eqref{eq:general_MPS_A_n} for a parafermionic MPS for a phase corresponding to (unitary) divisor \(n\), we can repeat the procedure outlined in this section and bear witness to the \(\bbZ_2\) stacking structure for each \(n\). With the correspondence between pMPS and the graded algebra spanned by their local tensors, this reflects the \(\bbZ_2^\ell=\grBr\) group structure of parafermionic topological phases.

\section{Graded tensor product isomorphisms when \(N\) is a prime}\label{sec:stacking_by_isomorphisms}

In this appendix, we detail the graded tensor product isomorphisms when $N$ is a prime $p$. We proceed in two steps, pointing out the differences between the different orders of stacking an even with an odd phase.

\subsection{Odd-even stacking}
Consider two \(\bbZ_p\)-GCSAs \(\cA_1, \cA_2\) of respective type \(\tau_1=1,\tau_2=0\). Concretely we can take \(\cA_1=Cl_p \grotimes \Endo{(W_1)}\cong Cl_p \otimes\Endo{(W_1)}\) and \(\cA_2=\Endo{(W_2)}\), where \((V_1,W_1)\) is a projective representation of \(G_b\subset G_b\times\bbZ_p\) with representative 2-cocycle \(\alpha_1\), and \((V_2,W_2)\) is a projective representation of \(G_b\times\bbZ_p\) with representative 2-cocycle \(\omega_2\), which gives rise to the paracohomological pair \((\alpha_2,\beta_2)\in H^2(G_b,U(1))\times H^1(G_b,\bbZ_p)\). The 1-cocycle (group homomorphism) \(\beta_2\) encodes the \(\bbZ_p\)-valued degree of the operators \(V_2(g):W_2\to W_2\) via
\begin{equation}
    Q_2V_2(g)Q_2^{-1}=\zeta_p^{\beta_2(g)} V_2(g),
\end{equation}
i.e. \(\left|V_2(g)\right|=\beta_2(g)\). Note that \(W_1\) and hence \(\Endo{\left(W_1\right)}\) is trivially graded, since there is no \(\bbZ_p\) action on it. The datum \(\beta_1:G_b\to \bbZ_p\) specifies the fractionalisation of the \(G_b\) symmetry acting on parafermions. If \(\xi\) is the degree 1 generator of \(Cl_p\) written as a shift matrix, we can explicitly write down the \(\bbZ_p\) symmetry action using the corresponding clock matrix \(Z\) satisfying \(Z\xi Z^{-1}= \zeta_p \xi\). Since \(X_1=\xi\otimes I\) commutes with every element of \(\cA_1\), there is an inherent ambiguity in the degree of the matrices implementing the symmetry action by conjugation. This gives us freedom to multiply by some power of \(X_1\) and therefore fix every \(V_1(g)\) to be degree zero, so that the symmetry action on the generator in \(\cA_1\) takes the standard form
\begin{equation}
    \left(Z^{\beta_1(g)}\otimes V_1(g)\right)\left(\xi \otimes I\right) = \zeta_p^{\beta_1(g)} \left(\xi \otimes I\right)\left(Z^{\beta_1(g)}\otimes V_1(g)\right).
\end{equation}
If the two phases described by \(\cA_1,\cA_2\) are stacked together, the new phase produced is described by the stacked algebra \(\cA_1\grotimes \cA_2\). In order to describe this phase, we wish to examine how the invariants \((\alpha_i,\beta_i,\tau_i)\) combine to produce invariants for the stacked phase. From the theory of \(\bbZ_p\)-GCSAs, we know that the combined algebra type will be \(\tau_{12}=\tau_1+\tau_2=1\), so it remains to find the \(\alpha\) and \(\beta\) terms. To this end, we wish to write \(\cA_1\grotimes \cA_2\) in the standard form of an odd type algebra, and then examine the symmetry action on the distinguished degree 1 generator of its centre. We therefore construct an isomorphism
\begin{equation}
    \begin{split}
        \Phi_{12}: Cl_p \otimes \Endo{\left(W_1\right)} \grotimes \Endo{\left(W_2\right)} &\to Cl_p\otimes\Endo{\left(W_1\otimes W_2\right)}=\cA_{12},\\
        \xi^r\otimes M_1\grotimes M_2 &\mapsto \xi^{r+|M_2|}\otimes\left(M_1\otimes Q_2^{-r} M_2\right),
    \end{split}
\end{equation}
where \(\Endo{\left(W_1\otimes W_2\right)}\) on the right hand side is just the endomorphism algebra of the tensor product space \(W_1\otimes W_2\) where we have forgotten the grading on \(W_2\) and regard it simply as a vector space. This isomorphism preserves both the product and the grading, and is therefore an isomorphism of \(\bbZ_p\)-graded algebras. Its inverse is explicitly given by
\begin{equation}
    \Phi_{12}^{-1}: \xi^r\otimes\left(M_1\otimes M_2\right) \mapsto \xi^{r-|M_2|}\otimes M_1\grotimes Q_2^{r-|M_2|} M_2.
\end{equation}
By construction, each \(\cA_i\) is a \(G\)-equivariant (graded) algebra with respect to an action of \(G\) by graded automorphisms. The fact that they are graded isomorphisms means that the action on \(\cA_1\grotimes \cA_2\) is simply given by the action on each component. Explicitly, this means that \(g\in G\) acts on the graded tensor product algebra as
\begin{equation}
    g\triangleright \left(\xi^r\otimes M_1\grotimes M_2\right) = \zeta_p^{\beta_1(g)r}\xi^r\otimes V_1(g) M_1 V_1(g)^{-1}\grotimes V_2(g) M_2 V_2(g)^{-1}.
\end{equation}
Importantly, we note that even if each \(\cA_i\) is regarded as a space of matrices, the \(G\)-action is \emph{not} in general given by conjugation by some matrix \(V_1(g)\grotimes V_2(g)\), since such a matrix may possess a non-trivial grading in each component which yields a cross-term given by the braiding in the product structure of graded algebras. We can understand this as reflecting the fact that, while we have written the action on \(\cA_1\) as conjugation, this is only possible by regarding \(\xi\) as a matrix within a larger matrix algebra featuring \(Z\), which is not an element of \(Cl_p\) but rather artificially extends \(Cl_p\) to a full matrix algebra. Put another way, it is only even type algebras that possess a Skolem-Noether element which implements automorphisms as inner automorphisms; the matrix \(Z\) is the Skolem-Noether element for the even algebra \(Cl_p\grotimes Cl_p\cong Cl_p(2)\).

The \(G\)-action on the odd algebra \(\cA_{12}\) can be computed using the isomorphism \(\Phi_{12}\), for which we find
\begin{equation}\label{eq:A_12_L_action}
    \Phi_{12}\circ g\circ \Phi_{12}^{-1}:\xi^r\otimes (M_1\otimes M_2) \mapsto \zeta_p^{\left(\beta_1(g)-\beta_2(g)\right)(r-|M_2|)}\xi^r\otimes(V_1(g) M_1 V_1(g)^{-1}\otimes V_2(g) M_2 V_2(g)^{-1}).
\end{equation}
In particular, we see that the action on the central generator \(\xi\otimes I\otimes  I\in \cA_{12}\) is multiplication by the phase \(\zeta_p^{\beta_1(g)-\beta_2(g)}\). This demonstrates that the \(\beta\) invariant for the stacked algebra, and hence the stacked phase which it represents, is \(\beta_{12}=\beta_1-\beta_2\). To bring the action Eq.~\eqref{eq:A_12_L_action} into the standard form, we should excise the \(|M_2|\)-dependent terms. To do this, we realise that
\begin{equation}
    Q_2^{-\left(\beta_1(g)-\beta_2(g)\right)} M_2 Q_2^{\left(\beta_1(g)-\beta_2(g)\right)} = \zeta_p^{-\left(\beta_1(g)-\beta_2(g)\right)|M_2|} M_2\;,
\end{equation}
so we can write Eq.~\eqref{eq:A_12_L_action} in standard form by introducing the modified representation matrix \(\Tilde{V}_2(g)=V_2(g) Q_2^{\left(\beta_2(g)-\beta_1(g)\right)}\). Then with \(\eta_{1,2}(g,h)=\exp{\left(2\pi i \alpha_{1,2}(g,h)\right)}\), we find the projective class of this action to be
\begin{equation}
    \big(V_1(g)\otimes \tilde{V}_2(g)\big)\big(V_1(h)\otimes \tilde{V}_2(h)\big)=\eta_1(g,h)\eta_2(g,h)\zeta_p^{(\beta_2(g)-\beta_1(g))\beta_2(h)} V_1(gh)\otimes\tilde{V}_2(gh).
\end{equation}
By disregarding terms which are cohomologous to zero, this gives us a representative 2-cocycle for the stacked \(G\)-action:
\begin{equation}
    \alpha_{12}(g,h)=\alpha_1(g,h)+\alpha_2(g,h)-\frac{1}{p}\beta_1(g)\beta_2(h).
\end{equation}
Putting this all together, the stacking law for the invariants in this case is revealed to be
\begin{equation}
    \left(\alpha_1,\beta_1,1\right) \stack \left(\alpha_2,\beta_2,0\right)=\left(\alpha_1+\alpha_2-\frac{1}{p}\beta_1\cup\beta_2, \beta_1 - \beta_2, 1\right).
\end{equation}

\subsection{Even-odd stacking}
We can essentially repeat the above procedure but instead take \(\cA_1=\Endo(W_1)\) to be an even type algebra, and \(\cA_2= Cl_p\otimes \Endo{(W_2)}\cong \Endo{(W_2)}\otimes Cl_p\) to be an odd type algebra. To this end, the following map can be constructed:
\begin{equation}
    \begin{split}
        \Phi_{12}: \Endo(W_1) \grotimes \bigl[Cl_p\otimes \Endo{(W_2)}\bigr] &\to Cl_p\otimes\Endo{(W_1\otimes W_2)}=\cA_{12},\\
        M_1\grotimes \xi^r\otimes M_2 &\mapsto \xi^{r+|M_1|} \otimes M_1 Q_1^r \otimes M_2,
    \end{split}
\end{equation}
which is again a graded algebra isomorphism. Its inverse is
\begin{equation}
    \Phi_{12}^{-1}: \xi^r\otimes M_1\otimes M_2 \mapsto M_1 Q_1^{-(r-|M_1|)}\grotimes \xi^{r-|M_1|}\otimes M_2.
\end{equation}
The \(G\)-action on \(\cA_{12}\) is
\begin{equation}
    \xi^r\otimes M_1\otimes M_2 \mapsto \zeta_p^{\left(\beta_1(g)+\beta_2(g)\right)(r-|M_1|)}\xi^r\otimes V_1(g) M_1 V_1(g)^{-1} \otimes V_2(g) M_2 V_2(g)^{-1}.
\end{equation}
We see that the \(\beta\) invariant for this order of stacking is \(\beta_{12}=\beta_1+\beta_2\). We can again bring this into standard form by defining \(\tilde{V}_1(g)= V_1(g)Q_1^{-\left(\beta_1(g)+\beta_2(g)\right)}\), from which we obtain a \(-\frac{1}{p}\beta_1(h)\beta_2(g)\) term modifying the \(2\)-cocycle. Overall this gives us the following stacking law:
\begin{equation}
    \left(\alpha_1,\beta_1,0\right) \stack\left(\alpha_2,\beta_2,1\right)=\left(\alpha_1+\alpha_2+\frac{1}{p}\beta_1\cup \beta_2, \beta_1 + \beta_2, 1\right).
\end{equation}

\bibliographystyle{JHEP-TQ.bst}
\bibliography{refs}

\end{document}